\documentclass[11pt,a4paper]{article}
\usepackage{jheppub}
\usepackage[T1]{fontenc}
\usepackage{lmodern,amsmath,amssymb,mathtools,booktabs,microtype}
\usepackage{tikz}
\usetikzlibrary{arrows.meta,decorations.markings,positioning,calc}
\tikzset{
 >={Stealth[length=2.2mm]},
 node1/.style={draw,rounded corners=3pt,thick,fill=blue!6,align=center,inner sep=4pt,font=\small},
 blk/.style={draw,rounded corners=2pt,fill=orange!12,align=center,font=\footnotesize,inner sep=3pt},
 tube/.style={draw,thick,fill=red!15,minimum width=5mm,minimum height=3.2mm,inner sep=0pt},
}
\numberwithin{equation}{section}
\newcommand{\I}{\mathcal I}
\newcommand{\SU}{\text{SU}}
\newcommand{\SO}{\text{SO}}
\newcommand{\Sp}{\text{Sp}}
\newcommand{\USp}{\text{USp}}
\newcommand{\U}{\text{U}}
\newcommand{\SL}{\text{SL}}

\def\be{\begin{eqnarray}}
   \def\ee{\end{eqnarray}}

\DeclareMathOperator{\PE}{PE}
\DeclareMathOperator{\PL}{PL}
\DeclareMathOperator{\Tr}{Tr}

\title{Six-dimensional Superconformal Indices \mbox{from Self-dual Strings}}
\author[1,2]{Hee-Cheol Kim}
\author[3]{and Shlomo S. Razamat}
\affiliation[1]{Department of Physics, POSTECH, Pohang 37673, Korea}
\affiliation[2]{Asia Pacific Center for Theoretical Physics, POSTECH, Pohang 37673, Korea}
\affiliation[3]{Department of Physics, Technion, Haifa 32000, Israel}
\emailAdd{heecheol@postech.ac.kr}
\emailAdd{razamat@technion.ac.il}
\abstract{ We propose explicit expressions for the superconformal indices of a range of six-dimensional $(1,0)$ theories using the elliptic genera of their self-dual strings.
The index is a gauge-singlet projection of the perturbative contribution of the tensor-branch fields together with a weighted sum of elliptic genera of self-dual strings.
Our examples include the E-string, the $(2,0)$ theories of type $A$, single-curve non-Higgsable clusters, $G_2$ with a fundamental hypermultiplet, and A- and D-type conformal matter.
We test the proposed indices under Higgs-branch flows in six dimensions and across dimensions by compactification on Riemann surfaces, comparing with four-dimensional indices at large genus or large flux.
}
\begin{document}
\hypersetup{pageanchor=false}
\maketitle
\pagenumbering{arabic}
\hypersetup{pageanchor=true}
\section{Introduction}

Six is the maximal dimension in which interacting superconformal field theories can exist, as follows from Nahm's classification of superconformal algebras \cite{Nahm:1977tg}. Such theories were first inferred from string theory \cite{Witten:1995zh,Strominger:1995ac,Ganor:1996mu,Seiberg:1996vs,Seiberg:1996qx}, and those with $(1,0)$ supersymmetry have since been classified, conjecturally completely, using F-theory \cite{Morrison:1996na,Morrison:2012np,Heckman:2013pva,DelZotto:2014hpa,Heckman:2015bfa,Tachikawa:2015wka,Bhardwaj:2018jgp} and the consistency of their tensor branches \cite{Bhardwaj:2015xxa,Bhardwaj:2019hhd}; see \cite{Heckman:2018jxk} for a review. A large class of lower-dimensional supersymmetric field theories can be obtained from six-dimensional SCFTs by compactification and related manipulations. In particular, the vast range of supersymmetric dynamical phenomena in lower dimensions can often be better understood and organized by tracing the lower-dimensional theories back to their six-dimensional origin; see, for example, \cite{Gaiotto:2009we,Gaiotto:2009hg,GRclassSk,Ohmori:2015pua,Ohmori:2015pia,Razamat:2016dpl,Kim:2017toz,Razamat:2018gro}. 

One of the basic observables of an SCFT is the spectrum of its protected operators, or equivalently of its protected states on $\mathbb S^{d-1}$, where $d$ is the spacetime dimension. It is efficiently captured by supersymmetric partition functions, in particular by the superconformal index \cite{Kinney:2005ej,Romelsberger:2005eg,Bhattacharya:2008zy}. Such indices have been instrumental in probing and understanding supersymmetric dynamics in dimensions $d\leq 5$; see, for example, \cite{Kim:2009wb,Imamura:2011su,Kim:2012gu,Rastelli:2016tbz}. Six-dimensional SCFTs, however, are intrinsically strongly coupled, which makes the computation of their index more challenging.

On the other hand, every known interacting six-dimensional $(1,0)$ SCFT has a {\it tensor branch}~\cite{Heckman:2013pva,Heckman:2015bfa}. There the low-energy theory is a weakly coupled theory of tensor multiplets, coupled in general to vector multiplets and hypermultiplets, even though the conformal point has no Lagrangian description. Properties of the SCFT such as its anomaly polynomial can be derived from this description \cite{Ohmori:2014kda,Intriligator:2014eaa,Cordova:2015fha}. In addition to local operators, six-dimensional theories have non-local BPS excitations, two-dimensional strings, which are the six-dimensional counterparts of instantons in four dimensions and of instanton particles in five dimensions. On the tensor branch the tension of these strings is nonzero. As the tensor-branch expectation values, which set the inverse squared gauge couplings, are tuned to zero, the theory approaches the conformal point and the tension of the BPS strings vanishes. Their excitations then contribute to the count of protected states, together with the tensor-branch fields. Since the strings are two-dimensional objects, their protected states are counted by their elliptic genera, which can be computed with well-understood two-dimensional localization techniques \cite{Benini:2013nda,Benini:2013xpa} and are known for strings appearing in many six-dimensional SCFTs \cite{Haghighat:2013gba,Kim:2014dza,Haghighat:2014vxa,Gadde:2015tra,Kim:2015fxa,Kim:2016foj}. The genera can also be obtained from elliptic blowup equations \cite{Gu:2019dan,Gu:2020fem,Kim:2020hhh}, and they have universal features \cite{DelZotto:2018tcj}. A natural question, in the spirit of \cite{Iqbal:2012xm}, is whether this information can be used to reconstruct the full superconformal index of the six-dimensional SCFT. For the $(2,0)$ theories the index has been obtained from five-dimensional maximally supersymmetric Yang--Mills theory on $\mathbb S^5$ \cite{Kim:2012ava,Kim:2012qf,Kim:2013nva}, and a general proposal in terms of topological strings was made in \cite{Lockhart:2012vp}. Recent proposals for the finite-$N$ M5-brane index~\cite{Okazaki:2026gwj,Bullimore:2026itn,BMInst} provide a particularly useful comparison. We return to their instanton representation in Appendix~\ref{app:20}. In this paper we address this question for 6d $(1,0)$ theories and give a concrete prescription.

Our prescription computes the index from the tensor-branch data as follows. We write the index as a matrix integral over the gauge group of the infrared-free gauge theory on the tensor branch. The integrand is not given by the matter content of this gauge theory alone: that would give only the perturbative contribution of the massless tensor-branch fields, which are free in the infrared \cite{Cordova:2015fha}, whereas we are interested in the interacting fixed point at the origin of the tensor branch. The integrand therefore also includes the BPS strings, which become tensionless at the origin. They contribute through their elliptic genera, and the main part of the prescription specifies how the different string sectors are weighted and combined in the matrix integral.

On the tensor branch, the weight of a string depends on its tension and hence on the expectation values of the tensor multiplet scalars. We determine the winding weights in the index by integrating over these scalars before performing the gauge holonomy integral. The choice of integration domain requires some care. Although the expansion in string winding is defined in a chamber where all tensions are positive, we propose to integrate each term in this expansion over the full real space of tensor scalars.
For the $(2,0)$ theory of type $A_{N-1}$, this prescription has a simple interpretation. As we explain in Appendix~\ref{app:tensor-contour}, each chamber corresponds to an ordering of the M5-branes, and integrating over all chambers amounts to summing over all orderings. In the chiral-algebra limit, this sum precisely reproduces the Cartan integral obtained by localization on $\mathbb S^5$ in~\cite{Kim:2012ava,Kim:2012qf}; see also~\cite{Bullimore:2014upa}.
For theories with a gauge algebra on every tensor curve, large gauge invariance provides an independent justification for our prescription by fixing the tensor integral up to an overall normalization.

We subject the proposal to a variety of strong checks. First, several expected properties of the index, such as the symmetry under permutations of the three rotations of $\mathbb R^6$, are not manifest in our prescription. We compute the indices of a number of 6d $(1,0)$ SCFTs, focusing for simplicity mainly on theories with a single tensor multiplet, and check rotation symmetry, the organization of low-lying operators into flavor representations and, where applicable, the enhancement of the manifest flavor symmetry. For M5-branes probing $\mathbb C^2/\mathbb Z_k$ our indices also agree with those computed holographically in \cite{Fujiwara:2021xgu}. Second, six-dimensional SCFTs are related to each other by Higgs-branch flows, triggered by vacuum expectation values of Higgs-branch operators \cite{Heckman:2015ola,Heckman:2016ssk}. The indices of theories related by such flows should be related by residues in the flavor fugacities \cite{Gaiotto:2012xa,Razamat:2019mdt}, and we verify these relations for our indices. Finally, much has been understood in recent years about compactifications of six-dimensional SCFTs to four dimensions \cite{Gaiotto:2009we,Gaiotto:2009hg,Bah:2012dg,GRclassSk,Ohmori:2015pua,Ohmori:2015pia,Razamat:2016dpl,Bah:2017gph,Razamat:2019ukg,Kim:2023qbx}; see \cite{Razamat:2022gpm} for a review. For many of these compactifications the four-dimensional indices can be computed \cite{Gadde:2009kb,Gadde:2011uv,Gadde:2011ik,Kim:2017toz,Razamat:2018gro,Pasquetti:2019hxf,Hwang:2021xyw,Kim:2023qbx}.
We discuss a Riemann--Roch prescription for extracting the contribution of six-dimensional local operators to the four-dimensional index~\cite{GRRlocal,BRZlocal}. The prescription gives the leading contribution to the four-dimensional index at large genus or large flux, in a chamber where one sector dominates. Other sectors can contribute at finite genus and flux. In the Schur limit of class $\mathcal S$ this distinction has a simple interpretation in terms of local operators and wrapped surface defects~\cite{GRRlocal,BRZlocal,BeemNair}.

The paper is organized as follows. In Section~\ref{sec:prescription} we detail our prescription for computing six-dimensional indices. In Appendix~\ref{app:tensor-contour} we justify our prescription for the tensor integral using Weyl symmetry and large gauge invariance. In Sections~\ref{sec:rank1} and~\ref{sec:CM} we compute the index of a variety of 6d SCFTs: the $(2,0)$ theory of type $A_1$, the rank-one E-string, single-curve non-Higgsable clusters, and examples of minimal conformal matter. Appendix~\ref{app:multi} contains additional examples with more than one tensor multiplet: the $(2,0)$ theories of type $A_{N-1}$, the rank-two E-string, and three M5-branes on $\mathbb C^2/\mathbb Z_2$. The subsequent sections discuss further checks of the proposal. In Section~\ref{sec:flows} we match the indices across Higgs-branch flows in six dimensions. Sections~\ref{sec:genus} and~\ref{sec:flux} treat compactifications with and without flavor flux. We conclude in Section~\ref{sec:discussion}. Appendix~\ref{app:su3} gives a worked example of the prescription.

\section{The superconformal index from self-dual strings}\label{sec:prescription}
In radial quantization, local operators of a six-dimensional $(1,0)$ theory correspond to states on $\mathbb S^5$, with the scaling dimension $E$ as their energy in units of the inverse sphere radius. We choose a supercharge $Q$ for which the BPS bound is $\delta=E-J_1-J_2-J_3-4R\geq0$. Here $J_i$ generate rotations in the three complex planes of $\mathbb R^6$, and $R$ is the Cartan generator of $\SU(2)_R$. The combinations $J_i+R$ and the flavor charges $F_A$ commute with $Q$. The superconformal index \cite{Kinney:2005ej,Romelsberger:2005eg}, defined for six-dimensional theories in \cite{Bhattacharya:2008zy}, is a trace over states that saturate the bound. With circle circumference $\beta$ and chemical potentials $\omega_i,m_A$, it is
\begin{equation}\label{eq:definitionoftheindex}
\I(\boldsymbol\omega,\boldsymbol m)=\Tr_{\mathcal H(\mathbb S^5),\,\delta=0}(-1)^F
\exp\!\left[-\beta\sum_{i=1}^3\omega_i(J_i+R)-\beta\sum_A m_A F_A\right].
\end{equation}
For $(2,0)$ theories, the index has been computed using five-dimensional gauge theories on $\mathbb S^5$ \cite{Kim:2012ava,Kim:2012qf,Lockhart:2012vp} and on $\mathbb S^1\times \mathbb{CP}^2$ \cite{Kim:2012tr,Kim:2013nva}.

We propose the following formula for the superconformal index of a six-dimensional $(1,0)$ SCFT\footnote{Here $\PE$ denotes the plethystic exponential, $\PE[f]=\exp\big(\sum_{n\ge1}\frac1n f(\boldsymbol x^n)\big)$, where $f(\boldsymbol x^n)$ is $f$ with every fugacity raised to the power $n$.}
\begin{equation}
 \I=\oint d\mu_G(a)\,\PE\big[f_{\rm pert}(a,x)\big]\sum_{\boldsymbol k\geq0}\mathcal I^{\mathrm{ws}}_{\boldsymbol k}(a,x;u,v,p).
 \label{eq:schematic}
\end{equation}
Here $f_{\rm pert}$ is the letter index of the massless fields on the tensor branch, and $\mathcal I^{\mathrm{ws}}_{\boldsymbol k}$ is the index of the $(0,4)$ SCFT on the worldsheet of self-dual strings of charge $\boldsymbol k$. We obtain this index by stripping off the supersymmetric Casimir factor from the worldsheet partition function~\cite{Bobev:2015kza}. We express the index in terms of the ordinary elliptic genus $\mathcal E_{\boldsymbol k}$ as
\begin{equation}
 \mathcal I^{\mathrm{ws}}_{\boldsymbol k}
 =\left(\prod_i X_{*,i}^{k_i}\right)\mathcal E_{\boldsymbol k}.
 \label{eq:shifted-winding-weight}
\end{equation}
The tensor-branch field content and the elliptic genera are known for many $(1,0)$ SCFTs. The main questions are how to determine the winding weight $X_{*,i}$ of each elementary string and why the sum over strings in \eqref{eq:schematic} computes the index at the conformal point.

To address these questions, we compute the trace in~\eqref{eq:definitionoftheindex} by the supersymmetric path integral on $\mathbb S^5\times \mathbb S^1$, normalized to give the vacuum weight one. After circle reduction, localization on the squashed five-sphere~\cite{Kallen:2012cs,Hosomichi:2012ek,Kallen:2012va,Kim:2012ava,Imamura:2012xg,Imamura:2012efi}\footnote{Geometrically, the $\omega_i$  enter through the identification of the index circle: on $\mathbb S^5\times \mathbb S^1$ with the round metric $g_{\mathbb S^5}+dt^2$, the trace imposes $(t,\varphi_i)\sim(t+\beta,\varphi_i+\beta\Omega_i)$ with $\Omega_i=i\omega_i$, where $\varphi_i$ is the angle in the $i$-th plane, together with a flat $\SU(2)_R$ background of the corresponding holonomy. For real $\Omega_i$, the untwisted angles $\varphi_i'=\varphi_i-\Omega_it$ bring the metric to the form $e^{2\sigma}(dt+A)^2+g_5$, with $V=\sum_i\Omega_i\partial_{\varphi_i}$, $e^{2\sigma}=1+|V|^2$, $A=V^\flat/(1+|V|^2)$ and $g_5=g_{\mathbb S^5}-V^\flat\otimes V^\flat/(1+|V|^2)$. After reduction, the five-dimensional theory therefore lives on $\mathbb S^5$ squashed along $V$, with a Kaluza--Klein gauge field and a dilaton. For $\omega_1=\omega_2=\omega_3$, $V$ points along the Hopf fiber and the squashing is homogeneous (Appendix~\ref{app:S5}). The localizing supercharge squares to a rotation combined with internal symmetry transformations. We continue the resulting dependence on $\beta\omega_i$ to the convergence region $\operatorname{Re}\omega_i>0$.} gives a classical measure times three local factors integrated over common gauge holonomies and scalar variables in the tensor multiplets. The factors come from the three fixed points of the torus action on the base of the Hopf fibration (Appendix~\ref{app:S5}). Each neighborhood gives a five-dimensional partition function on $\Omega$-deformed $\mathbb C^2\times \mathbb S^1$, with its own perturbative and instanton contributions \cite{Kim:2012qf,Kim:2013nva}.

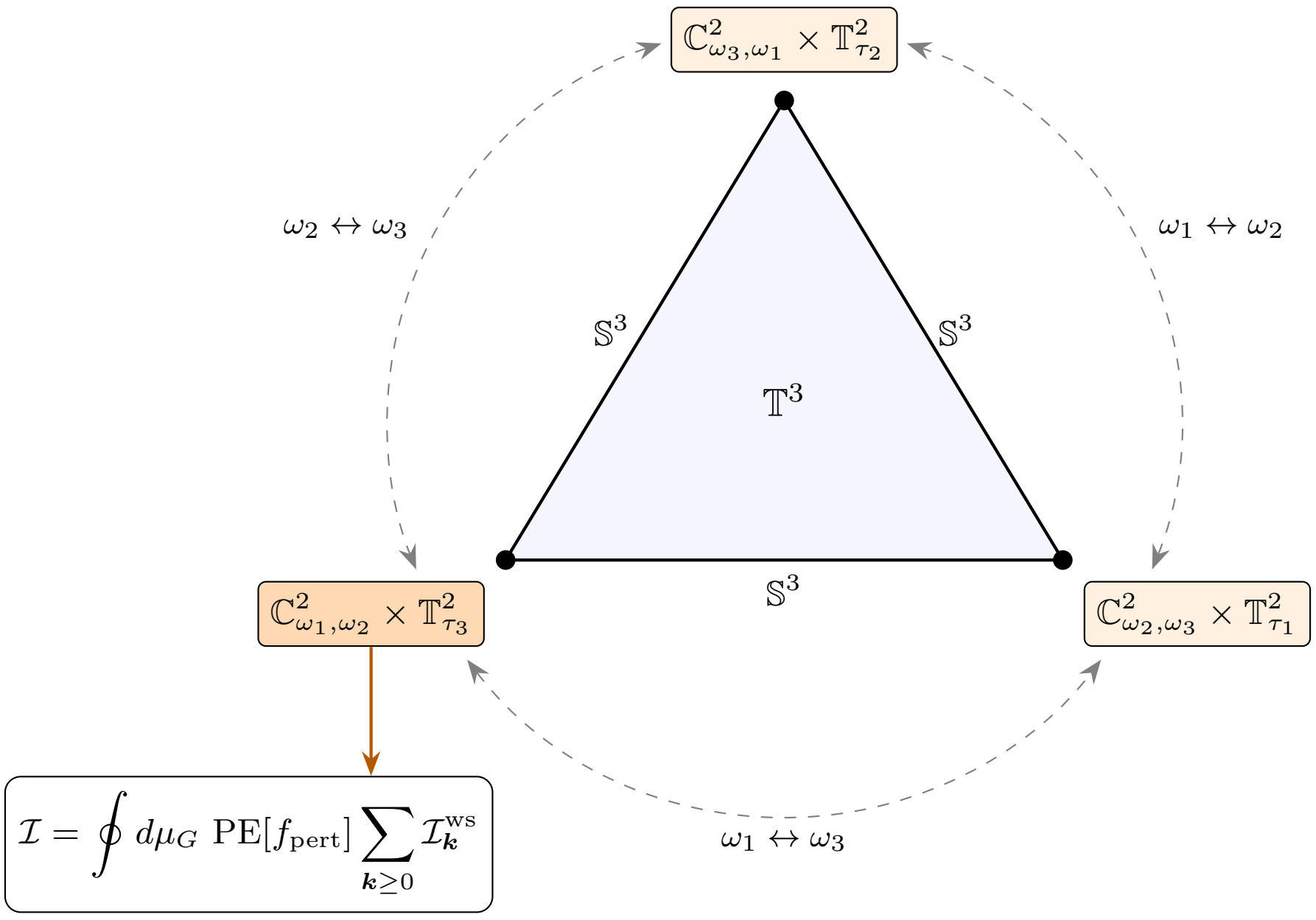
\begin{figure}[t]\centering
\begin{tikzpicture}[scale=1.25]
 \coordinate (V3) at (0,0); \coordinate (V1) at (4,0); \coordinate (V2) at (2,3.3);
 \fill[blue!4] (V3)--(V1)--(V2)--cycle;
 \draw[thick] (V3)--(V1)--(V2)--cycle;
 \node at (2,1.15) {\small $\mathbb T^3$};
 \node[below,font=\footnotesize] at ($(V3)!0.5!(V1)$) {$\mathbb S^3$};
 \node[left,font=\footnotesize] at ($(V3)!0.5!(V2)$) {$\mathbb S^3$};
 \node[right,font=\footnotesize] at ($(V1)!0.5!(V2)$) {$\mathbb S^3$};
 \foreach \v in {V1,V2,V3} \fill (\v) circle (2pt);
 \node[blk,fill=orange!30,anchor=north east] (B3) at ($(V3)+(-0.15,-0.15)$) {$\mathbb C^2_{\omega_1,\omega_2}\times \mathbb T^2_{\tau_3}$};
 \node[blk,anchor=north west] (B1) at ($(V1)+(0.15,-0.15)$) {$\mathbb C^2_{\omega_2,\omega_3}\times \mathbb T^2_{\tau_1}$};
 \node[blk,anchor=south] (B2) at ($(V2)+(0,0.2)$) {$\mathbb C^2_{\omega_3,\omega_1}\times \mathbb T^2_{\tau_2}$};
 \node[draw,rounded corners,fill=white,align=left,font=\footnotesize,anchor=north west] (F) at (-3.6,-1.55)
  {$\displaystyle \I=\oint d\mu_G\,\PE[f_{\rm pert}]\sum_{\boldsymbol k\ge0}\mathcal I^{\mathrm{ws}}_{\boldsymbol k}$};
 \draw[->,thick,orange!70!black] (B3.south) -- (F.north -| B3.south);
 \def\Rc{2.85}
 \draw[<->,dashed,gray] ([shift={(217:\Rc)}]2,1) arc[start angle=217,end angle=323,radius=\Rc] node[midway,below,font=\scriptsize,black]{$\omega_1\leftrightarrow\omega_3$};
 \draw[<->,dashed,gray] ([shift={(-22:\Rc)}]2,1) arc[start angle=-22,end angle=72,radius=\Rc] node[midway,above right,font=\scriptsize,black]{$\omega_1\leftrightarrow\omega_2$};
 \draw[<->,dashed,gray] ([shift={(108:\Rc)}]2,1) arc[start angle=108,end angle=202,radius=\Rc] node[midway,above left,font=\scriptsize,black]{$\omega_2\leftrightarrow\omega_3$};
\end{tikzpicture}
\caption{$\mathbb S^5$ as a $\mathbb T^3$ fibration over a triangle. Including the index circle, the local geometry at each vertex is $\mathbb C^2\times \mathbb T^2$, with the two angular potentials of $\mathbb C^2$ and the modulus of $\mathbb T^2$ labelled by $\tau_j=i\beta\omega_j/(2\pi)$. The highlighted third vertex selects the torus formed by the third angular circle and the index circle. The solid arrow leads to the index written in this dual frame. The dashed arrows are the transpositions of $(\omega_1,\omega_2,\omega_3)$ that exchange the vertices; they generate the $S_3$ permutation symmetry.}
\label{fig:blocks}
\end{figure}

\paragraph{$\SL(4,\mathbb Z)$ transformation.}
At a generic point of the base, the three angular circles of $\mathbb S^5$ and the index circle (or 6d circle) form a $\mathbb T^4$. An orientation-preserving change of basis of its cycles acts on the four periods by $\SL(4,\mathbb Z)$. The $\SL(3,\mathbb Z)$ gluing relation for the four-dimensional index discussed in \cite{Gadde:2020bov} motivates a similar modular relation among the corresponding six-dimensional partition functions. Following \cite{Lockhart:2012vp}, we propose that an $S$-transformation in $\SL(4,\mathbb Z)$ maps the product of the three fixed-point blocks to a single block before integration over the common zero modes. To specify the parameters of this block, we start from the third fixed point, where the parameters are measured in units of the angular period $\omega_3$.  The $\SL(4,\mathbb Z)$ transformation described below takes us to the dual frame, which we also call the 6d frame. In this frame the parameters are measured in units of the period $\omega_4$ for the 6d circle.

We first give the parameters of the three fixed-point blocks. Set $\omega_4=-2\pi i/\beta$ and $\tau_j=\omega_j/\omega_4$ for $j=1,2,3$. At the $j$-th fixed point the finite circle has period $\omega_j$. For $(j,l,r)$ a cyclic permutation of $(1,2,3)$, the two transverse rotation parameters are $\omega_l/\omega_j,\omega_r/\omega_j$, and the instanton sector is weighted by $Q_j=e^{2\pi i\tau_{\mathrm{inst}}^{(j)}}$ with $\tau_{\mathrm{inst}}^{(j)}=-\omega_4/\omega_j$. A gauge or flavor chemical potential $h$ enters this block as $h/\omega_j$. Writing $z=h/\omega_4$, we obtain the three sets of fixed-point parameters,
\begin{equation}
 \left(\frac{\tau_l}{\tau_j},\frac{\tau_r}{\tau_j},
       -\frac{1}{\tau_j};\frac{z}{\tau_j}\right),
 \qquad (j,l,r)=(1,2,3),(2,3,1),(3,1,2).
 \label{eq:three-period-frames}
\end{equation}
To obtain the dual block, we take $j=3$ in Eq.~\eqref{eq:three-period-frames} and exchange the periods as $(\omega_3,\omega_4)\mapsto(\omega_4,-\omega_3)$. Under this exchange the instanton fugacity $Q_3=e^{-2\pi i\omega_4/\omega_3}$ becomes $Q_D=e^{2\pi i\omega_3/\omega_4}=e^{-\beta\omega_3}$. Together with the two rotation parameters, the full parameter map is
\begin{equation}
 \left(\frac{\omega_1}{\omega_3},\frac{\omega_2}{\omega_3},
       -\frac{\omega_4}{\omega_3};\frac{h}{\omega_3}\right)
 \longmapsto
 (\tau_1,\tau_2,\tau_3;z).
 \label{eq:dual-period-frame}
\end{equation}
The last entry applies to each gauge or flavor chemical potential $h$. We explain below how supersymmetry on $\mathbb S^5$ relates $h$ to the physical flavor mass.

Writing $\boldsymbol\tau=(\tau_1,\tau_2,\tau_3)$ and suppressing the classical and anomaly factors, we propose the three-to-one map
\begin{equation}
 \prod_{j=1}^{3}\bigl(Z_{\rm pert}^{(j)}Z_{\rm inst}^{(j)}\bigr)
 \quad\xrightarrow{\ S\ }\quad
 Z_{\rm pert}^{D}(\boldsymbol\tau;z)\,Z_{\rm inst}^{D}(\boldsymbol\tau;z).
 \label{eq:three-to-one}
\end{equation}
Here we obtain $Z_{\rm pert}^{D}$ and $Z_{\rm inst}^{D}$ by evaluating the same perturbative and instanton partition functions on $\mathbb R^4\times\mathbb S^1$ as at the third fixed point, with the $S$-transformed parameters $(\tau_1,\tau_2,\tau_3;z)$ in \eqref{eq:dual-period-frame}.
Figure~\ref{fig:blocks} illustrates the geometry of this three-to-one map.
For a single free $(2,0)$ tensor multiplet, the partition function obtained by combining the three fixed-point contributions and removing the vacuum factor reproduces the 6d superconformal index \cite{Kim:2012qf}, which provides an Abelian check of this duality map.

\paragraph{The $\mathbb S^5\times\mathbb S^1$ partition function in the 6d frame.}
We write the partition function in the 6d dual frame using the effective description on the tensor branch. In this description $Z_{\rm pert}^{D}$ includes the perturbative contributions of all tensor, vector, and hypermultiplets present on the tensor branch. The dual instanton contribution has an expansion in self-dual strings wrapping the torus of modulus $\tau_3=\omega_3/\omega_4$, and we write $w=\omega_3$.

Including the classical action and the anomaly factors, we propose
the following expression for the partition function,
\begin{equation}
 Z_{\mathbb S^5\times \mathbb S^1}=e^{-\beta E_0}\I=\oint d\mu_G(\boldsymbol\theta)\, Z_{\rm pert}^{D}(\boldsymbol\theta)
 \int_\Gamma d\nu_T(\boldsymbol\phi;\boldsymbol\theta)
 \sum_{\boldsymbol k\ge0} e^{-\boldsymbol k\cdot\boldsymbol\phi}
 C_{\boldsymbol k}^{D}(\boldsymbol\theta)\, \mathcal I^{\mathrm{ws}}_{\boldsymbol k}(\boldsymbol\theta,\boldsymbol m;\boldsymbol\omega) .
 \label{eq:dual-index-integral}
\end{equation}
Here the variables $\boldsymbol\phi$ are the noncompact tensor scalar zero modes, while $\boldsymbol\theta$ parametrizes the gauge holonomy around the index circle. We write the rotation, flavor, and gauge fugacities as
\begin{equation}
 (u,v,p)=(e^{-\beta\omega_1},e^{-\beta\omega_2},e^{-\beta w}),
 \qquad x_A=e^{-\beta m_A},\qquad a_j=e^{i\theta_j},
\end{equation}
where $w=\omega_3$ and $m_A$ are the flavor mass parameters.

In the sector of string charge $\boldsymbol k$\footnote{The string charge $\boldsymbol k=(k_1,\dots,k_T)$ records the charges of a string under the self-dual two-form fields $B^i$ of the $T$ tensor multiplets, measured by the fluxes of their field strengths through a three-sphere surrounding the string. The charges are integers, paired by the Dirac pairing $\Omega$ defined below. In F-theory, a string of charge $\boldsymbol k$ is a D3-brane wrapped on the curve $\sum_ik_iC_i$ in the base. When the curve $C_i$ carries a gauge algebra, the Green--Schwarz coupling makes an instanton of this algebra in the four transverse directions a string of unit charge on $C_i$, so $k_i$ is the instanton number. For the $(2,0)$ theory of type $A_{N-1}$, $k_i$ is the number of M2-branes stretched between the $i$-th and $(i+1)$-th M5-branes. BPS strings have $k_i\geq0$, and their tension is $\boldsymbol k\cdot\boldsymbol\phi$.}, we write the partition function of the worldsheet $(0,4)$ SCFT in the dual background as $\mathcal Z_{\boldsymbol k}=C_{\boldsymbol k}^{D} \mathcal I^{\mathrm{ws}}_{\boldsymbol k}$, with the worldsheet index $\mathcal I^{\mathrm{ws}}_{\boldsymbol k}$ defined in \eqref{eq:shifted-winding-weight}.\footnote{To compare with the 5d BPS spectrum or, equivalently, the Gopakumar--Vafa invariants of the associated Calabi--Yau threefolds, we first write $\mathcal I^{\mathrm{ws}}_{\boldsymbol k}$ in terms of the elliptic genus $\mathcal E_{\boldsymbol k}$ and use its $S$-dual. For examples of the comparison with topological string amplitudes, see~\cite{Haghighat:2013gba} for M-strings and~\cite{Kim:2014dza} for E-strings.  Under this modular transform, the Jacobi factor of the elliptic genus contributes $\exp[\beta\omega_1\omega_2\,\boldsymbol k^T\Omega\boldsymbol k/(2w)]$, which precisely cancels the term quadratic in the string charges in $C_{\boldsymbol k}^{D}$. Terms linear in the charges can be absorbed into the winding fugacities. This is consistent with the interpretation of the Gopakumar--Vafa invariants as counting 5d BPS particles in the frame related to 6d counting by $S$-transform.} We evaluate the 2d supersymmetric Casimir factor $C_{\boldsymbol k}^D=e^{-\beta E_{\mathrm{ws}}(\boldsymbol k)}$ in \eqref{eq:2d-Casimir}.

In \eqref{eq:dual-index-integral} $E_0$ is the 6d supersymmetric Casimir energy on the squashed $\mathbb S^5$ in the chosen background \cite{Bobev:2015kza}. The vacuum contributes $e^{-\beta E_0}$ to the partition function and has unit weight in the index. The perturbative determinant $Z_{\rm pert}^{D}$ includes the exponential factor from regularizing the one-loop determinants of the massless fields. It encodes their one-loop anomalies. As we show below, in the zero-string sector the Green--Schwarz contribution from the tensor integral cancels the gauge-holonomy dependence of this regularization exponent. The remaining background terms give the vacuum factor $e^{-\beta E_0}$.

We use the tensor charge pairing to identify the real charge space with its dual. For charges $\boldsymbol k,\boldsymbol l$ the inner product is $\boldsymbol k\cdot\boldsymbol l=\boldsymbol k^T\Omega\boldsymbol l$, with tensor intersection form $\Omega_{ij}=-C_i\cdot C_j$ in the basis of tensor charges. We write the tensor parameter $\boldsymbol\phi$ and Green--Schwarz four-forms in the dual basis. A charge $\boldsymbol k$ pairs with a dual quantity $a$ as $\boldsymbol k\cdot a=\sum_i k_i a_i$, and two dual quantities pair as $a\cdot b=a^T\Omega^{-1}b$.

\paragraph{Flavor mass shifts.}
To preserve the supercharge $Q$ under the rotations of $\mathbb S^5$ that enter the index, we turn on an $\SU(2)_R$ holonomy along the 6d circle. Consider the rotation of the third complex plane. Since $Q$ has $(J_3,R)=(-\tfrac12,\tfrac12)$, a rotation by an angle $\varphi_3$ gives $Q$ a phase $e^{-i\varphi_3/2}$, which the R-symmetry rotation $e^{i\varphi_3 R}$ cancels. The combined rotation is generated by $K=J_3+R$. At $\varphi_3=2\pi$ the R-symmetry rotation is the nontrivial central element of $\SU(2)_R$, and we find
\[
 e^{2\pi iK}=(-1)^F e^{2\pi iR}
 =\begin{cases}
 +1 & \text{on vector and tensor multiplets},\\
 -1 & \text{on hypermultiplets}.
 \end{cases}
\]
In a vector multiplet the gauge field is an $\SU(2)_R$ singlet, while the gauginos form a doublet. The two signs therefore cancel on the gauginos, just as they do on $Q$. In a hypermultiplet the scalars form a doublet and their fermionic partners are singlets. The hypermultiplet thus acquires a minus sign from the $K$ rotation.

To make the supersymmetric rotation $2\pi$-periodic, we must compensate the minus sign on the hypermultiplets by a gauge or flavor transformation~\cite{Heckman:CenterFlavor}. Suppose there is a flavor generator $F_A$ such that $e^{-i\pi F_A}$ acts as $-1$ on hypermultiplets and $+1$ on vector and tensor multiplets. We then accompany the rotation around the angular circle by this $\mathbb Z_2$ flavor twist. At the third fixed point, the twist acts on the fugacity for unit flavor charge as
\[
 e^{2\pi i m/w}\ \longmapsto\ -e^{2\pi i m/w}
 =e^{2\pi i(m+w/2)/w}.
\]
Thus the twist shifts the flavor mass from $m$ to $M=m+w/2$ in the fixed-point partition function. The same shifted mass enters the dual partition function after the $S$-transformation.

Equivalently, the combined rotation is generated by $\widehat K=K-F_A/2$, which commutes with $Q$ and satisfies $e^{2\pi i\widehat K}=1$ on all tensor-branch fields. The same mass shift follows from
\[
 wK+mF_A=w\widehat K+MF_A.
\]
For each flavor generator $F_A$ used in the twist, we therefore evaluate the R--R elliptic genus at
\begin{equation}
 M_A=m_A+\frac{w}{2},\qquad
 \widetilde x_A=e^{-\beta M_A}=\sqrt p\,x_A.
 \label{eq:flavor-shift}
\end{equation}
We keep the physical masses $m_A$ in the six-dimensional index. Related half-integer shifts appear in the flavor twist along the Hopf fiber of $\mathbb S^5$~\cite{Kim:2013nva} and in the flux quantization for hypermultiplets in blowup equations~\cite{Kim:2020hhh}.

\paragraph{Boundary conditions in the elliptic genus.}
When a flavor rotation compensates the minus sign on the hypermultiplets, we evaluate the Ramond--Ramond (R--R) elliptic genus at the shifted mass $M=m+w/2$. Since the $S$-transformation exchanges the two cycles of the worldsheet torus, the flavor twist becomes a boundary condition along the spatial circle. The shift $x_D=e^{-\beta M}=\sqrt p\,x$ changes the mode numbers of the left-moving matter fermions of flavor charge $\pm1$ from integers to half-integers. It thus implements the antiperiodic boundary condition without any further change of spin structure.

For an unpaired half-hypermultiplet with no continuous flavor symmetry, no such mass shift is available. We must instead turn on a $\mathbb Z_2$ gauge holonomy associated with a central element of the gauge group that acts as $-1$ on the half-hypermultiplet. To implement the same antiperiodic boundary condition on the corresponding left-moving matter fermions while keeping the right-moving fermions periodic, we use the Neveu-Schwarz-Ramond (NS-R) sector of the dual elliptic genus~\cite{DelZotto:2018tcj,JaramilloDuque:Affine}.
For example, the $E_7$ theory with a single half-hypermultiplet in the $\mathbf{56}$ admits no continuous flavor mass parameter. The nontrivial element of the center of $E_7$ acts as $-1$ on the $\mathbf{56}$ and thus provides the required gauge holonomy. The appropriate dual elliptic genus is then the one in the NS-R sector, at fixed gauge fugacities. 

In both cases, we evaluate the worldsheet supersymmetric Casimir energy at the physical chemical potentials appearing in the six-dimensional index. We will explain below how the choice of boundary conditions enters the relation between the worldsheet index and the elliptic genus.

\paragraph{The tensor integral.}
We now perform the tensor integral in \eqref{eq:dual-index-integral} at each fixed string charge $\boldsymbol k$. Since the worldsheet partition function is independent of $\boldsymbol\phi$, the tensor scalars enter only through the measure $d\nu_T$ and the winding factor $e^{-\boldsymbol k\cdot\boldsymbol\phi}$.
We first integrate over $\boldsymbol\phi$ at fixed gauge holonomy $\boldsymbol\theta$. This is because the Green--Schwarz contribution from the tensor integral must cancel the factorized gauge anomaly of the one-loop determinant before we can consistently integrate over the compact gauge holonomies.

The tensor measure is
\begin{equation}
 d\nu_T(\boldsymbol\phi;\boldsymbol\theta)
 =d\boldsymbol\phi\,
 e^{-S_{\rm cl}(\boldsymbol\phi)-S_{\rm GS}(\boldsymbol\phi;\boldsymbol\theta)} ,
\end{equation}
with
\begin{equation}
 S_{\rm cl}(\boldsymbol\phi)
 =\frac{w}{2\beta\omega_1\omega_2}\,
    (\boldsymbol\phi\cdot\boldsymbol\phi),
 \qquad
 S_{\rm GS}(\boldsymbol\phi;\boldsymbol\theta)
 =\frac{1}{\omega_1\omega_2}\,
    \boldsymbol\phi\cdot\boldsymbol I^S(\boldsymbol\theta),
\end{equation}
where $I_i^S$ is the equivariant value of the $i$-th Green--Schwarz four-form evaluated on the $\mathbb S^5$ background with squashing parameters $\omega_1,\omega_2,w$ at fixed gauge holonomy. The quadratic and linear terms originate from the circle reduction of the tensor kinetic term and the supersymmetric Green--Schwarz coupling, respectively \cite{Kim:2020hhh}. In sphere variables the common volume factor is $1/(\omega_1\omega_2\omega_3)$, as in the localized five-sphere action \cite{Kim:2012qf} and the equivariant integral of the anomaly polynomial \cite{Bobev:2015kza}. We define $I_i$ as the four-form that couples to the tensor gauge field $B_i$ through $\sum_i B^i\wedge I_i$. In this convention the Green--Schwarz contribution to the anomaly polynomial is $I_8^{\rm GS}=\tfrac12\boldsymbol I\cdot\boldsymbol I$, with the wedge product understood \cite{Kim:2016foj}.

To evaluate the Green--Schwarz term $S_{\rm GS}$, we first read the four-form $I_i$ from the tensor-branch quiver description and then evaluate it on the sphere background. Consider a tensor charge $C_i$ of self-intersection $-n_i$. Writing $\mathfrak g_i$ for the gauge algebra on this tensor multiplet, we decompose $I_i$ into its R-symmetry, gravitational, and gauge and flavor contributions as $I_i=r_i c_2(R)+t_i p_1(T)+\mathcal Q_i$. For simple gauge and flavor factors the coefficients are \cite{Kim:2016foj,Shimizu:2016lbw}
\begin{equation}
 r_i=h_i^\vee,\qquad t_i=\frac{n_i-2}{4},\qquad
 \mathcal Q_i=\sum_A b_{iA}\,\frac14\Tr F_A^2 .
\end{equation}
Here $h_i^\vee$ is the dual Coxeter number of $\mathfrak g_i$, with $h_i^\vee=1$ for E-string and M-string. The index $A$ runs over all simple gauge and flavor factors. For a gauge factor supported on $C_j$, the coefficient
is $b_{ij}=\Omega_{ij}=-C_i\cdot C_j$.  For a flavor factor supported on a non-dynamical tensor with charge $D_A$, $b_{iA}=-C_i\cdot D_A$ in its primitive normalization. 
We normalize the trace so that $\tfrac14\int\Tr F_A^2=1$ on a unit instanton.

The Green--Schwarz four-forms are evaluated on the original six-dimensional background. Recall that the flavor mass shift compensates for the redefinition of the rotation generator, leaving the equivariant generator unchanged, i.e., $w\widehat K+MF_A=w(J_3+R)+mF_A$.
We therefore evaluate the flavor characteristic classes at the physical mass $m$, consistent with gauge anomaly cancellation. We denote equivariant evaluation in the supersymmetric background of the six-dimensional index by $|_{\rm index}$. The coefficient entering $S_{\rm GS}$ is
\begin{equation}
\label{eq:anomaly-4form}
 I_i^S\equiv I_i|_{\rm index}=-h_i^\vee\left(\frac{\omega_1+\omega_2+\omega_3}{2}\right)^2
 +\frac{n_i-2}{4}\sum_{j=1}^3\omega_j^2
 +\sum_A b_{iA}\left.\frac14\Tr F_A^2\right|_{\xi_A},
\end{equation}
where $\xi_A$ stands for the gauge parameters $\boldsymbol a$ or the flavor masses $\boldsymbol m$. These enter additively and are related to the gauge fugacities by $a_j=e^{-\beta(\boldsymbol a)_j}=e^{i\theta_j}$. For $\SU(N)$ the last characteristic class evaluates to $-\tfrac12\sum_b \xi_{A,b}^2$ with $\sum_b \xi_{A,b}=0$.

The string expansion is defined in the chamber $\phi_i>0$, where all the self-dual BPS strings have positive tension. We propose to perform the tensor integral over the full real contour $\Gamma=\mathbb R^T$ at each fixed winding.

To motivate this prescription, we first note that the insertion of $e^{-\boldsymbol k\cdot\boldsymbol\phi}$ simply shifts the Green--Schwarz source in the vacuum integral as
\[
 \boldsymbol I^S\longrightarrow
 \boldsymbol I^S+\omega_1\omega_2\Omega\boldsymbol k .
\]
This shift has a natural interpretation in terms of the Bianchi identity in the presence of self-dual strings \cite{Kim:2016foj,Shimizu:2016lbw}. The Poincar\'e dual of the string worldsheet restricts to the Euler class of its normal bundle, whose equivariant value is $\chi_4(N)=\omega_1\omega_2$.
Since the effect of the strings on the tensor integral is entirely encoded in this shift, we use the same integration contour for all winding sectors. The loci $\phi_i=0$, where the strings become tensionless, are then internal to the integration domain. We assume that there are no additional contributions localized at these loci.

We can implement this prescription by analytic continuation starting in the chamber $\operatorname{Re}\phi_i>0$. We first take $D=\beta\omega_1\omega_2/w$ to be real and negative, so that the Gaussian converges along the vertical contours $\phi_i=c_i+i s_i$ with $c_i>0$ and $s_i\in\mathbb R$. At fixed winding the integrand is entire in $\boldsymbol\phi$. We can therefore continue $D$ to positive values, rotating the contours about $c_i$ to keep the Gaussian convergent until they lie along the real axes. Since we do this separately for each winding, we never need the string expansion to converge at negative tension.

We further justify this prescription in Appendix~\ref{app:tensor-contour}. For the $(2,0)$ theory of type $A_{N-1}$, integrating over the full real contour amounts to summing over all Weyl chambers corresponding to the different orderings of the M5-branes. This reproduces the Cartan integral of the localized $\mathbb S^5$ partition function in the chiral-algebra limit and gives the full Gaussian integral at each winding for generic masses. For tensor-branch quivers with a gauge algebra on each curve, we show that large gauge invariance determines the same Gaussian integral, including the vacuum contribution, up to an overall normalization.

Since $\Omega$ is positive definite, the real Gaussian converges for $\beta,\omega_1,\omega_2,w>0$. Completing the square gives
\begin{align}
 \mathcal G_{\boldsymbol k}(\boldsymbol\theta)
 &\equiv\int_\Gamma d\nu_T\,e^{-\boldsymbol k\cdot\boldsymbol\phi}\nonumber\\
 &=\int_\Gamma d\boldsymbol\phi\,\exp\!\left[
 -\frac{w\,(\boldsymbol\phi\cdot\boldsymbol\phi)}{2\beta\omega_1\omega_2}
 -\frac{\boldsymbol\phi\cdot\boldsymbol I^S}{\omega_1\omega_2}
 -\boldsymbol k\cdot\boldsymbol\phi\right]\nonumber\\
 &=\underbrace{\mathcal N_{\rm G}\exp\!\left[
 \frac{\beta(\boldsymbol I^S\cdot\boldsymbol I^S)}{2w\omega_1\omega_2}
 \right]}_{\displaystyle \mathcal G_0(\boldsymbol\theta)}
 \exp\!\left[\frac{\beta}{w}\left(\boldsymbol k\cdot\boldsymbol I^S+
 \frac{\omega_1\omega_2}{2}(\boldsymbol k\cdot\boldsymbol k)\right)\right].
 \label{eq:tensor-gaussian-evaluated}
\end{align}
Here $\mathcal N_{\rm G}=\int_\Gamma d\boldsymbol\phi\,e^{-S_{\rm cl}}$ is independent of the holonomy and the string charge. We absorb this common constant into the normalization of the zero-mode measure, keeping the full Green--Schwarz factor in $\mathcal G_0$. The integral thus reproduces the equivariant Green--Schwarz contribution on the squashed sphere,
\begin{equation}
 \log\frac{\mathcal G_0}{\mathcal N_{\rm G}}
 =\frac{\beta}{\omega_1\omega_2\omega_3}\,I_8^{\rm GS}\big|_{\rm index},
 \qquad I_8^{\rm GS}\big|_{\rm index}=\tfrac12\,\boldsymbol I^S\cdot\boldsymbol I^S.
\end{equation}
The regularized one-loop determinant of the tensor, vector, and hypermultiplets on the tensor branch contributes $I_8^{\rm 1\text{-}loop}\big|_{\rm index}$ with the same prefactor. In the sum $(I_8^{\rm 1\text{-}loop}+I_8^{\rm GS})\big|_{\rm index}$, all terms involving the dynamical gauge fields cancel at fixed holonomy. The Green--Schwarz mechanism therefore cancels the local gauge anomaly before we integrate over the gauge holonomies. The remaining polynomial depends only on the background curvature and the $\SU(2)_R$ and flavor fields. By 't Hooft anomaly matching on the tensor branch, this sum of the one-loop and Green--Schwarz contributions is precisely the anomaly polynomial $I_8^{\rm full}$ of 6d SCFT at the conformal point \cite{Ohmori:2014kda}. Its equivariant integral on the squashed-sphere background gives the supersymmetric Casimir energy with the convention $Z=e^{-\beta E_0}\I$ \cite{Bobev:2015kza},
\begin{equation}
 I_8^{\rm full}=I_8^{\rm 1\text{-}loop}+I_8^{\rm GS},\qquad
 E_0=-\frac{I_8^{\rm full}|_{\rm index}}{\omega_1\omega_2\omega_3}.
\end{equation}
In this background the tangent Chern roots are $\omega_1,\omega_2,\omega_3$, the R-symmetry background gives $c_2(R)|_{\rm index}=-(\omega_1+\omega_2+\omega_3)^2/4$, and the flavor characteristic classes are evaluated at the physical masses $m_A$. The denominator is the equivariant Euler class of the three rotation planes. The resulting factor $e^{-\beta E_0}$ is independent of the gauge holonomy and common to every winding sector in \eqref{eq:dual-index-integral}.

\paragraph{Anomaly inflow and the winding weights.}
The two charge-dependent terms in the last line of \eqref{eq:tensor-gaussian-evaluated} encode anomaly inflow onto the self-dual string.
With our convention for the anomaly inflow, the bulk and worldsheet anomaly polynomials obey \cite{Shimizu:2016lbw,Kim:2016foj}
\begin{equation}
 I_4^{\rm ws}(\boldsymbol k)=-I_4^{\rm inflow}(\boldsymbol k)
 =\boldsymbol k\cdot\boldsymbol I+
 \tfrac12(\boldsymbol k\cdot\boldsymbol k)\,\chi_4(N).
\end{equation}
On the string worldsheet the six-dimensional tangent bundle splits into the tangent and normal bundles. Thus $p_1(T)|_{\rm index}=w^2+\omega_1^2+\omega_2^2$ and $\chi_4(N)|_{\rm index}=\omega_1\omega_2$. The term linear in $\boldsymbol k$ in \eqref{eq:tensor-gaussian-evaluated} comes from the cross term between the Green--Schwarz coupling and the string source. The square of the source gives the normal Euler term, including the mixed terms between different strings.

We can now compare the tensor integral directly with the worldsheet supersymmetric Casimir energy. Following the two-dimensional analysis of~\cite[Sec.~5]{Bobev:2015kza}, applied here to the $(0,4)$ worldsheet theory, we evaluate the worldsheet anomaly polynomial in the same background as the tensor integral, at fixed gauge holonomy and physical masses $m_A$. With $e=(\omega_1+\omega_2)/2$, the combination $J_3+R$ fixes $c_2(R)|_{\rm index}=-(e+w/2)^2$. The Euler weight of the worldsheet plane is $w$, so
\begin{equation}
 E_{\mathrm{ws}}(\boldsymbol k)
 =\frac{I_4^{\rm ws}(\boldsymbol k)|_{\rm index}}{w}
 =\frac{1}{w}\left(\boldsymbol k\cdot\boldsymbol I^S+
 \frac{\omega_1\omega_2}{2}\boldsymbol k\cdot\boldsymbol k\right).
 \label{eq:2d-Casimir}
\end{equation}
Both terms enter the tensor integral with a positive sign in the exponent and the Casimir factor $C_{\boldsymbol k}^D=e^{-\beta E_{\mathrm{ws}}(\boldsymbol k)}$ with the opposite sign. Thus, on our Gaussian contour, the anomaly inflow factor precisely cancels the worldsheet Casimir factor as expected,
\begin{equation}
 \mathcal G_{\boldsymbol k} C_{\boldsymbol k}^D
 =\mathcal G_0\,e^{\beta E_{\mathrm{ws}}(\boldsymbol k)}
             e^{-\beta E_{\mathrm{ws}}(\boldsymbol k)}
 =\mathcal G_0 .
 \label{eq:tensor-moment}
\end{equation}
This cancellation holds at each winding before the gauge integral. The common factor $\mathcal G_0$ combines with the regularization factor in $Z_{\rm pert}^D$ to give $e^{-\beta E_0}$. After extracting this six-dimensional vacuum factor, the string contribution to the index is simply $\mathcal I^{\mathrm{ws}}_{\boldsymbol k}$ as presented in \eqref{eq:master}.

\paragraph{From the worldsheet index to the elliptic genus.}
We now determine the winding weights $X_{*,i}$ in \eqref{eq:shifted-winding-weight} by comparing two expressions for the same worldsheet partition function, one in terms of the worldsheet index $\mathcal I^{\mathrm{ws}}_{\boldsymbol k}$ and the other in terms of the ordinary elliptic genus $\mathcal E_{\boldsymbol k}$.
In \eqref{eq:2d-Casimir} we evaluate the worldsheet anomaly polynomial on $\mathbb R^2$ with rotation parameter $w$~\cite{Bobev:2015kza}. The supersymmetric rotation generated by $J_3+R$ shifts the R-symmetry chemical potential from $e$ to $e+w/2$.

For the ordinary elliptic genus, we use $|_{\rm genus}$ to denote the evaluation of the same anomaly polynomial that gives the quadratic form in the chemical potentials governing its modular anomaly~\cite{DelZotto:2016pvm,Gu:2019dan}. The genus counts right-moving Ramond ground states on a flat torus~\cite{Haghighat:2013gba,Kim:2014dza}. In this description the R-symmetry chemical potential is $e$, and $w$ enters the torus modulus through $p=e^{-\beta w}$ without a separate rotation of the worldsheet tangent plane. Thus
\begin{align}
 c_2(R)|_{\rm index}&=-\left(e+\frac w2\right)^2,&p_1(T_{\rm ws})|_{\rm index}&=w^2,\nonumber\\
 c_2(R)|_{\rm genus}&=-e^2,&p_1(T_{\rm ws})|_{\rm genus}&=0 .
\end{align}
The difference in the R-symmetry backgrounds reflects the shift in R-charge under right-moving spectral flow, which maps the BPS states counted by the index to Ramond ground states (Appendix~\ref{app:ws-flow}). When a flavor twist is available, we can further express the NS-R genus in terms of the R-R genus evaluated at $M_A=m_A+w/2$, where $m_A$ are the physical masses in the index.

For each elementary string of charge $\boldsymbol e_i$, we determine the leading exponent $\epsilon_i$ after implementing the flavor shifts at fixed physical fugacities,
\[
 \mathcal E_{\boldsymbol e_i}=p^{\epsilon_i}\big(\mathcal E_{\boldsymbol e_i}^{(0)}+\cdots\big).
\]
For this elementary string, \eqref{eq:shifted-winding-weight} reduces to
\begin{equation}
 \mathcal I^{\mathrm{ws}}_{\boldsymbol e_i}
 =X_{*,i}\mathcal E_{\boldsymbol e_i},\qquad X_{*,i}=e^{-\beta\lambda_{*,i}}.
 \label{eq:Ews-rule}
\end{equation}
To extract $X_{*,i}$ we express the same worldsheet partition function in the theta-function convention~\cite{DelZotto:2016pvm,Gu:2019dan},
\[
 C_{\boldsymbol e_i}^D\mathcal I^{\mathrm{ws}}_{\boldsymbol e_i}
 =\exp\!\left[-\frac{\beta}{w}I_4^{\rm ws}(\boldsymbol e_i)\big|_{\rm genus}\right]\mathcal E_{\boldsymbol e_i}.
\]
Since $\mathcal E_{\boldsymbol e_i}$ already includes the vacuum factor $p^{\epsilon_i}$, comparing the two expressions for the partition function directly gives the winding weight. The gauge and normal-bundle terms cancel in the difference, and we find
\begin{equation}
 \begin{aligned}
 w\lambda_{*,i}
 &=I_4^{\rm ws}(\boldsymbol e_i)\big|_{\rm genus}
   -I_4^{\rm ws}(\boldsymbol e_i)\big|_{\rm index}\\
 &=h_i^\vee e\,w+\left(\frac{h_i^\vee}{4}-t_i\right)w^2
   +\Delta\mathcal Q_i ,
 \end{aligned}
 \label{eq:lambda-general}
\end{equation}
where $t_i=(n_i-2)/4$ and $\Delta\mathcal Q_i=\mathcal Q_i|_{\rm genus}-\mathcal Q_i|_{\rm index}$. Thus the winding weight of each elementary string is determined entirely by its anomaly polynomial once the boundary conditions of the elliptic genus are specified.

Consider first the case without flavor shifts, so that $\Delta\mathcal Q_i=0$. The right-moving small $\mathcal N=4$ superconformal algebra has an $\SU(2)_R$ current algebra at level $h_i^\vee$. Together with the gravitational anomaly, this determines the central charges, including the center-of-mass contribution~\cite{Kim:2016foj,Shimizu:2016lbw,DelZotto:2018tcj},
\[
 c_R=6h_i^\vee,\qquad c_L-c_R=-24t_i=6(2-n_i).
\]
If the left-moving vacuum paired with a right-moving Ramond ground state contributes to the elliptic genus, its leading power of $p$ is determined by the left-moving vacuum energy,
\begin{equation}
 \epsilon_i=-\frac{c_L}{24}=t_i-\frac{h_i^\vee}{4}.
\end{equation}
Substituting in \eqref{eq:lambda-general}, we find
\begin{equation}
 \lambda_{*,i}=h_i^\vee e-\epsilon_i w,\qquad X_{*,i}=p^{-\epsilon_i}(uv)^{h_i^\vee/2}.
 \label{eq:hvee-weight}
\end{equation}
For the E-string, $h^\vee=n=1$ gives $c_L=12$ and $\epsilon_i=-1/2$, in agreement with \eqref{eq:Eframes}. Thus $X_*=\sqrt{uvp}$.  

Now consider the flavor shift $M=m+w/2$. Let $k_F$ denote the level of the worldsheet flavor current, normalized so that its contribution to $\mathcal Q_i$ is $k_Fm^2/2$. The shift gives
\[
 \Delta\mathcal Q_i=\frac{k_F}{2}(M^2-m^2)
 =\frac{k_F}{2}mw+\frac{k_F}{8}w^2.
\]
When the flavor spectral flow implements the boundary conditions described above, the NS-R and R-R elliptic genera are related by
\[
 \mathcal E_{\rm NS\text{-}R}(x)
 =p^{k_F/8}x^{k_F/2}
 \mathcal E_{\rm R\text{-}R}(\sqrt p\,x),
 \qquad x=e^{-\beta m}.
\]
If the left-moving vacuum contributes, the NS-R genus starts at $p^{-c_L/24}$. The leading exponent of the shifted R-R genus is therefore $\epsilon_i=-c_L/24-k_F/8$. Equation~\eqref{eq:lambda-general} then gives
\begin{equation}
 \lambda_{*,i}=h_i^\vee e+\frac{k_F}{2}m-\epsilon_i w,\qquad
 X_{*,i}=p^{-\epsilon_i}(uv)^{h_i^\vee/2}x^{k_F/2}.
 \label{eq:flavor-winding-weight}
\end{equation}
Together with \eqref{eq:hvee-weight}, this gives the winding weights for the elliptic genera listed in Table~\ref{tab:dictionary}.

For an M-string in the $(2,0)$ theory of type $A_{N-1}$, the center of $\SU(2)_F$ supplies the required flavor twist~\cite{Heckman:CenterFlavor}. Since $I_i=c_2(R)-c_2(F)$ with $c_2(F)|_{\rm index}=-m^2$, we have $h_i^\vee=1$, $t_i=0$ and $k_F=2$. It follows from \eqref{eq:flavor-winding-weight} that
\begin{equation}
 X_{*,i}=\sqrt{uvp}\,\mu,\qquad \mu=e^{-\beta m}.
 \label{eq:winding-weight-tilde}
\end{equation}
This agrees with the Coulomb parameter specialization used in~\cite{Okazaki:2026gwj,Bullimore:2026itn}.

For a minimal $(1,0)$ theory with pure gauge algebra $\mathfrak g$ on a tensor of self-intersection $-n$, $h^\vee=3(n-2)$. Then $c_R=6h^\vee$, $c_L=4h^\vee$ and $\epsilon_i=-h^\vee/6$, the vacuum energy factor $p^{-h^\vee/6}$ of the elliptic genus including the center of mass \cite{DelZotto:2018tcj}. Explicitly, \eqref{eq:2d-Casimir} reads
\begin{equation}
 w E_{\mathrm{ws}}=-h^\vee(e+w/2)^2+\frac{n-2}{4}(\omega_1^2+\omega_2^2+w^2)
 +\mathcal Q_1|_{\boldsymbol a}+\frac n2\omega_1\omega_2 .
\end{equation}
Comparing with the genus at $c_2(R)|_{\rm genus}=-e^2$ and $p_1(T_{\rm ws})|_{\rm genus}=0$ gives
\begin{equation}
 \lambda_*=h^\vee(e+w/6),\qquad X_*=e^{-\beta\lambda_*}=p^{h^\vee/6}(uv)^{h^\vee/2}.
 \label{eq:pure-winding}
\end{equation}
Up to a flavor factor and the normalization of the genus, the weight $(uv)^{h^\vee/2}$ appears in every row of Table~\ref{tab:dictionary}.

\paragraph{Several strings.}
For a general string charge $\boldsymbol k$, the tensor integral cancels the full worldsheet Casimir factor as in \eqref{eq:tensor-moment}, including the mixed terms between different tensors. To see why the elementary weights suffice in \eqref{eq:shifted-winding-weight}, recall that the only term quadratic in $\boldsymbol k$ in the worldsheet anomaly polynomial is proportional to $\chi_4(N)$. Its value is the same in both backgrounds. The difference of the two anomaly evaluations is therefore linear in $\boldsymbol k$, so each string of type $i$ contributes a factor $X_{*,i}$. Any additional power of $p$ due to binding is already included in $\mathcal E_{\boldsymbol k}$.

\paragraph{Gauge holonomy integral.}
Consider a tensor-branch quiver with $T$ tensor multiplets and gauge group $G=\prod_\alpha G_\alpha$, where $\alpha$ runs over the gauge nodes. Having performed the tensor integral, we sum over the string charges and integrate over the gauge holonomies on the unit circles with the Haar measure. We obtain
\begin{align}
 \I&=\oint_G d\mu_G(a)\,\PE[f_{\rm pert}(a,x)]
 \sum_{\boldsymbol k\in\mathbb Z_{\geq0}^{T}}
 \mathcal I^{\mathrm{ws}}_{\boldsymbol k}(a,x;u,v,p)
 \nonumber\\
 &=\oint_G d\mu_G(a)\,\PE[f_{\rm pert}(a,x)]
 \sum_{\boldsymbol k\in\mathbb Z_{\geq0}^{T}}
 \left(\prod_{i=1}^T X_{*,i}^{k_i}\right)
 \mathcal E_{\boldsymbol k}(a,\widetilde x;u,v,p).
 \label{eq:master}
\end{align}
Here $x$ denotes the physical flavor fugacities and $\widetilde x$ denotes the flavor fugacities entering the elliptic genus, with the half-period shifts in \eqref{eq:flavor-shift} whenever required. The integration over gauge holonomies with the Haar measure $d\mu_G(a)=\prod_\alpha d\mu_{G_\alpha}(a_\alpha)$ projects onto gauge singlets at each node. Table~\ref{tab:dictionary} lists the flavor shifts and winding weights used to convert the elliptic genera to the worldsheet indices in \eqref{eq:shifted-winding-weight}. In all the examples below, the winding weight $X_{*,i}$ precisely cancels the vacuum energy factor $p^{\epsilon_i}$ of the elliptic genus, so that the one-string worldsheet index $\mathcal I^{\mathrm{ws}}_{\boldsymbol e_i}$ starts at order $p^0$.

\begin{table}[t]\centering\small\setlength{\tabcolsep}{4pt}
\begin{tabular}{@{}llll@{}}
\toprule
Theory and genus & Frame in $\mathcal E$ & $\epsilon_i$ & $X_*$\\
\midrule
E-string~\cite{Kim:2014dza} & unshifted & $-1/2$ & $\sqrt{uvp}$\\
$A_{N-1}$ M-strings~\cite{Haghighat:2013gba} & $\mu\to\sqrt p\,\mu$ & $-1/2$ & $\sqrt{uvp}\,\mu$\\
$\SU(3),\SO(8)$~\cite{Kim:2016foj,Haghighat:2014vxa} & unshifted & $-h^\vee/6$ & $p^{h^\vee/6}(uv)^{h^\vee/2}$\\
$F_4,E_6,E_7,E_8$~\cite{Gu:2019dan,Keller:2012da} & unshifted & $-h^\vee/6$ & $p^{h^\vee/6}(uv)^{h^\vee/2}$\\
$G_2+\mathbf7$~\cite{Kim:2018gjo} & $f\to\sqrt p\,f$ & $-1$ & $p(uv)^2 f$\\
$T(2,k)$~\cite{Haghighat:2013tka,Gadde:2015tra} & $c=\sqrt p\,\mu$ & $-k/2$ & $(uvp)^{k/2}\mu^k$\\
$(D_5,D_5)_{\min}$~\cite{Kim:2015fxa} & $x_l\to\sqrt p\,x_l$ & $-2$ & $p^2uv\prod_l x_l^{1/2}$\\
$T(3,2)$~\cite{Gadde:2015tra} & $c=\sqrt p\,\mu$ & $(-1,-1)$ & $uvp\,\mu^2$ per node\\
Rank-two E-string~\cite{Gadde:2015tra,Kim:2015fxa} & $E_8$, $\mu\to\sqrt p\,\mu$ & $(-1/2,-1/2)$ & $\sqrt{uvp},\,\sqrt{uvp}\,\mu$\\
\bottomrule
\end{tabular}
\caption{Conversion from the cited elliptic genera $\mathcal E$ to the worldsheet indices in \eqref{eq:master}. The second column gives the arguments of the genus. The third gives the leading exponent $\epsilon_i$ of each elementary string genus at those arguments, including any shift in the power of $p$. Here $X_*$ is the weight per string multiplying $\mathcal E$ in \eqref{eq:shifted-winding-weight}. For several M-strings the rule applies on each node. The last row lists the E-string and M-string exponents and weights in that order. For $\SU(3)$ we take the sign of the explicit residues as in Appendix~\ref{app:su3}. For $G_2$ an additional factor $(-1)^n$ at winding $n$ converts the sign convention of~\cite{Kim:2018gjo}.}
\label{tab:dictionary}
\end{table}

With $s=uvp$, the perturbative single-letter index is
\begin{align}
 f_{\rm pert}(a,x)&=T f_T+f_V\sum_\alpha\chi_{\rm adj}^{G_\alpha}(a_\alpha)+f_H(a,x),\\
 f_T&=\frac{-uv-up-vp+s}{P},\quad f_V=1-\frac{1+s}{P},\quad f_H(a,x)=\frac{\sqrt{s}}{P}\chi_H(a,x),\nonumber
\end{align}
where $P=(1-u)(1-v)(1-p)$ accounts for the holomorphic derivatives. The character $\chi_H$ sums all hypermultiplet weights, including those of bifundamentals charged under adjacent gauge nodes. In the index \eqref{eq:master}, $\PE[f_{\rm pert}]$ is the perturbative determinant from this letter index with its regularization factor removed.

We note that at fixed winding, the elliptic genus can contain factors such as $(1-p/u)^{-1}$, whose expansion depends on whether we expand first in $p$ or in $u$. We expect this ambiguity to disappear upon summing over all string windings. This can be understood using the dual 5d instanton description of the 6d string partition function. The equivalence of the two descriptions has been extensively checked at the level of refined Gopakumar--Vafa invariants~\cite{Haghighat:2013gba,Huang:2013yta,Kim:2014dza,Gu:2017ccq,Gu:2019pqj,Lee:2020rns,Kim:2020hhh,Duan:2021ges}. Assuming this equivalence, we can use the Laurent polynomiality of the coefficients, Proposition~B.5 of~\cite{BMInst}, to argue that the index of the $(2,0)$ theory of type $A_{N-1}$ is independent of the order of expansion in $u,v,p$. We have also verified this for the rank-one E-string theory using the instanton partition function of the 5d $\Sp(1)$ gauge theory with eight fundamental hypermultiplets~\cite{Kim:2014dza}.\footnote{At each instanton number, we first sum the residues and then set the Coulomb fugacity to $z=\sqrt{uv}\,b_8$, corresponding to $z=p^{-1/2}X_* b_8$ with $X_*=\sqrt{uvp}$. We substitute $b_8=p x_8$ and expand in $p$ at fixed $E_8$ fugacities $x_i$. At each order, the denominators are nonzero at $u=v=0$ and no negative powers of $u$ or $v$ remain. The index thus admits a joint power series expansion in $u,v,p$.} Based on these examples, we expect that the ambiguity in the order of expansion also disappears for other theories once all string contributions are summed over.

In practice, we first expand $\mathcal I^{\mathrm{ws}}_{\boldsymbol k}$ in $p$ at fixed $u,v$. Since $p$ is the elliptic parameter of the worldsheet torus, this expansion organizes the string excitations by their left-moving momentum.
We then collect the contributions from different windings at each order in $p$ and then expand in $u,v$ and project onto gauge singlets.

In the following sections we apply this prescription to a variety of six-dimensional SCFTs. To organize the results in rotation characters $\chi_{a,b}(y)$ with $\SU(3)$ Dynkin labels $(a,b)$, we write $(u,v,p)=q(y_1,y_2,y_3)$ with $y_1y_2y_3=1$.
Table~\ref{tab:checks} summarizes the calculations. We write $N=P\,\PL[\I]$ for the reduced index and $[p^j]N$ for a slice at fixed $u,v$.  Bold numbers denote flavor representations, $\chi_d$ denotes a character of dimension $d$ with its group specified in each example, and $\chi_{a,b}$ denotes a rotation character. In Appendix~\ref{app:su3} we distinguish gauge characters by square brackets.
\begin{table}[t]
\centering\small\setlength{\tabcolsep}{4pt}
\begin{tabular}{@{}llcll@{}}
\toprule
Theory & Gauge algebra & Strings & Degree & Further tests\\
\midrule
E-string & none & 4 & 14 & genus and flux\\
$(2,0)$ $A_1$ & none & residue & 12 & chiral algebra, class $\mathcal S$\\
Minimal $\SU(3)$ & $\mathfrak{su}(3)$ & 13 & 14 & vacuum, genus\\
Minimal $\SO(8)$ & $\mathfrak{so}(8)$ & 3 & 14 & vacuum, genus\\
$F_4,E_6,E_7,E_8$ & $\mathfrak g$ & $1$--$2$ & $14,20,26,36$ & vacuum, two strings\\
$G_2+\mathbf7$ & $\mathfrak g_2$ & 5 & 14 & Higgsing\\
$T(2,2)$ & $\mathfrak{su}(2)$ & 4 & 11 & holography, flows, genus, flux\\
$T(2,3)$ & $\mathfrak{su}(3)$ & 2 & 8 & holography, flows, genus, flux\\
$T(2,4)$ & $\mathfrak{su}(4)$ & 1 & 8 & holography, flows, genus\\
$(D_5,D_5)_{\min}$ & $\mathfrak{sp}(1)$ & 2 & 8 & Higgsing, genus, flux\\
\midrule
Rank-two E-string & none & $(3,6)$ & 7 & flux\\
$T(3,2)$ & $\mathfrak{su}(2)^2$ & 6 & 7 & holography, flows, flux\\
\bottomrule
\end{tabular}
\caption{The upper group has one tensor, the lower group two. Degree refers to the displayed rotation expansion of $P\,\PL[\I]$. The string column gives the winding truncation used in the calculation or its checks, with separate cutoffs for the rank-two E-string and total winding for $T(3,2)$. For the exceptional groups the rotation expansion uses one-string slices. Two-string data test the truncation and the vacuum identity. We specify the scope of each comparison below.}
\label{tab:checks}
\end{table}

\section{Rank-one examples}\label{sec:rank1}
\subsection*{The E-string}\label{sec:Estring}
For the interacting rank-one E-string the tensor branch contains one tensor coupled to strings with $E_8$ flavor symmetry. In terms of fugacities $x_i$ of the $E_8$ Cartan, our index formula~\eqref{eq:master} gives
\begin{equation}
 \I_E=\PE[f_T]\sum_{k\geq0}X_*^k\,\mathcal E_k(p,x;u,v),
 \label{eq:Eframes}
\end{equation}
with $X_*=\sqrt{uvp}$ from \eqref{eq:hvee-weight}. 
Here $\mathcal E_k$ is the elliptic genus of $k$ E-strings computed in~\cite{Kim:2014dza}, used without shifting the $x_i$.

Expanding the index in powers of $q$ with $(u,v,p)=q(y_1,y_2,y_3)$, we obtain
\begin{align}
 \I_E={}&1+q^{3}\mathbf{248}+q^{4}\chi_{1,0}(\mathbf{248}+1)+q^{5}\big[\chi_{2,0}(\mathbf{248}+1)+\chi_{0,1}\big] +q^{6}\big[\chi_{3,0}(\mathbf{248}+1)+\chi_{1,1}\nonumber\\
 &\quad+\mathbf{27000}\big] +q^{7}\big[\chi_{4,0}(\mathbf{248}+1)+\chi_{2,1} +\chi_{1,0}(\mathbf{30380}+\mathbf{27000}+\mathbf{248})\big]\nonumber\\
 &+q^{8}\big[\chi_{5,0}(\mathbf{248}+1) +\chi_{3,1}+\chi_{2,0}(\mathbf{30380}+2\cdot\mathbf{27000}+\mathbf{3875}+2\cdot\mathbf{248}+1)\nonumber\\
 &\quad+\chi_{0,1}(\mathbf{30380}+2\cdot\mathbf{248})\big]+O(q^9).
\end{align}
 The $248$ moment maps contribute at $q^3$ and their derivatives at the next order, where the stress tensor contributes a flavor singlet. The scalar at $q^6$ transforms in the $27000$, as expected after the Joseph relations~\cite{Gaiotto:2009jjh} remove the singlet and the $3875$ from the symmetric square of the adjoint.

To remove the universal contribution of spacetime derivatives, we introduce the reduced index (a related quantity is used in~\cite{Evtikhiev:2017heo})\footnote{The plethystic logarithm $\PL$ is the inverse of the plethystic exponential, $\PL[g]=\sum_{n\ge1}\frac{\mu(n)}{n}\log g(\boldsymbol x^n)$, where $\mu$ is the M\"obius function, so that $\PE\big[\PL[g]\big]=g$.} $N$,
\begin{equation}
 N=P\,\PL[\I],\qquad P=(1-u)(1-v)(1-p).
\end{equation}
We call the coefficient $N|_{p^j}$ of $p^j$ in the expansion of $N$ at fixed $u,v$ the slice $p^j$. The connected $k$-string part of $\PL[\I]$ starts at a power of $p$ that grows with $k$, so each slice receives contributions from finitely many strings and is computed to all orders in $u$ and $v$. The Riemann--Roch reduction of Sections~\ref{sec:genus} and~\ref{sec:flux} uses exactly such towers in one rotation fugacity at fixed order in $p$.
A term $q^n\chi_{a,b}$ of $N$ stands for $s^m S_{(a+b,\,b,\,0)}(u,v,p)$, where $S_\lambda$ is the Schur polynomial, $m\in\tfrac12\mathbb Z_{\geq0}$ and $n=a+2b+3m$.\footnote{
Let us mention here an interesting observation. In all the examples of this paper we find $N|_{p^0}=0$, that is, $\I|_{p^0}=1$. By permutation symmetry this means that every term of the index other than the identity contains all three fugacities $u$, $v$ and $p$. A free tensor multiplet violates this, since its fermions contribute $-uv$ to $f_T$. Our prescription does not impose this property: in \eqref{eq:master} the zero-string sector contributes at $p^0$, and these contributions are canceled by the strings. We do not have a general argument for it.
}

For the E-string, we obtain through order $q^{14}$,
\begin{align}
 P\,\PL[\I_E]={}&q^{3}\mathbf{248}+q^{4}\chi_{1,0}-q^{6}\big[\mathbf{3875}+1\big]-q^{7}\chi_{1,0}\mathbf{248} -q^{8}\chi_{2,0}\nonumber\\
 &+q^{9}\big[\mathbf{147250}+\mathbf{3875}+\mathbf{248}\big] +q^{10}\chi_{1,0}(\mathbf{30380}+\mathbf{3875}+\mathbf{248}+1)\nonumber\\
 &+q^{11}\big[\chi_{2,0}(\mathbf{3875}+\mathbf{248}+1)+\chi_{0,1}\mathbf{248}\big] +q^{12}\big[\chi_{3,0}\mathbf{248}+\chi_{1,1}-\mathbf{6696000}\nonumber\\
 &\quad-\mathbf{779247}-\mathbf{147250}-2\cdot\mathbf{30380} -\mathbf{3875}-2\cdot\mathbf{248}\big]\nonumber\\
 &+q^{13}\big[\chi_{4,0} -\chi_{1,0}(\mathbf{2450240}+\mathbf{779247}+2\cdot\mathbf{147250}+2\cdot\mathbf{30380} +\mathbf{27000}\nonumber\\
 &\quad+4\cdot\mathbf{3875}+3\cdot\mathbf{248}+2)\big] -q^{14}\big[\chi_{2,0}(\mathbf{779247}+\mathbf{147250}+3\cdot\mathbf{30380}\nonumber\\
 &\quad+3\cdot\mathbf{3875}+5\cdot\mathbf{248}+1) +\chi_{0,1}(\mathbf{147250}+\mathbf{30380}+\mathbf{27000}+2\cdot\mathbf{3875}\nonumber\\
 &\quad+2\cdot\mathbf{248}+2)\big]+O(q^{15}).\label{eq:Enum}
\end{align}
The coefficients of $p$ and $p^2$ in the reduced
plethystic logarithm are
\begin{align}
    N\big|_{p}&=uv\big(\mathbf{248}+u+v\big),\nonumber\\
 N\big|_{p^2}&=uv-u^2v^2\big(\mathbf{3875}+1\big)-u^2v^2(u+v)\mathbf{248}-u^2v^2(u^2+uv+v^2).
\end{align}
The slices $p^0$, $p$ and $p^2$ need only the genera of one and two E-strings: at $p^0$ the one-string part of $\PL[\I]$ cancels $f_T$, and the connected $k$-string part with $k\geq2$ starts at $p^k$. We computed the slices with generic $E_8$ fugacities through total degree $8$, and at two generic points of the $E_8$ Cartan through degree $14$. Every monomial of total degree at most $8$ has an exponent at most $2$, so through $q^8$ the index follows from the slices $p^0$, $p$, $p^2$ and permutation symmetry. From $q^9$ on, the monomials with all exponents at least $3$ need the slices $p^3$ and $p^4$, and hence the genera of up to four E-strings, which we take from their $O(k)$ ADHM description~\cite{Kim:2014dza}. Beyond $q^8$ the $E_8$ characters are fixed by this four-string computation, and the evaluation at two points of the Cartan tests two independent combinations of characters per monomial.

\subsection*{The \texorpdfstring{$(2,0)$}{(2,0)} theory of type \texorpdfstring{$A_1$}{A1}}\label{sec:A1}
The $(2,0)$ theory of type $A_1$ has a single tensor multiplet with self-intersection $-2$ and no gauge algebra. In $(1,0)$ language, it decomposes into a tensor multiplet and a hypermultiplet transforming as a doublet of $\SU(2)_F$, the commutant of $\SU(2)_R$ in $\SO(5)_R$ with fugacity $\mu$. The self-dual strings are M-strings~\cite{Haghighat:2013gba}. Evaluating their elliptic genera with the shifted flavor mass $m+w/2$, as discussed above \eqref{eq:flavor-winding-weight}, our index formula~\eqref{eq:master} gives
\begin{equation}
 \I_{A_1}=\PE[f_T+f_H]\sum_{k\ge0}X_*^k\,\mathcal E_k(\mu;u,v,p),
 \qquad \chi_H=\chi_2(\mu),\qquad X_*=\sqrt{uvp}\,\mu ,
\end{equation}
where $\mathcal E_k$ denotes the elliptic genus of $k$ M-strings in~\cite{Haghighat:2013gba}, evaluated at the shifted flavor fugacity $\sqrt p\,\mu$.

Expanding in $p$ at fixed $u,v$, this reproduces the formula \eqref{eq:20AN} for the $A_1$ index proposed in~\cite{Okazaki:2026gwj,Bullimore:2026itn,BMInst}. Through $q^8$, we obtain
\begin{align}
 \I_{A_1}={}&1+q^{3}\chi_{3}(\mu)-q^{7/2}\chi_{0,1}\chi_{2}(\mu)+q^{4}\chi_{1,0}(\chi_{3}(\mu)+1) -q^{9/2}\big[\chi_{1,1}\chi_{2}(\mu)+\chi_{2}(\mu)\big]\nonumber\\
 &+q^{5}\big[\chi_{2,0}(\chi_{3}(\mu)+1)+\chi_{0,1}\big] -q^{11/2}\big[\chi_{2,1}\chi_{2}(\mu)+\chi_{1,0}\chi_{2}(\mu)\big]\nonumber\\
 &+q^{6}\big[\chi_{3,0}(\chi_{3}(\mu)+1)+\chi_{1,1}+\chi_{5}(\mu)\big] -q^{13/2}\big[\chi_{3,1}\chi_{2}(\mu)+\chi_{2,0}\chi_{2}(\mu)+\chi_{0,1}\chi_{4}(\mu)\big]\nonumber\\
 &+q^{7}\big[\chi_{4,0}(\chi_{3}(\mu)+1)+\chi_{2,1}+\chi_{1,0}(\chi_{5}(\mu)+2\chi_{3}(\mu))\big] -q^{15/2}\big[\chi_{4,1}\chi_{2}(\mu)+\chi_{3,0}\chi_{2}(\mu)\nonumber\\
 &\quad+\chi_{1,1}(2\chi_{4}(\mu)+\chi_{2}(\mu))+\chi_{4}(\mu)+2\chi_{2}(\mu)\big] +q^{8}\big[\chi_{5,0}(\chi_{3}(\mu)+1)+\chi_{3,1}\nonumber\\
 &\quad+\chi_{1,2}\chi_{3}(\mu) +\chi_{2,0}(2\chi_{5}(\mu)+3\chi_{3}(\mu)+2)+\chi_{0,1}(3\chi_{3}(\mu)+1)\big]+O(q^{17/2}).
\end{align}
The term $q^3\chi_3(\mu)$ is the $\SU(2)_F$ component of the stress-tensor multiplet, whose primary is in the $\mathbf{14}$ of $\SO(5)_R$. Through $q^{15/2}$ the expansion agrees with the finite-$N$ index obtained from giant gravitons \cite{Arai:2020uwd}.
 The reduced index has the following form
\begin{align}
 P\,\PL[\I_{A_1}]={}&q^{3}\chi_{3}(\mu)-q^{7/2}\chi_{0,1}\chi_{2}(\mu)+q^{4}\chi_{1,0}-q^{6} +q^{13/2}\chi_{0,1}\chi_{2}(\mu)\nonumber\\
 &-q^{7}\big[\chi_{0,2}+\chi_{1,0}\chi_{3}(\mu)\big] +q^{15/2}\big[\chi_{1,1}\chi_{2}(\mu)+\chi_{4}(\mu)\big] -q^{8}\big[\chi_{2,0}+\chi_{0,1}\chi_{3}(\mu)\big]\nonumber\\
 &+q^{17/2}\chi_{1,0}\chi_{2}(\mu)-q^{9} -q^{19/2}\chi_{0,1}\chi_{2}(\mu) +q^{10}\big[\chi_{0,2}(\chi_{3}(\mu)+1)\nonumber\\
 &\quad+\chi_{1,0}(\chi_{3}(\mu)+1)\big] -q^{21/2}\big[\chi_{0,3}\chi_{2}(\mu)+\chi_{1,1}(\chi_{4}(\mu)+2\chi_{2}(\mu))+\chi_{4}(\mu)\nonumber\\
 &\quad+2\chi_{2}(\mu)\big]+q^{11}\big[\chi_{1,2}(\chi_{3}(\mu)+1)+\chi_{2,0}(\chi_{3}(\mu)+2)\nonumber\\
 &\quad+\chi_{0,1}(\chi_{5}(\mu)+3\chi_{3}(\mu)+2)\big]-q^{23/2}\big[2\chi_{2,1}\chi_{2}(\mu) +\chi_{0,2}(\chi_{4}(\mu)+2\chi_{2}(\mu))\nonumber\\
 &\quad+\chi_{1,0}(2\chi_{4}(\mu)+4\chi_{2}(\mu))\big] +q^{12}\big[\chi_{2,2}+\chi_{3,0}\chi_{3}(\mu)+\chi_{1,1}(3\chi_{3}(\mu)+3)\nonumber\\
 &\quad+\chi_{5}(\mu) +2\chi_{3}(\mu)+2\big]+O(q^{25/2}).
\end{align}
Its first four slices are
\begin{align}
 N\big|_{p^{1/2}}&=-(uv)^{3/2}\chi_2(\mu),\qquad
 N\big|_{p}=uv\,\chi_3(\mu)+uv(u+v)-u^3v^3,\nonumber\\
 N\big|_{p^{3/2}}&=(uv)^{1/2}\chi_2(\mu)\big[-(u+v)+u^2v^2(1+u+v)-u^4v^4\big],\nonumber\\
 N\big|_{p^{2}}&=uv-u^2v^2(1+u^2+v^2)-\big(\chi_3(\mu)+1\big)u^2v^2\big(u+v+uv-u^2v^2(1+u+v)\big)\nonumber\\
 &\quad+u^4v^4(u^2+uv+v^2)-u^6v^6\big(\chi_3(\mu)+u+v\big).
\end{align}

\subsection*{Non-Higgsable clusters}\label{sec:NHC}
We next consider the minimal $(1,0)$ SCFTs whose tensor branches consist of a single tensor multiplet coupled to a pure gauge theory. For a tensor of self-intersection $-n$, with $n=3,4,5,6,8,12$, the corresponding gauge groups are $\SU(3)$, $\SO(8)$, $F_4$, $E_6$, $E_7$, and $E_8$, respectively.
These theories have neither a Higgs branch nor a flavor symmetry, and their dual Coxeter numbers satisfy $h_G^\vee=3(n-2)$.

\subsubsection*{\texorpdfstring{$\SU(3)$ and $\SO(8)$}{SU(3) and SO(8)}}
Since these theories have no hypermultiplets on the tensor branch, we set $f_H=0$ in \eqref{eq:master}. The elliptic genera $\mathcal E_k^G$ of $k$ self-dual strings were computed for $G=\SU(3)$ in \cite{Kim:2016foj} and for $G=\SO(8)$ in \cite{Haghighat:2014vxa}; see also~\cite{DelZotto:2017mee}.
In our conventions, the normalized elliptic genus in \eqref{eq:master} and the winding weight from
\eqref{eq:hvee-weight} are given by
\begin{equation}
 \mathcal I^{\mathrm{ws},G}_k=X_*^k\mathcal E_k^G,
 \qquad X_*=p^{h_G^\vee/6}(uv)^{h_G^\vee/2}.
\end{equation}
For $\SU(3)$ and $\SO(8)$ the dual Coxeter numbers are $3$ and $6$, giving winding weights $X_*=p^{1/2}(uv)^{3/2}$ and $X_*=p\,(uv)^3$, respectively. Appendix~\ref{app:su3} works through the $\SU(3)$ index step by step, from the vacuum constant term and the one-string genus to the cancellations at $p^0$ and permutation-related coefficients at positive $p$, in exact arithmetic.

Neither theory has a continuous flavor symmetry, so there is no moment map contribution at order $q^3$. In both cases the first nontrivial contribution is $q^4\chi_{1,0}$ from the stress-tensor multiplet. The two indices first differ at order $q^6$, where the $\SO(8)$ index contains two additional rotation singlets.

For $\SU(3)$, expanding the elliptic genera in $p$ and projecting onto gauge singlets gives
\begin{align}
 \I_{\SU(3)}={}&1+q^{4}\chi_{1,0}+q^{5}\big[\chi_{2,0}+\chi_{0,1}\big] +q^{6}\big[\chi_{3,0}+\chi_{1,1}\big] +q^{7}\big[\chi_{4,0}+\chi_{2,1}+\chi_{0,2}\big]\nonumber\\
 &+q^{8}\big[\chi_{5,0}+\chi_{3,1}+\chi_{1,2}+\chi_{2,0}+\chi_{0,1}\big] +q^{9}\big[\chi_{6,0}+\chi_{4,1}+\chi_{2,2}+\chi_{3,0}+3\chi_{1,1}+1\big]\nonumber\\
 &+q^{10}\big[\chi_{7,0}+\chi_{5,1}+\chi_{3,2}+2\chi_{4,0}+4\chi_{2,1}+3\chi_{0,2} +2\chi_{1,0}\big]+O(q^{11}).
\end{align}
For the reduced index we find
\begin{align}
 P\,\PL[\I_{\SU(3)}]={}&q^{4}\chi_{1,0}+q^{7}\chi_{0,2}-q^{9}-q^{11}\chi_{1,2}-q^{12}\chi_{1,1}\nonumber\\
 &-q^{13}\chi_{0,2}-q^{14}\big[\chi_{0,4}+\chi_{2,0}\big]+O(q^{15}).
\end{align}
At fixed $u,v$, the coefficients of $p$, $p^2$ and $p^3$ in $N=P\,\PL[\I_{\SU(3)}]$ are
\begin{align}
 N\big|_{p}&=uv(u+v)+u^3v^3, \quad  N\big|_{p^2}=uv+u^2v^2(u+v)-u^4v^4(u+v)-u^6v^6,\nonumber\\
 N\big|_{p^3}&=uv(u^2+uv+v^2)-u^3v^3(1+u^2+v^2)-u^4v^4(2+u+v)\nonumber\\
 &\quad-u^5v^5(1+u+v+u^2+v^2)-u^6v^6(u+v)+u^7v^7(u+v)(1+u+v)\nonumber\\
 &\quad+u^9v^9(u+v).
\end{align}
 All independently computed coefficients related by permutations of $u,v,p$ agree.

For $\SO(8)$ the index is
\begin{align}
 \I_{\SO(8)}={}&1+q^{4}\chi_{1,0}+q^{5}\big[\chi_{2,0}+\chi_{0,1}\big] +q^{6}\big[\chi_{3,0}+\chi_{1,1}+2\big] +q^{7}\big[\chi_{4,0}+\chi_{2,1}+2\chi_{1,0}\big]\nonumber\\
 &+q^{8}\big[\chi_{5,0}+\chi_{3,1}+3\chi_{2,0}\big] +q^{9}\big[\chi_{6,0}+\chi_{4,1}+3\chi_{3,0}+2\chi_{1,1}+1\big]\nonumber\\
 &+q^{10}\big[\chi_{7,0}+\chi_{5,1}+4\chi_{4,0}+3\chi_{2,1}+3\chi_{0,2} +4\chi_{1,0}\big]+O(q^{11})\,.
\end{align} The two singlets at order $q^6$ arise from a cancellation between winding sectors. The zero-string sector contributes $3s^2$ to the reduced index, and the one-string correction reduces this to $2s^2=2q^6$. Including up to three strings, we find
\begin{align}
 P\,\PL[\I_{\SO(8)}]={}&q^{4}\chi_{1,0}+2q^{6}-2q^{11}\chi_{0,1}-q^{12}\chi_{0,3}-q^{13}\chi_{1,0} -q^{14}\chi_{0,1}+O(q^{15}).
\end{align}
The first four coefficients in the $p$ expansion of $N=P\,\PL[\I_{\SO(8)}]$ are
\begin{align}
 N\big|_{p}&=uv(u+v),\quad N\big|_{p^2}=uv+2u^2v^2-u^5v^5,\quad N\big|_{p^3}=-u^4v^4(2+u+v)+u^6v^6(u+v),\nonumber\\
 N\big|_{p^4}&=-u^3v^3\big(2(u+v)+u^2+uv+v^2\big)-u^4v^4(u+v)+u^5v^5\big((u+v)^2-1\big)+u^6v^6(u+v)\nonumber\\
 &\quad+u^7v^7(3+2u+2v)-u^8v^8-2u^9v^9-u^{10}v^{10}(u+v).
\end{align}

\subsubsection*{\texorpdfstring{$F_4$, $E_6$, $E_7$ and $E_8$}{F4, E6, E7 and E8}}
As for $\SU(3)$ and $\SO(8)$, $f_H=0$, and $X_*=p^{h_G^\vee/6}(uv)^{h_G^\vee/2}$, with $h^\vee_G=9,12,18,30$. The elliptic genera of one and two strings were computed from the elliptic blowup equations in~\cite{Gu:2019dan}; the one-string genera were also obtained in~\cite{DelZotto:2016pvm}. At $p^0$ they reduce to the instanton partition functions of five-dimensional pure $G$~\cite{Benvenuti:2010pq,Keller:2012da}, and the $k$-string term starts at total $(u,v)$-degree $2h^\vee_G k$. We include one and two strings and assume that three or more strings do not contribute to the orders shown. At $p^0$ the zero-string sector departs from one at $-(uv)^{h^\vee_G}$, and the strings restore $\I|_{p^0}=1$, which we checked through total $(u,v)$-degree $53$, $47$, $71$ and $62$ for $F_4$, $E_6$, $E_7$ and $E_8$, respectively.

As for $\SU(3)$ and $\SO(8)$, the first nontrivial contribution is $q^4\chi_{1,0}$ from the stress-tensor multiplet. The index is common to the four theories through $q^{11}$:
\begin{align}
 \I_{F_4,E_{6,7,8}}={}&1+q^{4}\chi_{1,0}+q^{5}\big[\chi_{2,0}+\chi_{0,1}\big] +q^{6}\big[\chi_{3,0}+\chi_{1,1}\big]+q^{7}\big[\chi_{4,0}+\chi_{2,1}\big]\nonumber\\
 &+q^{8}\big[\chi_{5,0}+\chi_{3,1}+\chi_{2,0}\big] +q^{9}\big[\chi_{6,0}+\chi_{4,1}+\chi_{3,0}+2\chi_{1,1}\big]\nonumber\\
 &+q^{10}\big[\chi_{7,0}+\chi_{5,1}+2\chi_{4,0}+3\chi_{2,1}+3\chi_{0,2} +\chi_{1,0}\big]+q^{11}\big[\chi_{8,0}+\chi_{6,1}+2\chi_{5,0}\nonumber\\
 &\quad+5\chi_{3,1} +4\chi_{1,2}+3\chi_{2,0}+2\chi_{0,1}\big]+O(q^{12}).
\end{align}
For the reduced indices we find
\begin{align}
 P\,\PL[\I_{F_4}]&=q^4\chi_{1,0}-q^9-q^{14}\chi_{0,1}+O(q^{15}),\nonumber\\
 P\,\PL[\I_{E_6}]&=q^4\chi_{1,0}-q^9+2q^{12}-2q^{17}\chi_{0,1}+q^{19}\chi_{0,2}+O(q^{21}),\nonumber\\
 P\,\PL[\I_{E_7}]&=q^4\chi_{1,0}-q^9+2q^{18}-2q^{23}\chi_{0,1}+O(q^{27}),\nonumber\\
 P\,\PL[\I_{E_8}]&=q^4\chi_{1,0}-q^9+2q^{30}-2q^{35}\chi_{0,1}+O(q^{37}).
\end{align}
The four theories share $q^4\chi_{1,0}-q^9=s(u+v+p)-s^3$, and first differ at $p^{n-2}$ for the curve of self-intersection $-n$. For $E_6$, $E_7$ and $E_8$ this is the order at which the one-string term first reaches the monomial $s^{n-2}$, which appears as $2s^{n-2}$. For $F_4$ the coefficient of $s^3$ keeps its common value $-1$, and the first difference at $p^3$ is the term $u^7v^7p^3$. At fixed $u,v$, the first coefficients in the $p$ expansion of $N$ are
\begin{equation}
\begin{array}{l|llll}
 & N|_{p} & N|_{p^2} & N|_{p^3} & N|_{p^4}\\ \hline
 F_4 & uv(u+v) & uv & -u^3v^3+u^7v^7 & -u^5v^5+u^6v^6(u+v)-u^8v^8(u+v)\\
 E_6 & uv(u+v) & uv & -u^3v^3 & 2u^4v^4-u^9v^9\\
 E_7 & uv(u+v) & uv & -u^3v^3 & 0\\
 E_8 & uv(u+v) & uv & -u^3v^3 & 0
\end{array}
\end{equation}
All independently computed coefficients related by permutations of $u,v,p$ agree. Since the zero-string integrand is itself permutation symmetric, this tests the strings only where they contribute.

\subsection*{\texorpdfstring{$G_2$}{G2} with one fundamental}\label{sec:g2}
A tensor of self-intersection $-3$ can also support a $G_2$ gauge theory with one hypermultiplet in the $\mathbf 7$. The hypermultiplet transforms as a doublet of the $\Sp(1)$ flavor symmetry with fugacity $f=e^{-\beta m_f}$, so $\chi_H=\chi^{G_2}_7(a)(f+f^{-1})$.
Following the prescription in \eqref{eq:flavor-shift}, we implement the flavor twist by shifting $m_f\to m_f+w/2$, or equivalently $f\to\sqrt p\,f$, in the elliptic genus computed in~\cite{Kim:2018gjo}.

For a single string, $h^\vee=4$ and $n=3$ give $c_L=18$. Since the flavor current has level $k_F=2$, the shifted elliptic genus starts at $p^{\epsilon_1}$ with $\epsilon_1=-c_L/24-k_F/8=-1$. We then use \eqref{eq:flavor-winding-weight} to obtain
\begin{equation}
 \mathcal I^{\mathrm{ws},G_2+\mathbf 7}_k=(-X_*)^k \mathcal E_k^{G_2}(a,\sqrt p\,f;u,v,p),
 \qquad X_*=p(uv)^2 f .
\end{equation}
The additional sign $(-1)^k$ accounts for the convention of~\cite{Kim:2018gjo}.

It is useful to compare the winding expansion with that of minimal $\SU(3)$. Including the winding weight in both theories, we obtain the $G_2+\mathbf 7$ contribution for each colored Young diagram by multiplying the corresponding $\SU(3)$ contribution by
\[
 \prod_{\Box\in\vec Y}R(B_\Box),\qquad
 R(B)=uv\,\frac{\theta(\sqrt p\,fB)\,\theta(\sqrt p\,f/B)}{\theta(\sqrt{uv}\,B)\,\theta(\sqrt{uv}/B)} ,
\]
where $\vec Y$ runs over the colored Young diagrams that label the residues of the genera, $B_\Box$ is the pole associated with the box $\Box$, and $\theta(z)=\theta(z;p)=(z;p)_\infty(p/z;p)_\infty$. The identity $\theta(z)=\theta(p/z)$ makes the $\Sp(1)$ Weyl symmetry $f\to f^{-1}$ manifest. At $p^0$ the extra factor of $uv$ shifts the leading one-string contribution from $(uv)^3$ to $(uv)^4$.

Through $q^{10}$, we compute the superconformal index as
\begin{align}
 \I_{G_2+\mathbf 7}={}&1+q^{3}\chi^{Sp(1)}_{3}+q^{4}\chi_{1,0}(\chi^{Sp(1)}_{3}+1) +q^{5}\big[\chi_{2,0}(\chi^{Sp(1)}_{3}+1)+\chi_{0,1}\big]\nonumber\\
 &+q^{6}\big[\chi_{3,0}(\chi^{Sp(1)}_{3}+1)+\chi_{1,1}+\chi^{Sp(1)}_{5}\big] +q^{7}\big[\chi_{4,0}(\chi^{Sp(1)}_{3}+1)+\chi_{2,1}\nonumber\\
 &\quad+\chi_{1,0}(\chi^{Sp(1)}_{5}+2\chi^{Sp(1)}_{3})\big]-q^{15/2}\chi^{Sp(1)}_{2} +q^{8}\big[\chi_{5,0}(\chi^{Sp(1)}_{3}+1)+\chi_{3,1}\nonumber\\
 &\quad+\chi_{2,0}(2\chi^{Sp(1)}_{5}+3\chi^{Sp(1)}_{3}+2)+3\chi_{0,1}\chi^{Sp(1)}_{3}\big] +q^{17/2}\big[\chi_{0,2}\chi^{Sp(1)}_{2}\nonumber\\
 &\quad-\chi_{1,0}\chi^{Sp(1)}_{2}\big] +q^{9}\big[\chi_{6,0}(\chi^{Sp(1)}_{3}+1)+\chi_{4,1} +\chi_{3,0}(2\chi^{Sp(1)}_{5}+5\chi^{Sp(1)}_{3}\nonumber\\
 &\quad+2) +\chi_{1,1}(\chi^{Sp(1)}_{5}+5\chi^{Sp(1)}_{3}+3)+\chi^{Sp(1)}_{7}+\chi^{Sp(1)}_{3}+1\big]\nonumber\\
 &+q^{19/2}\big[\chi_{1,2}\chi^{Sp(1)}_{2}-\chi_{2,0}\chi^{Sp(1)}_{2} +2\chi_{0,1}\chi^{Sp(1)}_{2}\big]+q^{10}\big[\chi_{7,0}(\chi^{Sp(1)}_{3}+1)\nonumber\\
 &\quad+\chi_{5,1} +\chi_{4,0}(3\chi^{Sp(1)}_{5}+6\chi^{Sp(1)}_{3}+4) +\chi_{2,1}(\chi^{Sp(1)}_{5}+8\chi^{Sp(1)}_{3}+4)\nonumber\\
 &\quad+\chi_{0,2}(\chi^{Sp(1)}_{5}+2\chi^{Sp(1)}_{3}+4) +\chi_{1,0}(\chi^{Sp(1)}_{7}+2\chi^{Sp(1)}_{5}+2\chi^{Sp(1)}_{3}\nonumber\\
 &\quad+2)\big]+O(q^{21/2}),
\end{align}
where $q^3\chi^{Sp(1)}_3$ is the moment map of $\Sp(1)$ and the first half-integral power is $-q^{15/2}\chi^{Sp(1)}_2$. Through $q^{14}$ the reduced index is
\begin{align}
 P\,\PL[\I_{G_2+\mathbf 7}]={}&q^{3}\chi^{Sp(1)}_{3}+q^{4}\chi_{1,0}-q^{6}-q^{15/2}\chi^{Sp(1)}_{2} +q^{17/2}\chi_{0,2}\chi^{Sp(1)}_{2}+q^{19/2}\chi_{0,1}\chi^{Sp(1)}_{2}\nonumber\\
 &+q^{21/2}\big[\chi^{Sp(1)}_{4}+\chi^{Sp(1)}_{2}\big]-q^{23/2}\chi_{0,2}\chi^{Sp(1)}_{2} -q^{25/2}\big[\chi_{1,2}\chi^{Sp(1)}_{2}\nonumber\\
 &\quad+\chi_{0,1}(\chi^{Sp(1)}_{4}+\chi^{Sp(1)}_{2})\big] -q^{13}\chi_{0,2} -q^{27/2}\big[\chi_{1,1}\chi^{Sp(1)}_{2}+\chi^{Sp(1)}_{4}+\chi^{Sp(1)}_{2}\big]\nonumber\\
 &-q^{14}\chi_{0,1}\chi^{Sp(1)}_{3}+O(q^{29/2}),
\end{align}
with closed slices
\begin{align}
 N\big|_{p}&=uv\big(\chi^{Sp(1)}_3+u+v\big),\qquad N\big|_{p^{3/2}}=(uv)^{7/2}\chi^{Sp(1)}_2,\qquad N\big|_{p^2}=uv-u^2v^2.
\end{align}
As a further check, we show in Section~\ref{sec:flows} that the index reduces to that of the minimal $\SU(3)$ theory upon Higgsing.

\section{Conformal matter}\label{sec:CM}

We next discuss conformal matter theories, M5-branes probing a Kleinian singularity.

\subsection*{Two M5-branes on an A-type singularity}\label{sec:T2k}
Denote by $T(2,k)$ the SCFT of two M5-branes probing $\mathbb C^2/\mathbb Z_k$. Its tensor branch has one $\SU(k)$ gauge node on a $-2$ tensor with $2k$ fundamental flavors.
The global symmetry is $\mathfrak{su}(2k)$ for general $k$ but it is often convenient to think about it in terms of its $\mathfrak{su}(k)\times \mathfrak{su}(k) \times \mathfrak{u}(1)$ subalgebra. For $k=2$ the algebra enhances to 
$\mathfrak{so}(7)$.

The $n$-string elliptic genus $\mathcal E_n^{T(2,k)}$ is the orbifolded M-string genus of~\cite{Haghighat:2013tka}, the single-node case of the A-type string chains of~\cite{Gadde:2015tra}: a sum over $k$-tuples of Young diagrams, with flavor theta functions of arguments $l_i/c$ and $c\,r_j$. Here $l$ and $r$ are the fugacities of the two $\mathfrak{su}(k)$ flavor factors and $c$ is the $\mathfrak u(1)$ fugacity. For $k=2,3,4$ we implement the flavor twist of Section~\ref{sec:prescription} by setting $c=\sqrt p\,\mu$ in these theta functions, where $\mu$ is the $\mathfrak u(1)$ fugacity of the index, and leave $l$, $r$ and the gauge fugacities unchanged. With $h^\vee=k$ and $k_F=2k$, the prescription in Section~\ref{sec:prescription} gives
\begin{equation}
 X_*=(uvp)^{k/2}\mu^k,\qquad
 \mathcal I^{\mathrm{ws},T(2,k)}_n=X_*^n\mathcal E_n^{T(2,k)}\big|_{c=\sqrt p\,\mu}.
\end{equation}
We then combine the winding sum with the perturbative contribution and integrate over the $\SU(k)$ gauge holonomies to project onto gauge singlets, as in \eqref{eq:master}.\footnote{The indices of $N$ M5-branes on $\mathbb C^2/\mathbb Z_k$ were computed holographically in~\cite{Fujiwara:2021xgu}, up to contributions of multiply wrapped M2-branes. They agree with ours for $T(2,2)$, $T(2,3)$ and $T(2,4)$ below $q^6$ and for $T(3,2)$ through $q^{13/2}$; for $T(2,4)$ we evaluated their general formula at $k=4$. A related computation will appear in~\cite{Choi:M2M5Orbifold}.}

\subsubsection*{\texorpdfstring{$\mathbb C^2/\mathbb Z_2$}{C2/Z2}}
For $k=2$ the tensor branch is $\SU(2)$ with four flavors. The eight half-hypermultiplets would suggest $\mathfrak{so}(8)$, but the flavor symmetry of the SCFT is $\mathfrak{so}(7)$~\cite{Ohmori:2015pia,Hanany:2018vph}. The tensor branch makes $\mathfrak{su}(2)_l\times\mathfrak{su}(2)_r\times\mathfrak{su}(2)_L$ manifest, with $\mathbf 7=(\mathbf1,\mathbf1,\mathbf3)+(\mathbf2,\mathbf2,\mathbf1)$ and $\mathbf{21}=(\mathbf3,\mathbf1,\mathbf1)+(\mathbf1,\mathbf3,\mathbf1)+(\mathbf1,\mathbf1,\mathbf3)+(\mathbf2,\mathbf2,\mathbf3)$. Here $\mu$ is the fugacity of $\mathfrak{su}(2)_L$, and $\chi_H=\chi_2(a)[\chi_2(l)+\chi_2(r)]\chi_2(\mu)$. At order $p^0$ the flavor theta functions cancel against the shift of $c$. Then $X_*^n\mathcal E_n|_{p^0}$ is $(uv)^n$ times the instanton sum of five-dimensional pure $\SU(2)$, and together with the perturbative contributions it gives $\I|_{p^0}=1$.
Through $q^{10}$ the index is
\begin{align}
 \I_{T(2,2)}={}&1+q^3\chi_{21}+q^4\chi_{1,0}(1+\chi_{21})+q^5\big[\chi_{2,0}(1+\chi_{21})+\chi_{0,1}(1-\chi_7)\big]\nonumber\\
 &+q^6\big[\chi_{3,0}(1+\chi_{21})+\chi_{1,1}(1-\chi_7)-\chi_7+\chi_{27}+\chi_{168}\big] +q^7\big[\chi_{4,0}(1+\chi_{21})\nonumber\\
 &\quad+\chi_{2,1}(1-\chi_7) +\chi_{1,0}(-\chi_7+2\chi_{21}+\chi_{27}+\chi_{168}+\chi_{189})\big]\nonumber\\
 &+q^8\big[\chi_{5,0}(1+\chi_{21})+\chi_{3,1}(1-\chi_7) +\chi_{2,0}(2-\chi_7+3\chi_{21}+2\chi_{27}+\chi_{35}+2\chi_{168}\nonumber\\
 &\quad+\chi_{189}) +\chi_{0,1}(3\chi_{21}-\chi_{105}+\chi_{189})\big] +q^9\big[\chi_{6,0}(1+\chi_{21})+\chi_{4,1}(1-\chi_7)\nonumber\\
 &\quad+\chi_{3,0}(2-\chi_7+5\chi_{21}+2\chi_{27}+\chi_{35}+2\chi_{168}+2\chi_{189}) +\chi_{1,1}(3-\chi_7+5\chi_{21}\nonumber\\
 &\quad+\chi_{27}-2\chi_{105}+\chi_{168}+\chi_{189}) +1-2\chi_7+\chi_{21}-\chi_{35}-2\chi_{105}+\chi_{330}+\chi_{825}\big]\nonumber\\
 &+q^{10}\big[\chi_{7,0}(1+\chi_{21})+\chi_{5,1}(1-\chi_7) +\chi_{4,0}(4-\chi_7+6\chi_{21}+3\chi_{27}+2\chi_{35}+3\chi_{168}\nonumber\\
 &\quad+2\chi_{189}) +\chi_{2,1}(4-3\chi_7+8\chi_{21}+\chi_{27}-\chi_{35} -3\chi_{105}+\chi_{168}+2\chi_{189})\nonumber\\
 &\quad+\chi_{0,2}(4-2\chi_7+2\chi_{21}+\chi_{27}-\chi_{105}+\chi_{168}) +\chi_{1,0}(2-6\chi_7+2\chi_{21}+2\chi_{27}\nonumber\\
 &\quad-3\chi_{35}-4\chi_{105} +2\chi_{168}+\chi_{189}+2\chi_{330}+\chi_{825}+\chi_{1617})\big] +O(q^{11}).
\end{align}
Here the $\mathfrak{so}(7)$ representations are $\mathbf{27}=[2,0,0]$, $\mathbf{35}=[0,0,2]$, $\mathbf{105}=[1,1,0]$, $\mathbf{168}=[0,2,0]$, $\mathbf{189}=[1,0,2]$, $\mathbf{330}=[2,1,0]$, $\mathbf{825}=[0,3,0]$ and $\mathbf{1617}=[1,1,2]$.
For the reduced index we find
\begin{align}
 P\,\PL[\I_{T(2,2)}]={}&q^3\chi_{21}+q^4\chi_{1,0}-q^5\chi_{0,1}\chi_{7}-q^6\big(1+\chi_{35}\big) +q^8\chi_{0,1}\big(\chi_{7}+\chi_{35}\big)\nonumber\\
 &+q^9\big[\chi_{1,1}\chi_{7}+\chi_{35}+\chi_{105}\big] -q^{10}\big[\chi_{1,0}\big(1-\chi_{7}+\chi_{27}\big)+\chi_{0,2}\chi_{21}\big]\nonumber\\
 &-q^{11}\big[\chi_{2,0}\chi_{21}+\chi_{1,2}+\chi_{0,1}\big(1+\chi_{7}+\chi_{21}+\chi_{27}+2\chi_{35}\nonumber\\
 &\quad+\chi_{189}\big)\big]+O(q^{12}).
\end{align}
The term $q^3\chi_{21}$ consists of the moment maps, organized into $\mathfrak{so}(7)$ although only $\mathfrak{su}(2)^3$ is manifest.
The slices $p^{1/2}$ and $p^{3/2}$ of $\PL[\I]$ vanish, and the slices $p$, $p^2$ and $p^3$ are related by the permutations of $(u,v,p)$. 

\subsubsection*{\texorpdfstring{$\mathbb C^2/\mathbb Z_3$}{C2/Z3}}
For $k=3$ the tensor branch is $\SU(3)$ with six flavors. The  flavor symmetry is $\mathfrak{su}(6)$. The subalgebra $\mathfrak{su}(3)_l\times\mathfrak{su}(3)_r\times\mathfrak u(1)_\mu$ is manifest, with $\mathbf 6=\{\mu/l_i\}\cup\{1/(\mu r_j)\}$.
At the lowest order the six flavor theta functions of each box give $-\mu^{-3}p^{-3/2}$. So $X_*^n\mathcal E_n|_{p^0}$ is $(uv)^{3n/2}$ times the instanton sum of five-dimensional pure $\SU(3)_0$. 
Through $q^8$ the index is, in $\mathfrak{su}(6)$ characters,
\begin{align}
 \I_{T(2,3)}={}&1+q^3\chi_{35}+q^4\chi_{1,0}(1+\chi_{35})+q^{9/2}\chi_{20}+q^5\chi_{2,0}(1+\chi_{35})+q^{11/2}\chi_{1,0}\chi_{20}\nonumber\\
 &+q^6\big[\chi_{3,0}(1+\chi_{35})+\chi_{189}+\chi_{405}\big]+q^{13/2}\big(\chi_{2,0}-\chi_{0,1}\big)\chi_{20}\nonumber\\
 &+q^7\big[\chi_{4,0}(1+\chi_{35})+\chi_{1,0}(2\chi_{35}+\chi_{189}+\chi_{280}+\chi_{\overline{280}}+\chi_{405})\big]\nonumber\\
 &+q^{15/2}\big[\big(\chi_{3,0}-\chi_{1,1}\big)\chi_{20}+\chi_{540}\big] +q^8\big[\chi_{5,0}(1+\chi_{35})+\chi_{2,0}(2+4\chi_{35}+2\chi_{189}\nonumber\\
 &\quad+\chi_{280}+\chi_{\overline{280}}+2\chi_{405}) +\chi_{0,1}(2\chi_{35}+\chi_{280}+\chi_{\overline{280}})\big]+O(q^{17/2}),
\end{align}
with $\mathbf{70}=[1,1,0,0,0]$, $\mathbf{189}=[0,1,0,1,0]$, $\mathbf{280}=[2,0,0,1,0]$, $\mathbf{405}=[2,0,0,0,2]$ and $\mathbf{540}=[1,0,1,0,1]$.
For the reduced index we find
\begin{align}
 P\,\PL[\I_{T(2,3)}]={}&s\big[\chi_{35}(1-s)+(u+v+p)-(uv+up+vp)\big]+s^{3/2}\chi_{20}\big(1-uv-up-vp\big)\nonumber\\
 &-s^{5/2}\big(\chi_{70}+\chi_{\overline{70}}\big)+O(q^{17/2}).
\end{align}
The $\mathbf{35}$ moment maps appear at $q^3$, and the baryons $\epsilon QQQ$ in $\Lambda^3\mathbf 6=\mathbf{20}$ at $q^{9/2}$.  All pairs of permutation-related slices through $p^3$, including half-integral powers, agree.

\subsubsection*{\texorpdfstring{$\mathbb C^2/\mathbb Z_4$}{C2/Z4}}
For $k=4$ the tensor branch is $\SU(4)$ on a $-2$ curve with eight fundamentals. The flavor symmetry is $\mathfrak{su}(8)$, of which $\mathfrak{su}(4)_l\times\mathfrak{su}(4)_r\times\mathfrak u(1)$ is manifest. At the lowest order each box of the genus carries eight flavor theta functions, which give $\mu^{-4}p^{-2}$. So $X_*^n\mathcal E_n|_{p^0}$ is $(uv)^{2n}$ times the instanton sum of five-dimensional pure $\SU(4)_0$. 
Through $q^8$ the index is, in $\mathfrak{su}(8)$ characters,
\begin{align}
 \I_{T(2,4)}={}&1+q^3\chi_{63}+q^4\chi_{1,0}(1+\chi_{63})+q^5\chi_{2,0}(1+\chi_{63}) +q^6\big[\chi_{3,0}(1+\chi_{63})+\chi_{70}+\chi_{720}\nonumber\\
 &\quad+\chi_{1232}\big] +q^7\big[\chi_{4,0}(1+\chi_{63})+\chi_{1,0}(2\chi_{63}+\chi_{70}+\chi_{720} +\chi_{945}+\chi_{\overline{945}}+\chi_{1232})\big]\nonumber\\
 &+q^8\big[\chi_{5,0}(1+\chi_{63})+\chi_{2,0}(2+4\chi_{63}+\chi_{70}+2\chi_{720} +\chi_{945}+\chi_{\overline{945}}+2\chi_{1232})\nonumber\\
 &\quad+\chi_{0,1}(2\chi_{63}-\chi_{70}+\chi_{945}+\chi_{\overline{945}})\big]+O(q^9),
\end{align}
with $\mathbf{720}=[0,1,0,0,0,1,0]$, $\mathbf{945}=[2,0,0,0,0,1,0]$ and $\mathbf{1232}=[2,0,0,0,0,0,2]$.
For the reduced index we find
\begin{align}
 P\,\PL[\I_{T(2,4)}]={}&s\big[\chi_{63}(1-s)+(u+v+p)-(uv+up+vp)\big]\nonumber\\
 &+s^2\chi_{70}\big(1-uv-up-vp\big)+O(q^9).
\end{align}
The baryons, in $\Lambda^4\mathbf 8=\mathbf{70}$, first appear at $p^2$. All pairs of permutation-related slices through $p^3$ agree, and there are no half-integral powers of $p$ through $p^3$.

\subsection*{Minimal D-type conformal matter}\label{sec:Dmin}
On the tensor branch of minimal $(D_5,D_5)$ conformal matter, a tensor of self-intersection $-1$ supports an $\Sp(1)$ gauge theory with ten fundamental flavors. The flavor algebra is $\mathfrak{so}(20)$, and $\chi_H=\chi^{\Sp(1)}_2(a)\chi^{\SO(20)}_{20}(x)$.

Since the vector weights are $x_l^{\pm1}$, we implement the flavor twist by shifting all ten fugacities in the one- and two-string elliptic genera of~\cite{Kim:2015fxa}. With $h^\vee=2$ and level one for each of the ten Cartan currents, the formula \eqref{eq:flavor-winding-weight} gives
\begin{equation}
 x_l\longmapsto\sqrt p\,x_l\quad(l=1,\ldots,10),
 \qquad X_*=p^2uv\prod_{l=1}^{10}x_l^{1/2}.
\end{equation}
At the Higgsing pole, the winding weights and elliptic genera combine to reproduce the corresponding E-string contributions, as we show in Section~\ref{sec:flows}.  Through $q^8$ the index is, in $\mathfrak{so}(20)$ characters,
\begin{align}
 \I_{(D_5,D_5)}={}&1+q^3\chi_{190}+q^4\chi_{1,0}(1+\chi_{190})+q^{9/2}\chi_{512} +q^5\big[\chi_{2,0}(1+\chi_{190})+\chi_{0,1}\big]\nonumber\\
 &+q^{11/2}\chi_{1,0}\chi_{512} +q^6\big[\chi_{3,0}(1+\chi_{190})+\chi_{1,1}+1+\chi_{4845}+\chi_{13090}\big]\nonumber\\
 &+q^{13/2}\chi_{2,0}\chi_{512} +q^7\big[\chi_{4,0}(1+\chi_{190})+\chi_{2,1} +\chi_{1,0}(1+2\chi_{190}+\chi_{4845}+\chi_{13090}\nonumber\\
 &\quad+\chi_{17765})\big] +q^{15/2}\big[\chi_{3,0}\chi_{512}+\chi_{512}+\chi_{87040}\big] +q^8\big[\chi_{5,0}(1+\chi_{190})+\chi_{3,1}\nonumber\\
 &\quad+\chi_{2,0}(3+3\chi_{190}+\chi_{209} +2\chi_{4845}+2\chi_{13090}+\chi_{17765})\nonumber\\
 &\quad+\chi_{0,1}(3\chi_{190}+\chi_{17765})\big]+O(q^{17/2}).
\end{align}
For the reduced index we find
\begin{equation}
 P\,\PL[\I_{(D_5,D_5)}]
 =s\big(\chi_{190}+u+v+p\big)+s^{3/2}\chi_{512}
       -s^2\chi_{209}-s^{5/2}\chi_{9728}+O(q^{17/2}).
\end{equation}
The spinor chirality is fixed by the flavor frame. The $\mathbf{190}$ moment maps appear at $q^3$. The spinor appears at $q^{9/2}$ and tests the shifts $x_l\to\sqrt p\,x_l$ beyond the vector representation. The term $-s^{5/2}\chi_{9728}$, with $\mathbf{9728}=[1,0,\dots,0,1,0]$, has the quantum numbers of the relation between the moment maps and the spinor in $\mathbf{190}\otimes\mathbf{512}=\mathbf{512}+\mathbf{9728}+\mathbf{87040}$, the analogue of the $-s^{5/2}(\chi_{70}+\chi_{\overline{70}})$ of $T(2,3)$. The other representations are $\mathbf{209}=\mathrm{Sym}^2\mathbf{20}-\mathbf 1$, $\mathbf{4845}=\Lambda^4\mathbf{20}$, $\mathbf{13090}=[0,2,0,\dots,0]$, $\mathbf{17765}=[1,0,1,0,\dots,0]$ and $\mathbf{87040}=[0,1,0,\dots,0,1]$.

\section{Higgs-branch flows}\label{sec:flows}

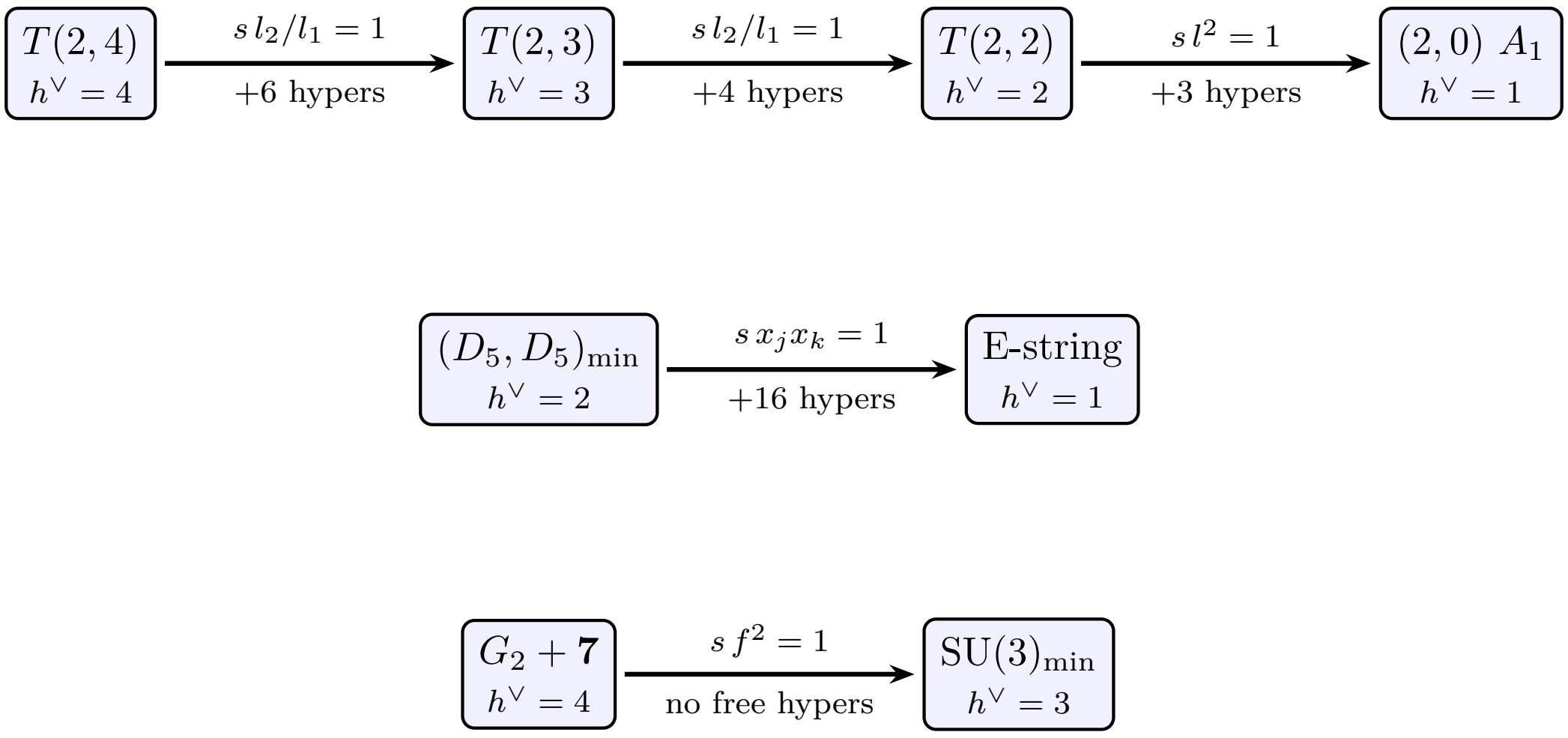
\begin{figure}[t]\centering
\begin{tikzpicture}[node distance=2.4cm and 2.7cm]
 \node[node1] (t4) {$T(2,4)$\\[-1pt]{\scriptsize $h^\vee=4$}};
 \node[node1,right=of t4] (t3) {$T(2,3)$\\[-1pt]{\scriptsize $h^\vee=3$}};
 \node[node1,right=of t3] (t2) {$T(2,2)$\\[-1pt]{\scriptsize $h^\vee=2$}};
 \node[node1,right=of t2] (a1) {$(2,0)\ A_1$\\[-1pt]{\scriptsize $h^\vee=1$}};
 \node[node1,below=1.7cm of t3] (d5) {$(D_5,D_5)_{\min}$\\[-1pt]{\scriptsize $h^\vee=2$}};
 \node[node1,right=of d5] (es) {E-string\\[-1pt]{\scriptsize $h^\vee=1$}};
 \node[node1,below=1.7cm of d5] (g2) {$G_2+\mathbf 7$\\[-1pt]{\scriptsize $h^\vee=4$}};
 \node[node1,right=of g2] (su3) {$\SU(3)_{\min}$\\[-1pt]{\scriptsize $h^\vee=3$}};
 \tikzset{fl/.style={->,very thick,shorten <=2pt,shorten >=2pt}, lab/.style={font=\scriptsize,align=center}}
 \draw[fl] (t4)--(t3) node[midway,above,lab]{$s\,l_2/l_1=1$} node[midway,below,lab]{$+6$ hypers};
 \draw[fl] (t3)--(t2) node[midway,above,lab]{$s\,l_2/l_1=1$} node[midway,below,lab]{$+4$ hypers};
 \draw[fl] (t2)--(a1) node[midway,above,lab]{$s\,l^2=1$} node[midway,below,lab]{$+3$ hypers};
 \draw[fl] (d5)--(es) node[midway,above,lab]{$s\,x_jx_k=1$} node[midway,below,lab]{$+16$ hypers};
 \draw[fl] (g2)--(su3) node[midway,above,lab]{$s\,f^2=1$} node[midway,below,lab]{no free hypers};
\end{tikzpicture}
\caption{The Higgs-branch flows checked in Section~\ref{sec:flows}. Each arrow indicates a proposed residue relation at the indicated pole. Along each arrow the winding weight $X_*\propto(uv)^{h^\vee/2}$ follows the dual Coxeter number of the gauge algebra on the curve.}
\label{fig:flows}
\end{figure}

A vacuum expectation value of a moment map triggers a flow between six-dimensional SCFTs. In the index the moment-map component receiving the vev has weight $s\,x^w$, with $s=uvp$ and $w$ its flavor weight; here $x^w=\prod_i x_i^{w_i}$ is the term of the adjoint character for that component. The index has a pole at $y\equiv s\,x^w=1$. As in four dimensions~\cite{Gaiotto:2012xa,Razamat:2019mdt}, the residue
\[
 \operatorname{Res}_{y=1}\I\equiv\lim_{y\to1}(1-y)\,\I
\]
should be the index of the infrared theory times that of the free fields (Goldstone fields) associated with the spontaneous breaking of symmetry. In \eqref{eq:master} the pole arises in one of two ways. If the operator receiving the vev is a gauge-invariant composite of charged hypermultiplets, two poles of the integrand collide and pinch the contour of the holonomy integral. The residue then freezes part of the holonomy, and the gauge group is broken to a subgroup of lower rank. If instead the component receiving the vev has zero weight under the Cartan torus, the integrand has the pole at every holonomy. The residue is then taken under the integral, and the gauge group is broken to a subgroup of equal rank. We work out one example of each and then list the other flows, shown in Figure~\ref{fig:flows}.

\subsection*{Pinching: \texorpdfstring{$T(2,2)\to(2,0)\ A_1$}{T(2,2) to (2,0) A1}}
The tensor branch of $T(2,2)$ is $\SU(2)$ with four flavors. By \eqref{eq:master} and Section~\ref{sec:T2k},
\begin{equation}
 \I_{T(2,2)}=\oint\frac{da}{4\pi i a}(1-a^2)(1-a^{-2})\,\PE\big[f_T+f_V\chi_3(a)+f_H\big]\sum_{n\ge0}(uvp\,\mu^2)^n\,\mathcal E_n ,
 \label{eq:T22UV}
\end{equation}
where $f_H=\frac{\sqrt s}{P}\chi_2(a)[\chi_2(l)+\chi_2(r)]\chi_2(\mu)$, and the elliptic genus of $n$ strings is~\cite{Gadde:2015tra}
\begin{equation}
 \mathcal E_n=\sum_{|Y_1|+|Y_2|=n}\ \prod_{i=1}^{2}\prod_{\square\in Y_i}
 \frac{\prod_{f=1}^{4}\vartheta(a_i x_\square/M_f)}{\prod_{j=1}^{2}\vartheta\big(T_{ij}(\square)\big)\,\vartheta\big(T_{ij}(\square)/uv\big)} .
 \label{eq:T22genus}
\end{equation}
Here $(a_1,a_2)=(a,a^{-1})$ and $(M_1,\dots,M_4)=(l/c,\,1/(lc),\,cr,\,c/r)$ with $c=\sqrt p\,\mu$. For a box in row $\rho$ and column $\sigma$ of $Y_i$, $x_\square=u^{\rho-1/2}v^{\sigma-1/2}$ and $T_{ij}(\square)=(a_i/a_j)\,u^{\rho-Y^T_{j,\sigma}}v^{Y_{i,\rho}-\sigma+1}$, where $Y_{i,\rho}$ is the length of row $\rho$ of $Y_i$ and $Y^T_{j,\sigma}$ that of column $\sigma$ of $Y_j$. The  theta function $\vartheta(z)=-z^{-1/2}(z;p)_\infty(p/z;p)_\infty$ satisfies $\vartheta(pz)=-p^{-1/2}z^{-1}\vartheta(z)$.

The vev goes to the component of the $\mathfrak{su}(2)_l$ moment map with $y=s\,l^2$. It is the gauge-invariant product of the hypermultiplet scalars of weights $\sqrt s\,l\,a/\mu$ and $\sqrt s\,l\,\mu/a$. In $\PE[f_H]$ these give $1/[(1-\sqrt s\,l\,a/\mu)(1-\sqrt s\,l\,\mu/a)]$, with poles at $a=\mu/(\sqrt s\,l)$, outside the contour, and at $a=\sqrt s\,l\,\mu$, inside. As $y\to1$, that is $\sqrt s\,l\to1$, they collide at $a=\mu$ and pinch the contour; the Weyl image pinches it at $a=\mu^{-1}$. The residue at the inner pole is $(1-y)^{-1}$ times the rest of the integrand at $a=\mu$, and the two pinches together cancel the $\frac12$ in the measure. Thus $\operatorname{Res}_{y=1}\I_{T(2,2)}$ is the integrand of \eqref{eq:T22UV}, without $da/(4\pi i a)$ and without the two constant letters, at $a=\mu$ and $l=s^{-1/2}$.

At this point the letters are
\[
 f_T+f_V\chi_3(\mu)+f_H-2=f_T+\frac{\sqrt s}{P}\chi_2(r)+\frac{\sqrt s}{P}\chi_3(\mu)\chi_2(r)-f_V+\mu^2+\mu^{-2}.
\]
The terms $\mu^{\pm2}$ cancel the factor $(1-a^2)(1-a^{-2})$. The first two terms are the letters of $(2,0)$ $A_1$ with $\mu\to1/r$, and the third gives three free hypermultiplets in the $(\mathbf3,\mathbf2)$ of $\mathfrak{su}(2)_L\times\mathfrak{su}(2)_r$. The last term is what remains of the hypermultiplet along the vev, $\frac{\sqrt s}{P}(x+x^{-1})\big|_{\sqrt s\,x=1}-1=-f_V$.\footnote{ In four dimensions the same step gives $1/((p;p)(q;q))$~\cite{Gaiotto:2012xa}.}

In the genus, $a_2x_\square/M_2=1$ for the first box of $Y_2$, so $Y_2=\emptyset$. For a box in row $\rho$ of $Y_1$ the factors $f=1,2$ and $j=2$ combine, row by row, into $\prod_\sigma\vartheta(p\,\mu^2u^\rho v^\sigma)/\vartheta(\mu^2u^\rho v^\sigma)$. Quasi-periodicity, applied to these and to $\vartheta(a_1x_\square/M_3)=\vartheta(x_\square/(\sqrt p\,r))$, gives every box the same factor $1/(\sqrt{uvp}\,\mu^2r)$. Hence
\[
 (uvp\,\mu^2)^n\mathcal E_n\big|_{a=\mu,\ l=s^{-1/2}}=\Big(\frac{\sqrt{uvp}}{r}\Big)^n\mathcal E^M_n\Big(\frac{\sqrt p}{r}\Big),
\]
where
\[
 \mathcal E^M_n(M)=\sum_{|Y|=n}\prod_{\square\in Y}\frac{\vartheta(x_\square M)\,\vartheta(x_\square/M)}{\vartheta\big(T(\square)\big)\,\vartheta\big(T(\square)/uv\big)},
\]
with $T(\square)=u^{\rho-Y^T_\sigma}v^{Y_\rho-\sigma+1}$. The right-hand side is the $n$-string term of $\I_{A_1}$ in Section~\ref{sec:A1} at $\mu\to1/r$. Altogether,
\begin{equation}
 \operatorname{Res}_{s\,l^2=1}\I_{T(2,2)}=\I_{A_1}\big|_{\mu\to1/r}\;\PE\Big[\frac{\sqrt s}{P}\chi_3(\mu)\chi_2(r)-f_V\Big].
 \label{eq:T22res}
\end{equation}
On the tensor branch, three of the eight hypermultiplets of $\SU(2)$ with four flavors are eaten. Of the remaining five, one is the hypermultiplet of the $(2,0)$ theory, three are free, and one is the vev direction.

\subsection*{No pinching: \texorpdfstring{$G_2+\mathbf 7\to$ minimal $\SU(3)$}{G2+7 to minimal SU(3)}}
By \eqref{eq:master} and Section~\ref{sec:g2},
\begin{equation}
 \I_{G_2+\mathbf7}=\oint d\mu_{G_2}(a)\,\PE\Big[f_T+f_V\chi_{14}(a)+\frac{\sqrt s}{P}\chi_7(a)(f+f^{-1})\Big]\sum_{k\ge0}(-X_*)^k\mathcal E_k^{G_2},
\end{equation}
with $X_*=p(uv)^2f$. Take $a$ in the maximal torus of $\SU(3)\subset G_2$. Then $\chi_7=1+\chi_3+\chi_{\bar3}$ and $\chi_{14}=\chi_8+\chi_3+\chi_{\bar3}$. Since the short roots of $G_2$ are the weights of $\mathbf3+\bar{\mathbf3}$, $d\mu_{G_2}=\frac12\,d\mu_{\SU(3)}\prod_{w\in\mathbf3+\bar{\mathbf3}}(1-a^w)$.

The vev goes to the component of the $\Sp(1)$ moment map with $y=s f^2$. It is the square of the zero-weight component of the $\mathbf7$, of weight $\sqrt s\,f$, whose letter gives $1/(1-\sqrt s\,f)$ at every $a$. The pole is therefore in the integrand. Since $1-y=(1-\sqrt s\,f)(1+\sqrt s\,f)$, the residue is twice the coefficient of $1/(1-\sqrt s\,f)$, and this factor cancels the $\frac12$ in the measure. At $\sqrt s\,f=1$ the letters are
\[
 f_T+f_V\chi_{14}+f_H=f_T+f_V\chi_8-f_V+1+\chi_3+\chi_{\bar3}.
\]
The constant $1$ is the pole. Near $\sqrt s\,f=1$ the constants $\chi_3+\chi_{\bar3}$ enter as $\prod_w(1-\sqrt s\,f\,a^w)^{-1}$, which combines with the measure into $\prod_w(1-a^w)/(1-\sqrt s\,f\,a^w)$. For real $\sqrt s\,f<1$ this is bounded on the contour and tends to one, so the limit commutes with the integral and no contour is pinched. The remaining letters are those of minimal $\SU(3)$, $f_T+f_V\chi_8$, and $-f_V$. For the strings, each colored Young diagram of $X_*^k\mathcal E_k^{G_2}$ is the corresponding term of minimal $\SU(3)$ times $\prod_\square R(B_\square)$ (Section~\ref{sec:g2}). At $\sqrt s\,f=1$ we have $\sqrt p\,f=(uv)^{-1/2}$, and $\theta(1/z)=-z^{-1}\theta(z)$ gives $R(B)=1$ for every box. Hence
\begin{equation}
 \operatorname{Res}_{s f^2=1}\I_{G_2+\mathbf7}=\I_{\SU(3)}\,\PE[-f_V].
 \label{eq:G2res}
\end{equation}
There are no free hypermultiplets: $7-(14-8)=1$, and the one $\SU(3)$-singlet hypermultiplet is the vev direction.

\subsection*{Other flows}
The flows of Figure~\ref{fig:flows} are listed below. The column \emph{free} counts the free hypermultiplets other than the vev direction. The last column gives the string numbers for which $X_*^n\mathcal E_n$ at the pole equals the infrared term; we have verified the residue relations below for these string numbers.
\begin{equation}
\begin{array}{@{}llccccc@{}}
\text{UV} & \text{IR} & y & \text{mechanism} & \text{free} & X_*^{\rm UV}\to X_*^{\rm IR} & \text{strings}\\ \hline
 T(2,4) & T(2,3) & s\,l_2/l_1 & \text{pinch} & 6 & (uvp)^2\mu^4\to(uvp)^{3/2}\mu'^3 & n\leq 3\\
 T(2,3) & T(2,2) & s\,l_2/l_1 & \text{pinch} & 4 & (uvp)^{3/2}\mu^3\to uvp\,\mu'^2 & n\leq 4\\
 T(2,2) & (2,0)\ A_1 & s\,l^2 & \text{pinch} & 3 & uvp\,\mu^2\to\sqrt{uvp}/r & \text{all}\\
 (D_5,D_5)_{\min} & \text{E-string} & s\,x_jx_k & \text{pinch} & 16 & p^2uv\prod_lx_l^{1/2}\to\sqrt{puv} & n\leq 2\\
 G_2+\mathbf 7 & \SU(3)_{\min} & s\,f^2 & \text{zero weight} & 0 & p(uv)^2 f\to p^{1/2}(uv)^{3/2} & \text{all}
\end{array}
\end{equation}
For $T(2,k)\to T(2,k-1)$ with $k=3,4$ the mechanism is that of $T(2,2)$. With $l_i$ and $r_j$ the $\SU(k)_l$ and $\SU(k)_r$ fugacities, set $l_1=\lambda\sqrt s$ and $l_2=\lambda/\sqrt s$. The pinch freezes $a_k=\lambda/\mu$, the Young diagram attached to $a_k$ is empty, and an $\SU(k-1)$ integral over $a_i=(\mu/\lambda)^{1/(k-1)}b_i$, $i<k$, $\prod_ib_i=1$, remains. Through the string numbers of the table, the residue is $\I_{T(2,k-1)}(l',r',\mu')\,\PE\big[\frac{\sqrt s}{P}\sum_x(x+x^{-1})-f_V\big]$, with
\begin{itemize}
 \item $k=3$: $l_3=\lambda^{-2}$; $\mu'^2=\mu\lambda/r_3$, $l'^2=((\mu\lambda)^2r_3)^{-1}$, $r'^2=r_1/r_2$; $x=\lambda^3$ and $x=\lambda/(\mu^2r_j)$, $j=1,2,3$;
 \item $k=4$: $l_3=m/\lambda$, $l_4=1/(m\lambda)$; with $\kappa=(\lambda/\mu)^{1/3}$, $\mu'^3=\lambda\mu^2/r_4$, $l'_i/\mu'\in\{\kappa l_3/\mu,\ \kappa l_4/\mu,\ \kappa\mu r_4\}$ and $\mu'r'_j=\kappa\mu r_j$ for $j\leq3$; $x=\lambda^2m$, $x=\lambda^2/m$ and $x=\lambda/(\mu^2r_j)$, $j=1,\dots,4$.
\end{itemize}
For minimal $(D_5,D_5)$ conformal matter, $\Sp(1)$ with ten flavors and $\mathfrak{so}(20)$ fugacities $x_l$, the vev of weight $s\,x_jx_k$ pinches the $\Sp(1)$ contour. Through two strings, the residue is the E-string index at the eight $\SO(16)$ fugacities $x_l$, $l\neq j,k$, times sixteen free hypermultiplets in the $(\mathbf{16},\pm1)$ of $\mathfrak{so}(16)\times\mathfrak u(1)$ and $\PE[-f_V]$. With the vev direction and the $29$-dimensional Higgs branch of the E-string they account for the $46$-dimensional Higgs branch of $(D_5,D_5)_{\min}$.

Along every flow the winding weight follows the dual Coxeter number of the gauge algebra on the curve, $X_*\propto(uv)^{h^\vee/2}$, and at the pole the genera absorb the change, as in the two examples. The weights of $T(2,3)$ and $T(2,4)$ were not fitted, so these flows test the rule. The identities also compose. The chain
\begin{equation}
 T(2,4)\to T(2,3)+6\ \text{hypers}\to T(2,2)+10\ \text{hypers}\to(2,0)\ A_1+13\ \text{hypers}
\end{equation}
is the index version of partially resolving $\mathbb C^2/\mathbb Z_4$ to $\mathbb Z_3$, then to $\mathbb Z_2$, and finally to flat space.

\section{Compactification on a genus-\texorpdfstring{$g$}{g} surface}\label{sec:genus}
We now place the theory on $\mathbb S^3\times \mathbb S^1\times C_g$ and twist along $C_g$ by the Cartan of $\SU(2)_R$. We consider a closed surface, zero flavor flux, and $g\geq2$. The twisted partition function computes the superconformal index of the  effective four-dimensional theory obtained in the IR of the compactification on $C_g$. We will be interested in extracting from the 4d index the contributions of the 6d local operators and comparing these contributions with the protected operators counted by our 6d index. 

Upon compactification the four-dimensional theory has $\mathcal N=1$ supersymmetry for a generic $(1,0)$ theory, and its index is~\cite{Romelsberger:2005eg,Kinney:2005ej}
\begin{equation}
 \I(p_4,q_4,x)=\Tr_{\mathcal H(\mathbb S^3)}(-1)^F p_4^{j_1+j_2+R_4/2}q_4^{j_2-j_1+R_4/2}x^{f},
 \label{eq:4dindex}
\end{equation}
with Lorentz Cartans $j_1,j_2$.
We grade the index by the R-charge $R_4=2R$ inherited from six dimensions, where $R$ is the $\SU(2)_R$ Cartan with doublet weights $\pm\frac12$.

To connect the 6d index with the 4d index, choose the second rotation plane along $C_g$ and set $(u,v,p)=(q_4,S,p_4)$. For the $(1,0)$ twist the exponent of $S$ is the twisted spin $j=J_2+R$. An operator of spin $j$ is valued in $K^j$, where $K$ is the canonical bundle.
The derivative along this plane has weight $S$.

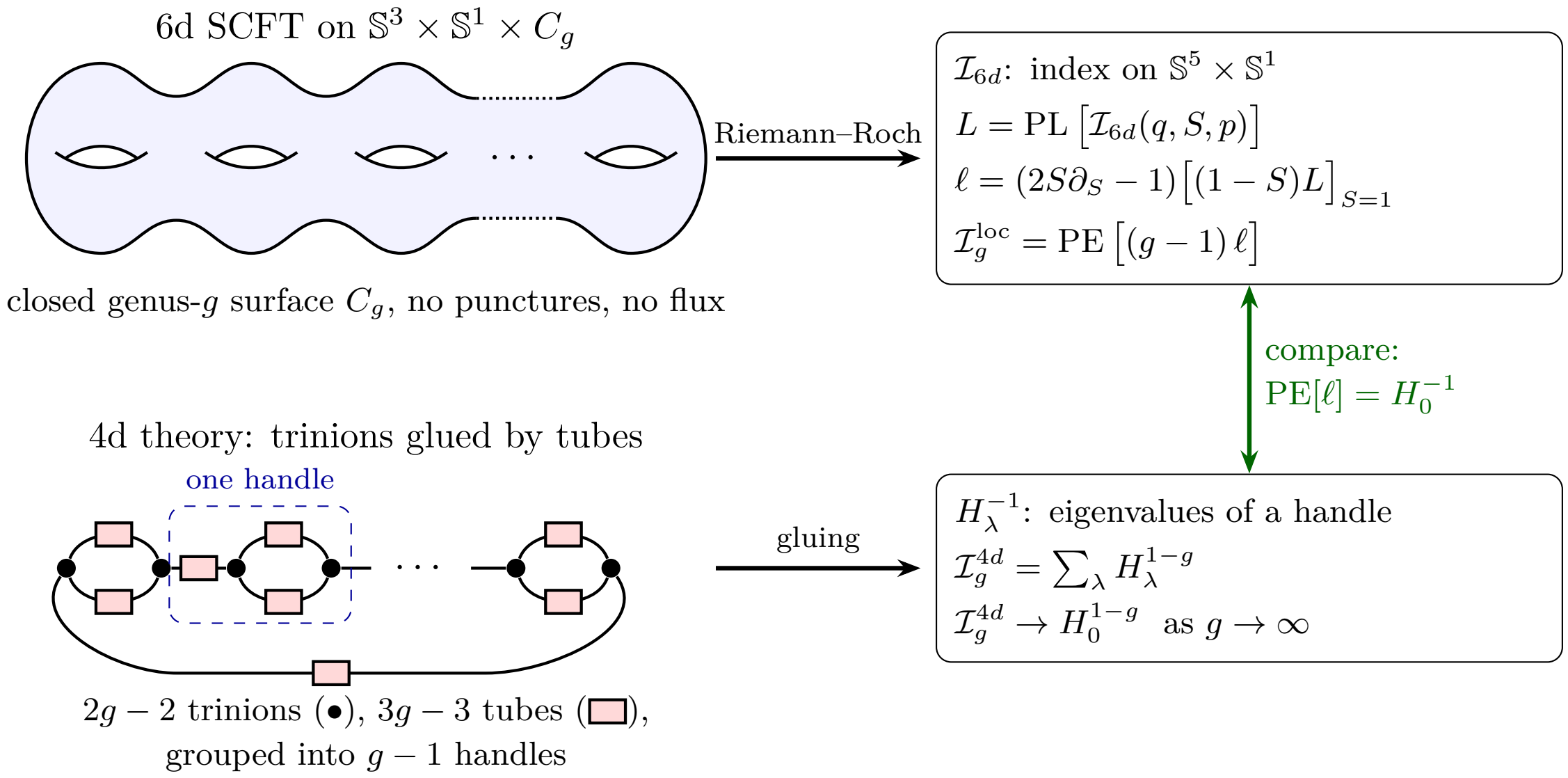
\begin{figure}[t]\centering
\begin{tikzpicture}[scale=0.95,
  tb/.style={tube,minimum width=3.4mm,minimum height=2.2mm},
  tri/.style={circle,fill,inner sep=1.8pt},
  box/.style={draw,rounded corners,fill=white,font=\footnotesize,align=left,inner sep=5pt,text width=5.6cm}]
  \fill[blue!5] (1.1,0.6) to[out=180,in=0] (0.35,0.95) to[out=180,in=0] (-0.4,0.62) to[out=180,in=0] (-1.15,0.95) to[out=180,in=0] (-1.9,0.62) to[out=180,in=0] (-2.65,0.95) to[out=180,in=90] (-3.4,0) to[out=-90,in=180] (-2.65,-0.95) to[out=0,in=180] (-1.9,-0.62) to[out=0,in=180] (-1.15,-0.95) to[out=0,in=180] (-0.4,-0.62) to[out=0,in=180] (0.35,-0.95) to[out=0,in=180] (1.1,-0.6) -- (1.9,-0.6) to[out=0,in=180] (2.65,-0.95) to[out=0,in=-90] (3.4,0) to[out=90,in=0] (2.65,0.95) to[out=180,in=0] (1.9,0.6) -- cycle;
  \draw[thick] (1.1,0.6) to[out=180,in=0] (0.35,0.95) to[out=180,in=0] (-0.4,0.62) to[out=180,in=0] (-1.15,0.95) to[out=180,in=0] (-1.9,0.62) to[out=180,in=0] (-2.65,0.95) to[out=180,in=90] (-3.4,0) to[out=-90,in=180] (-2.65,-0.95) to[out=0,in=180] (-1.9,-0.62) to[out=0,in=180] (-1.15,-0.95) to[out=0,in=180] (-0.4,-0.62) to[out=0,in=180] (0.35,-0.95) to[out=0,in=180] (1.1,-0.6);
  \draw[thick] (1.9,0.6) to[out=0,in=180] (2.65,0.95) to[out=0,in=90] (3.4,0) to[out=-90,in=0] (2.65,-0.95) to[out=180,in=0] (1.9,-0.6);
  \draw[thick,densely dotted] (1.1,0.6) -- (1.9,0.6) (1.1,-0.6) -- (1.9,-0.6);
 \foreach \c in {-2.65,-1.15,0.35,2.65}{
   \fill[white] (\c-0.36,0.008) to[bend left=35] (\c+0.36,0.008) to[bend left=27.3] (\c-0.36,0.008);
   \draw[thick] (\c-0.46,0.06) to[bend right=35] (\c+0.46,0.06);
   \draw[thick] (\c-0.36,0.0) to[bend left=35] (\c+0.36,0.0);}
 \node at (1.5,0) {$\cdots$};
 \node[font=\footnotesize,align=center] at (0,-1.45) {closed genus-$g$ surface $C_g$, no punctures, no flux};
 \node[font=\small] at (0,1.3) {6d SCFT on $\mathbb S^3\times\mathbb S^1\times C_g$};
 \draw[->,very thick] (3.5,0)--(5.55,0) node[midway,above,font=\scriptsize]{Riemann--Roch};
 \node[box,anchor=west] (six) at (5.7,0)
  {$\I_{6d}$: index on $\mathbb S^5\times\mathbb S^1$\\[3pt]
   $L=\PL\big[\I_{6d}(q,S,p)\big]$\\[3pt]
   $\ell=(2S\partial_S-1)\big[(1-S)L\big]_{S=1}$\\[3pt]
   $\I^{\rm loc}_g=\PE\big[(g-1)\,\ell\big]$};
 \begin{scope}[shift={(0,-4.1)}]
  \node[font=\small] at (0,1.3) {4d theory: trinions glued by tubes};
  \foreach \k/\x in {1/-3.0,2/-1.3,3/1.5}{
    \node[tri] (A\k) at (\x,0) {}; \node[tri] (B\k) at (\x+0.95,0) {};
    \draw[thick] (A\k) to[bend left=70] node[tb] {} (B\k);
    \draw[thick] (A\k) to[bend right=70] node[tb] {} (B\k);}
  \draw[thick] (B1) -- node[tb] {} (A2);
  \draw[thick] (B2) -- (0.05,0); \node at (0.55,0) {$\cdots$}; \draw[thick] (1.05,0) -- (A3);
  \draw[thick] (B3) to[out=-55,in=0] (1.2,-1.05) -- node[tb] {} (-1.9,-1.05) to[out=180,in=-125] (A1);
  \draw[dashed,rounded corners=4pt,blue!60!black] (-1.97,-0.55) rectangle (-0.15,0.62);
  \node[font=\scriptsize,blue!60!black] at (-1.06,0.9) {one handle};
  \node[font=\footnotesize,align=center] at (0,-1.65) {$2g-2$ trinions ($\bullet$), $3g-3$ tubes (\tikz[baseline=-0.6ex]\node[tb]{};),\\ grouped into $g-1$ handles};
  \draw[->,very thick] (3.5,0)--(5.55,0) node[midway,above,font=\scriptsize]{gluing};
  \node[box,anchor=west] (four) at (5.7,0)
   {$H_\lambda^{-1}$: eigenvalues of a handle\\[3pt]
    $\I^{4d}_g=\sum_\lambda H_\lambda^{1-g}$\\[3pt]
    $\I^{4d}_g\to H_0^{1-g}$ \ as $g\to\infty$};
 \end{scope}
 \draw[<->,very thick,green!40!black] (six.south) -- (four.north) node[midway,right,font=\footnotesize,align=left]{compare:\\ $\PE[\ell]=H_0^{-1}$};
\end{tikzpicture}
\caption{Large-genus comparison for a closed surface without punctures or flux. Top: the six-dimensional index on $\mathbb S^5\times\mathbb S^1$ is reduced with the Riemann--Roch rule \eqref{eq:RR}, which gives the contribution $\I^{\rm loc}_g$ of six-dimensional local operators. Bottom: the four-dimensional theory is glued from $2g-2$ trinions and $3g-3$ tubes. Grouping them into $g-1$ handles, each a torus with two punctures, gives $\I^{4d}_g=\sum_\lambda H_\lambda^{1-g}$ as in \eqref{eq:vacua}. At large genus the leading eigenvalue $H_0^{-1}$ dominates, and the proposal is $\PE[\ell]=H_0^{-1}$.}
\label{fig:genus}
\end{figure}

It is convenient to consider the plethystic log of the index.
This plethystic log can be decomposed into characters of irreps of the superconformal group. In particular these characters in 6d are proportional to the factor $1/P$ which generates a tower of descendants.
Removing the tower corresponding to the derivatives on the Riemann surface multiplies the single-letter expression by $1-S$.
One can then compute the weighted number of modes of the  operators in 4d obtained by appropriately smearing the 6d operator on the Riemann surface using the Riemann--Roch theorem~\cite{GRRlocal,BRZlocal}\footnote{See also Appendix E of \cite{Kim:2017toz} and \cite{Sacchi:2021afk,Rastelli:2025nyn} for similar considerations in other dimensions.}
\begin{equation}
 h^0(C_g,K^j)-h^1(C_g,K^j)=(g-1)(2j-1).
\end{equation}
Thus a scalar gives $1-g$ and a one-form gives $g-1$. Applied coefficientwise to $L=\PL[\I_{6d}(q_4,S,p_4;x)]$, this yields a proposal for the contribution of local 6d operators to the 4d index~\cite{GRRlocal}
\begin{equation}
 \ell=\left.(2S\partial_S-1)\big[(1-S)L\big]\right|_{S=1},
 \qquad \I_g^{\rm loc}=\PE[(g-1)\ell].
 \label{eq:RR}
\end{equation}
Here $L$ is the plethystic log of the 6d index.\footnote{The counting rule was motivated in~\cite{GRRlocal} for theories that are effectively free, where four-dimensional operators are products of independent modes of six-dimensional operators on $C_g$. We expect it to hold more generally, for the following reasons. In each charge sector the index is a supertrace over the $Q$-cohomology of the twisted theory, which is holomorphic along $C_g$. It is therefore an Euler characteristic. The index does not distinguish generators from relations. An Euler characteristic is, however, unchanged if the algebra of local operators is replaced by a free graded-commutative algebra with a differential where relations and syzygies become generators of alternating statistics. In such a model the theory is effectively free, and the counting of~\cite{GRRlocal} applies to each generator. The series $L$ is the signed character of these generators, up to cancellations between terms with equal charges. Such terms carry the same power of $S$, hence the same twisted spin and the same Riemann--Roch count, so the cancellations do not affect \eqref{eq:RR}. Moreover, \eqref{eq:RR} computes only the part of $\log\I_g$ proportional to $g-1$, and this part is fixed by local data on $C_g$. Contributions that are not local on $C_g$ come from surface operators wrapped on $C_g$, and these correspond, conjecturally, to the sectors $\lambda\neq0$ in \eqref{eq:vacua} below.  The argument requires $(1-S)L$ to be regular at $S=1$, which relations involving derivatives along $C_g$ could violate; we assume regularity below. The rule was used in reverse in~\cite{GRRlocal} for the finite-$N$ Schur index of the $(2,0)$ theory, where trace relations are present, and it reproduced the result of~\cite{Kim:2012ava}. All the comparisons below likewise involve interacting theories.} The comparison we make in this section is summarized in Figure~\ref{fig:genus}.

\subsection*{The class S comparison}
The $(2,0)$ theory with the $\mathcal N=2$ twist is our first example of \eqref{eq:RR}. The 4d index of the class $\mathcal S$ theory obtained by compactifying the 6d $(2,0)$ theory on a closed surface can be written as a TQFT expression summing over the irreps of the algebra associated to the 6d SCFT \cite{Gadde:2011ik,Gadde:2011uv}
\begin{equation}
 \I^{4d}_g=\sum_\lambda H_\lambda^{1-g}
 =H_0^{1-g}\left[1+\sum_{\lambda\ne0}
                  (H_0/H_\lambda)^{g-1}\right].
 \label{eq:vacua}
\end{equation}
This expansion can be thought of as related to expanding the index with punctures in terms of eigenfunctions of the elliptic Ruijsenaars--Schneider model. The label $\lambda$ thus labels these eigenfunctions and corresponds to irreps of $A_1$.
Here $H_\lambda^{-1}$ is the factor for adding a handle in sector $\lambda$. It was proposed in~\cite{GRRlocal,BRZlocal,BeemNair} that $H_0$ should be computable in terms of six-dimensional local operators. In particular, we consider the identification $\PE[\ell]=H_0^{-1}$. The reduction then gives precisely $H_0^{1-g}$. At finite genus the other terms of \eqref{eq:vacua} can contribute. Choosing the various parameters ({\it e.g.} $p_4$ and $q_4$) so that $\lambda=0$ dominates, they are suppressed as the genus increases. See for example~\cite{Nazzal:2023wtw, Kim:2024mnp}.
From now on we write $p,q$ for $p_4,q_4$. Thus $(u,v,p)_{\rm 6d}=(q,S,p)$, and $q$ no longer denotes the common rotation grading of Sections~\ref{sec:rank1} and~\ref{sec:CM}.

For the $(2,0)$ theory of type $A_{N-1}$ with the $\mathcal N=2$ twist we hold $M=\sqrt{s}\,\mu=t$ fixed. In \eqref{eq:20AN} the Coulomb parameters at the principal point are independent of $S$, so at every $S$ the index is the product of the Casimir prefactor and the normalized instanton factor. Since $\ell$ in \eqref{eq:RR} is linear in the plethystic logarithm, it is the sum of their contributions. For every $N$ we propose
\begin{equation}
 \PE[\ell]=H_0^{-1},\qquad \I^{\rm loc}_g=H_0^{1-g},
 \label{eq:20exact}
\end{equation}
where $H_0^{-1}$ is defined independently by four-dimensional computation in \eqref{eq:vacua}. At $p^0$ the identification can be checked in closed form, assuming \eqref{eq:20AN}. Only the prefactor in \eqref{eq:20AN} contributes, and \eqref{eq:RR} gives
\begin{equation}
 \ell\big|_{p^0}=-\frac{t+q}{1-q}\sum_{i=1}^{N-1}t^i,\qquad
 \PE\big[\ell|_{p^0}\big]=\prod_{i=1}^{N-1}(t^{i+1};q)\,(qt^{i};q).
\end{equation}
This is the handle factor $H_0^{-1}$ of the trivial irrep in the Macdonald index~\cite{Gadde:2011uv}. At $t=q$ it becomes $\prod_{i=2}^N(q^i;q)^2$, as required in the Schur limit.

For $A_1$ $(2,0)$ we tested the conjecture \eqref{eq:RR} directly and extensively. We have built the six-dimensional index numerically, extracted $\ell$, and compared $\PE[(g-1)\ell]$ with the Lagrangian index of the genus-$g$ class S theory~\cite{Gaiotto:2009we,Gaiotto:2009hg}. As $g$ increases, $\I^{4d}_g-\I^{\rm loc}_g$ vanishes to an order that grows linearly with $g$, starting at $(pq)^{(g-1)/2}$.

For the zero-flux  $\mathcal N=1$ twist of the $A_1$ $(2,0)$ theory we tested the leading handle amplitude of the theories of~\cite{Benini:2009mz,Bah:2012dg,BeemGaddeNS}. Let $R_1,R_2$ generate rotations of the two orthogonal planes of the $\SO(5)_R$ vector, normalized to give unit charge to each corresponding complex scalar. The twisted spin is $J_2+\tfrac12(R_1+R_2)$. We grade \eqref{eq:4dindex} by $R_4=2R_2$ and let $\tau$ grade $R_1-R_2$, so that the superconformal point is $\tau=(pq)^{1/2}$. Thus $\sqrt{s}\,\mu\to S^{1/2}\tau$. For $A_1$ the genus-$g$ theories are built from free trifundamentals glued by $\mathcal N=1$ vector multiplets. The trinions come in two types, with the trifundamental carrying $R_1$ or $R_2$, and each gluing joins trinions of opposite type. The genus-$g$ theory consists of $g-1$ copies of a block made of two trinions of opposite type glued along two punctures. The difference $\I^{4d}_g-\I^{\rm loc}_g$ starts at order $(pq)^{(g-1)/2}$, as for the $\mathcal N=2$ twist.

\subsection*{The E-string}
The $(1,0)$ twist generally preserves four-dimensional $\mathcal N=1$ supersymmetry. We compare with the 4d theories found for each compactification~\cite{Kim:2017toz,Razamat:2018gro,Razamat:2019ukg}.
For the E-string the relevant expansion is related to eigenfunctions of the $BC_1$ van~Diejen model~\cite{Nazzal:2018brc,Nazzal:2021tiu,Nazzal:2023wtw}. Thus we can write the 4d index as a sum over irreps of $\SU(2)$
\begin{equation}
 \I_g^{4d}=\sum_{n\ge0}(\widehat H_n^{-1})^{g-1}\,.
 \label{eq:Egluing}
\end{equation}
The conjecture~\eqref{eq:RR} predicts the $n=0$ term. To evaluate it, twist the $v$ plane and set $u=q$, $v=e^\hbar$. Assume that $L$ has at most a simple pole at $\hbar=0$, $L=A_{-1}/\hbar+A_0+O(\hbar)$. Since $S=v=e^\hbar$, we have $S\partial_S=\partial_\hbar$ and $1-S=-\hbar-\frac12\hbar^2+\dots$, so \eqref{eq:RR} gives $\ell=-2A_0$. In $\log\I_{6d}=\sum_{m\ge1}\frac1m L(q^m,e^{m\hbar},p^m;x^m)$ the $\hbar^0$ part of the $m$-th term is $\frac1m A_0$ with all fugacities raised to the $m$-th power. Hence $\PE[\ell]=\exp\big(-2[\hbar^0]\log\I_{6d}\big)$, assuming the sum over $m$ can be exchanged with the expansion in $\hbar$. Write $\log\sum_k Q^k\mathcal E_k=\mathcal W(Q)/\hbar+U(Q)+O(\hbar)$ at fixed $Q$, with $\mathcal E_k$ as in \eqref{eq:Eframes}. Since $Q=\sqrt{uvp}$ depends on $v=e^\hbar$, expanding $\mathcal W(Q)/\hbar$ to order $\hbar^0$ produces the additional term $\tfrac12 Q\partial_Q\mathcal W$. Including the tensor multiplet, the proposed identification is
\begin{equation}
 \widehat H_0^{-1}=\PE[\ell]=(p;p)(q;q)\exp\big[-Q\partial_Q\mathcal W-2U\big]_{Q=\sqrt{pq}} .
 \label{eq:Ehandle}
\end{equation}
From the six-dimensional index, in $E_8$ characters,
\begin{equation}
\begin{array}{c|l}
 p^kq^b & \ell_{k,b}\\ \hline
 1,1 & \mathbf{248}+3\\
 1,b\ge2 & \mathbf{248}+4\\
 2,2 & -3\cdot\mathbf{3875}-4\cdot\mathbf{248}-5\\
 2,3 & -3\cdot\mathbf{3875}-7\cdot\mathbf{248}-10\\
 3,3 & 5\cdot\mathbf{147250}+7\cdot\mathbf{30380}+18\cdot\mathbf{3875}+22\cdot\mathbf{248}+11\\
 3,4 & 5\cdot\mathbf{147250}+12\cdot\mathbf{30380}+30\cdot\mathbf{3875}+50\cdot\mathbf{248}+40
\end{array}
\end{equation}
At order $pq$ the moment maps contribute $248(g-1)$ to the difference between marginal operators and conserved currents. Indeed, at the symmetry-preserving point $h^0(K)=g$ and $h^1(K)=1$ give $g$ adjoints of marginal operators and one adjoint of currents in this sector. The stress tensor contributes $3g-3$ complex-structure moduli~\cite{Kim:2017toz}.

The handle factors $\widehat H_n^{-1}$ in \eqref{eq:Egluing} can be computed independently from the four-dimensional theories of~\cite{Kim:2017toz}, by gluing their trinions and tubes (see also~\cite{Razamat:2020bix,Kim:2023qbx} for E-string trinions). We compared $\PL[\widehat H_0^{-1}]$ obtained in this way with $\ell$ on the $E_7\times\U(1)$ slice, setting all eight $\SO(16)$ fugacities equal to $t$. The coefficients of $p$ and $p^2$ agree exactly in $q$. We also find agreement for $\ell_{3,3}$ and $\ell_{3,4}$, both of which receive contributions from the three-string genus. Higher orders require more strings. On this slice the elliptic blowup equations~\cite{Gu:2019pqj} determine the genera recursively from the one-string genus and one coefficient of the two-string genus~\cite{Kim:2014dza} at each order in $p$. At order $p^d$ only winding numbers $k\le d$ contribute to the plethystic logarithm, so $\ell$ follows exactly order by order. Through $p^{12}$ it agrees with $\PL[\widehat H_0^{-1}]$ from the four-dimensional theories at three values of $q$ and $t$.

At finite genus the terms with $n\ge1$ in \eqref{eq:Egluing} also contribute. They first appear at order $(pq)^{g-1}$, so at fixed order $p^d$ the local prediction reproduces the full index for $g\ge d+2$.

\subsection*{Non-Higgsable clusters $\SU(3)$ and $\SO(8)$}

For $\SU(3)$ and $\SO(8)$ we apply \eqref{eq:RR} to the polynomial slices reconstructed in Section~\ref{sec:NHC}. Assuming these polynomials are complete, we obtain for $\SU(3)$
\begin{equation}
\begin{aligned}
 \ell|_{p}&=\frac{3q+q^2+5q^3}{1-q},\qquad
 \ell|_{p^2}=\frac{4q+6q^2+8q^3-9q^4-7q^5-11q^6}{1-q},\\
 \ell|_{p^3}&=q\,(9+18q+13q^2-19q^3-71q^4-104q^5-92q^6-49q^7-17q^8).
\end{aligned}
\end{equation}
The genus-$g$ theories of \cite{Razamat:2018gro} are $\SU(3)$ quivers with $4(g-1)$ gauge nodes. We computed their index independently, by gluing $g-1$ copies of a torus with two punctures. Its large-genus letter agrees with the slices $p$ and $p^2$ through $q^{80}$, and with the polynomial $\ell|_{p^3}$ coefficient by coefficient. Extending the reconstruction of Section~\ref{sec:NHC} to $p^5$, with up to thirteen strings, gives
\begin{equation}
\begin{aligned}
 (1-q)\,\ell|_{p^4}={}&9q-28q^3-115q^4-120q^5+9q^6+234q^7+351q^8+216q^9+11q^{10}\\
 &-186q^{11}-169q^{12}-136q^{13}-44q^{14}-23q^{15},\\
 (1-q)\,\ell|_{p^5}={}&9q-7q^2-73q^3-183q^4-50q^5+478q^6+1164q^7+1238q^8+141q^9\\
 &-1413q^{10}-2347q^{11}-1853q^{12}-613q^{13}+513q^{14}+971q^{15}+859q^{16}\\
 &+596q^{17}+304q^{18}+172q^{19}+56q^{20}+29q^{21},
\end{aligned}
\end{equation}
and the four-dimensional index reproduces both coefficient by coefficient. 

For $\SO(8)$,
\begin{equation}
 \ell|_{p}=\frac{3q+q^2}{1-q},\quad \ell|_{p^2}=\frac{4q+7q^2-9q^5}{1-q},\quad \ell|_{p^3}=\frac{4q+7q^2-23q^4-16q^5+13q^6+11q^7}{1-q},
\end{equation}
and $\ell|_{p^4}=4q+11q^2-12q^3-61q^4-85q^5-37q^6+63q^7+74q^8+40q^9+19q^{10}$. The trinion of \cite{Razamat:2018gro} has a puncture whose $\SU(2)^2$ is expected to enhance to $\SU(4)$, so the closed surfaces are not Lagrangian. Assuming the enhancement, and requiring that at order $p^{n/4}$ the representations on any two legs have at most $n$ boxes in total, as for the Lagrangian trinion, the trinion index lifts consistently and uniquely to $\SU(4)^3$ characters through $p^3$, and the resulting large-genus letter agrees through this order with $\ell$. At $p^4$ the lift is not unique. In gluings in which no trinion has two of its legs glued to each other, a single direction of the ambiguity reaches the letter. It shifts the answer by
\[
 \delta\ell|_{p^4}=2F(q)(1-q)^3(1-q^2)^3,\qquad F(q)=O(q^4),
\]
where the bound follows from $p\leftrightarrow q$ symmetry and the lower slices. The lift thus fixes only the coefficients through $q^3$ at this order. Setting the components with eight boxes at each puncture to zero reproduces the displayed polynomial. We regard this completion as a prediction of the six-dimensional calculation.

\subsection*{Non-Higgsable clusters \texorpdfstring{$F_4$, $E_6$, $E_7$ and $E_8$}{F4, E6, E7 and E8}}
For $F_4,E_6,E_7,E_8$ we know of no four-dimensional construction. Assuming that the reconstructed slices of Section~\ref{sec:NHC} receive no further contributions to $\ell$, we predict
\begin{equation}
 \ell|_{p}=\frac{3q+q^2}{1-q},\qquad \ell|_{p^2}=\frac{4q+q^2}{1-q},\qquad \ell|_{p^3}=4q+5q^2,
\end{equation}
with an extra $13q^7/(1-q)$ in $\ell|_{p^3}$ for $F_4$. The coefficient of $pq$ gives $3(g-1)$ marginal operators minus currents. Assuming there are no continuous flavor currents, including accidental ones, these marginal operators are exactly marginal~\cite{GreenMarginal}. This predicts a conformal manifold of dimension $3g-3$, consistent with the complex-structure moduli.

\subsection*{Conformal matter}
In each example below we apply \eqref{eq:RR} to the slices of the six-dimensional index found in Section~\ref{sec:CM}, and compare the result with the index of the four-dimensional theories obtained by compactification on a genus-$g$ surface. In the four-dimensional index the subleading terms, the analogues of $\lambda\neq0$ in \eqref{eq:vacua}, first contribute at an order in $p$ that grows with $g$. A slice $p^k$ can therefore be compared only for $g$ large enough.

For $T(2,2)$, in $\mathfrak{so}(7)$ characters, $\ell|_p=\big(q(\chi_{21}+3)+q^2(1-3\chi_7)\big)/(1-q)$ and
\begin{equation}
 (1-q)\,\ell|_{p^2}=q(\chi_{21}+4-3\chi_7)-q^2(2+4\chi_7+3\chi_{35})+q^3(12\chi_7+5\chi_{35})+q^4(5\chi_7-7\chi_{21}-9)-7q^5 .
\end{equation}
With all flavor fugacities set to one, $\ell|_{p^2}=4q-131q^2+128q^3+7q^4$. We obtained the same result by extrapolating the six-dimensional index numerically to $S\to1$. The four-dimensional theories are the $\mathcal N=1$ quivers of class $\mathcal S_2$ of~\cite{Razamat:2019ukg}, with $10(g-1)$ $\SU(2)$ gauge nodes. Only an $\mathfrak{su}(4)$ subalgebra of $\mathfrak{so}(7)$ is manifest in them. We compared the plethystic logarithm of their index with $(g-1)\ell$. At order $p$ the two agree for $g=3,4,5$, through $q^{40}$ with flavor fugacities set to one and through $q^8$ in $\mathfrak{so}(7)$ characters. At order $p^2$ they agree for $g=4,\dots,8$ through $q^{30}$ with flavor fugacities set to one, and for $g=4,5$ through $q^{21}$ in $\mathfrak{so}(7)$ characters. At $g=2$ and $g=3$ the four-dimensional index contains additional terms, for example $4pq(1-q)$ at $g=2$, which come from the subleading terms of the handle expansion.

For $T(2,3)$,
\begin{equation}
 \ell|_{p}=\frac{q(\chi_{35}+3)-2q^2}{1-q},\qquad
 \ell|_{p^{3/2}}=\frac{2\chi_{20}\,q^{3/2}(1-2q)}{1-q},\qquad
 \ell|_{p^2}=\frac{(\chi_{35}+1)\,q(1-3q)}{1-q}.
\end{equation}
The term $-2q^2$ in $\ell|_p$ removes the current of the anomalous $\mathfrak u(1)$, and the baryons contribute $40(g-1)$ operators at order $(pq)^{3/2}$. The four-dimensional theories of~\cite{Razamat:2019ukg} for $k=3$ make only $\mathfrak{su}(3)^2\times\mathfrak u(1)$ manifest. Their index reproduces all three slices, through order $p^2$, in $\mathfrak{su}(6)$ characters for $g=3,\dots,9$. At $g=2$ there is one additional term, from the subleading terms of the handle expansion. For $T(2,4)$,
\begin{equation}
 \ell|_{p}=\frac{q(\chi_{63}+3)-2q^2}{1-q},\qquad \ell|_{p^{3/2}}=0,\qquad
 \ell|_{p^2}=\frac{(\chi_{63}+1)\,q(1-3q)+\chi_{70}\,q^2(3-5q)}{1-q}.
\end{equation}
For $k=4$ the order-$p$ term of the four-dimensional index agrees with $(g-1)\ell|_p$ for $g=2,\dots,7$, at a generic value of the manifest $\mathfrak{su}(4)^2\times\mathfrak u(1)$ fugacities, and its $p^{3/2}$ slice vanishes, as predicted. We could not compute the four-dimensional index at order $p^2$, where the baryons first appear. For all three theories the central charges of the four-dimensional theories, $a=\frac{6+24k^2}{16}(g-1)$ and $c=\frac{4+25k^2}{16}(g-1)$, agree with those obtained from the six-dimensional anomaly polynomial.

For minimal $(D_5,D_5)$ conformal matter,
\begin{equation}
 \ell|_{p}=\frac{q(\chi_{190}+3)+q^2}{1-q},\quad \ell|_{p^{3/2}}=\frac{2\chi_{512}q^{3/2}}{1-q},\quad
 \ell|_{p^2}=\frac{q(\chi_{190}+4)+q^2(1-3\chi_{209})}{1-q}.
\end{equation}
The four-dimensional theories are built from the minimal trinions of~\cite{Razamat:2019ukg}. Two of them are glued into a trinion with a $\USp(4)$ puncture, and we find that each trinion must be glued to its mirror image to cancel a mixed gauge anomaly. At generic values of all ten $\mathfrak{so}(20)$ fugacities, the plethystic logarithm of the genus-$g$ index agrees with $(g-1)\ell$ through order $p^2$, for $g=3,\dots,6$. With all flavor fugacities set to one we can go further. We computed the three- and four-string genera from the $\mathrm{O}(3)$ and $\mathrm{O}(4)$ gauge theories on the strings~\cite{Kim:2014dza,Kim:2015fxa}, and the six-dimensional index then gives
\begin{equation}
\begin{aligned}
 \ell|_{p^{5/2}}&=\frac{1024q^{3/2}-41984q^{5/2}-2048q^{7/2}}{1-q},\\
 \ell|_{p^3}&=\frac{194q-626q^2-229348q^3-25576q^4-957q^5-5q^6}{1-q},\\
 \ell|_{p^{7/2}}&=\frac{1024q^{3/2}-44032q^{5/2}+717824q^{7/2}+58368q^{9/2}}{1-q},
\end{aligned}
\end{equation}
At this specialization the plethystic logarithm of the genus-$g$ index agrees with $(g-1)\ell$ through order $p^{7/2}$, for $g=3,\dots,8$.

\section{Compactifications with flux for global symmetries}\label{sec:flux}

Let us consider the compactification of a 6d SCFT on a surface which can also carry a flux $\zeta$ in a Cartan generator of the six-dimensional flavor symmetry. An operator of twisted spin $j$ and flavor weight $w$ is then a section of $K^j\otimes L_w$, with $\deg L_w=-\langle w,\zeta\rangle$. Here $\langle w,\zeta\rangle$ is the pairing between weights and the Cartan subalgebra; in an orthonormal basis $\langle w,\zeta\rangle=\sum_i w_i\zeta_i$. Riemann--Roch gives $(g-1)(2j-1)-\langle w,\zeta\rangle$ modes. Applied coefficientwise this yields
\begin{equation}
 \PL[\I^{\rm loc}_{g,\zeta}]=(g-1)\,\ell-D_\zeta\Phi,\qquad
 \Phi=\big[(1-S)L\big]_{S=1},\qquad D_\zeta x^w=\langle w,\zeta\rangle x^w .
 \label{eq:fluxrule}
\end{equation}
As in \eqref{eq:RR}, $\I^{\rm loc}_{g,\zeta}$ is the contribution of six-dimensional local operators. We identify it with the leading term of the four-dimensional index, and at finite genus and flux the other terms, as in \eqref{eq:vacua}, also contribute. $\Phi$ is the coefficient of the pole $1/(1-S)$ of $L=\PL[\I_{6d}]$ at $S=1$. Unlike $\ell$ it receives no contribution from the tensor multiplet that $D_\zeta$ can see: the free tensor gives $\Phi_T=-\frac{p+q}{(1-p)(1-q)}$, which is flavor neutral and is annihilated by $D_\zeta$. $\Phi$ is symmetric under $p\leftrightarrow q$. On a torus only the second term survives. 

Consider a four-dimensional theory obtained by compactification on a torus.
We can often construct it by gluing $N$ copies of a basic flux tube theory such that the index of the flux tube is
\begin{equation}
\sum_n \mathcal T_n \psi_n(x)\,\psi_n(y)\,,
\end{equation}
where $x$ and $y$ are fugacities for the puncture symmetries.
The index of the torus is then
\begin{equation}
\I_{\mathbb T^2}=\sum_n \mathcal T_n^N\,.
\end{equation}
The leading term dominates for a range of parameters where $|\mathcal T_n/\mathcal T_0|<1$ for $n>0$ and the sum converges~\cite{Nazzal:2023wtw}. With $\zeta_{\rm unit}$ the total flux of the repeating unit, the identification of the local contribution with the leading term gives, through \eqref{eq:fluxrule},
\[
 \mathcal T_0=\PE[\ell_{\rm flux}],\qquad
 \ell_{\rm flux}=-D_{\zeta_{\rm unit}}\Phi.
\]
A single tube suffices when its colors permit identical gluing, and then $\mathcal T_n$ are the eigenvalues of the tube. For a period of $d$ tubes we write $\mathcal T_0^{[d]}$ for the leading eigenvalue of the whole period. We fix the flux by integrating the six-dimensional anomaly polynomial with general Cartan flux and matching the four-dimensional anomalies.

\paragraph{A free-field check.} The rule \eqref{eq:fluxrule} keeps a signed count of protected modes. Take a full hypermultiplet with flavor weights $x^{\pm1}$ and flux $m$, so that $\deg L_+=-m$. Its scalars have twisted spin $\frac12$. For a chosen spin structure $K^{1/2}\otimes L_-$ is Serre dual to $K^{1/2}\otimes L_+$, and Riemann--Roch gives
\begin{equation}
 h^0(K^{1/2}\otimes L_+)-h^0(K^{1/2}\otimes L_-)=-m.
 \label{eq:hyp-modes}
\end{equation}
The two spaces give chiral multiplets of opposite flavor charge, both with $R_4=1$ in \eqref{eq:4dindex}, and each such pair cancels in the index since $\Gamma_e(z;p,q)\Gamma_e(pq/z;p,q)=1$. Accordingly,
\begin{align}
 (1-S)L_{H}&=\frac{\sqrt{pqS}\,(x+x^{-1})}{(1-p)(1-q)},
 &\ell_H&=0,\nonumber\\
 \I_{H,g,m}
 &=\PE\Big[
 \frac{m\sqrt{pq}\,(x^{-1}-x)}{(1-p)(1-q)}\Big]
 =\Gamma_e(\sqrt{pq}\,x^{-1};p,q)^m ,
 \label{eq:hyp-free}
\end{align}
which gives $|m|$ unpaired chiral multiplets of flavor charge $-\operatorname{sign}(m)$ for $m\ne0$. For $m=0$ the result is one even when both spaces of sections are nonzero.

\subsection*{The E-string on a torus}
For $E_7\times \U(1)$ flux write $\zeta=\frac F2(1,\dots,1)$ in the $\SO(16)$ basis. The two-octet tube of \cite{Kim:2017toz}, glued as in that reference, then has $F=-\frac12$\footnote{Flux assigned to a tube depends on its boundary data. On a closed surface the total flux and the puncture identifications must define an allowed flavor bundle. A fractional abelian flux can be accompanied by a center twist of the commutant because the two groups share a discrete quotient~\cite{Kim:2017toz}. In gluing the octet tubes one must also track the conjugation of the flavor embedding at successive boundaries.}, and a ring of $N$ tubes has $F=-\frac N2$. At $p=0$ the tube eigenvalues are $\mathcal T_n=t^{-2n}$, where $t$ is the $\U(1)$ fugacity, so the leading eigenvalue dominates for $|t|>1$. We propose the following all-orders expression with the $E_7$ fugacities set to one,
\begin{equation}
 \mathcal T_n=t^{-2n}\exp\Big[-\tfrac14\,t\partial_t\mathcal W(Q_n)\Big],
\end{equation}
where $\mathcal W$ is the Nekrasov--Shatashvili free energy with all eight $\SO(16)$ masses equal to $t$, and $Q_n=\sqrt{pq}\,q^n$. At $n=0$ the exponential gives $\PE[\ell_{\rm flux}]$ by the same expansion in $\hbar$ as in \eqref{eq:Ehandle}. The genus $g-1$ thus couples to $Q\partial_Q\mathcal W+2U$, and the flux to $t\partial_t\mathcal W$.

We tested \eqref{eq:fluxrule} directly against the six-dimensional index, with no closed formula. On the $E_7\times \U(1)$ slice the index fixes the coefficients $p^kq^b$ with $3\min(k,b)+\max(k,b)\le13$. The leading eigenvalue of the four-dimensional tube agrees with every one of them, through $p^5$. The coefficients $p^3q^3$ and $p^3q^4$ come from three-string terms. At generic $E_7$ fugacities the ring must alternate the octet fugacities $a$ and $1/a$ between neighboring tubes. A ring with the same octet at every node matches the linear anomalies of the same flux but not the cubic Cartan anomalies of six dimensions, so it does not correspond to any Cartan flux. With alternation the comparison uses $\frac12\PL[\mathcal T_0^{[2]}]$ per tube and holds in full $E_7\times \U(1)$ characters.

Two further tubes of \cite{Kim:2017toz} carry flux in other directions of $E_8$. In each case the anomalies fix the flux per tube and all other anomalies of the rings then match. We compared at generic values of all eight $E_8$ fugacities:
\begin{itemize}
 \item for the $\SO(14)\times \U(1)$ tube, $\zeta=-e_1$, with agreement through $p^4$;
 \item for the $E_6\times \SU(2)\times \U(1)$ tube, $\zeta=\frac14(-3,-3,1^6)$, half the coweight of node $7$, with agreement through $p^4$.
\end{itemize}
Graded by the $\U(1)$ charge, the four-dimensional letters are integers equal to the predicted multiplicities. 

\subsection*{Conformal matter on a torus}
For $T(2,k)$ the tube is the free trinion of class $\mathcal S_k$~\cite{GRclassSk,Bah:2017gph} with its minimal puncture closed by a baryon vev. The anomalies determine the degree per tube. For $k=2$ we have $l=\beta^2$ and $\deg(l^e)=e/2$, so $\zeta=-\tfrac12$ along the $\mathfrak{su}(2)_l$ Cartan in the convention of \eqref{eq:fluxrule}.

For $k=3$, the fundamental of $\mathfrak{su}(6)$ has weights $t\beta_i^2,\gamma_j^2/t$ in the tube variables. Comparing with Section~\ref{sec:T2k} gives $\mu=t$, $l_i=\beta_i^{-2}$ and $r_j=\gamma_j^{-2}$. Thus the one-tube degree operator $D_3$ multiplies a monomial by
\[
 \deg\!\left(\prod_i\beta_i^{a_i}\right)=\frac{2a_1-a_2-a_3}{6},
 \qquad
 \deg\!\left(\prod_i l_i^{a_i}\right)=-\frac{2a_1-a_2-a_3}{3}.
\]

For the two-tube period of $T(2,2)$, with $D=l\partial_l=-D_{2\zeta}$, the leading eigenvalue of the four-dimensional ring gives
\begin{equation}
\begin{aligned}
 \PL[\mathcal T_0^{[2]}]={}&p\Big[q\,D\chi_{21}+\frac{q^2D(\chi_{21}-\chi_7)}{1-q}\Big]\\
 &+p^2\Big[q\,D(\chi_{21}-\chi_7)+q^2D(\chi_{21}-3\chi_7-\chi_{35})+q^3D(\chi_{21}-\chi_7)\Big]+\dots
\end{aligned}
\end{equation}
This agrees, through order $p^2$ and in $\mathfrak{so}(7)$ characters, with \eqref{eq:fluxrule} applied to the $p$ and $p^2$ slices of $T(2,2)$. For the three-tube period of $T(2,3)$ the four-dimensional ring gives
\[
 \PL[\mathcal T_0^{[3]}]=3D_3\left[\frac{pq\,\chi_{35}}{1-q}
       +(pq)^{3/2}\chi_{20}+p^2q\,\chi_{35}\right]+O(p^{5/2}),
\]
in agreement with \eqref{eq:fluxrule} through order $p^2$, including the baryons at $p^{3/2}$. For minimal $(D_5,D_5)$ conformal matter we use a ring of six minimal tubes of \cite{Kim:2018lfo} (see also \cite{Kim:2018bpg,Razamat:2019ukg}). The anomalies fix $\zeta=(-2,-2,-2,0^7)$. The plethystic logarithm of the leading eigenvalue of this six-tube period agrees with \eqref{eq:fluxrule} through $p^2$ at generic values of all ten $\mathfrak{so}(20)$ fugacities. At $p^{5/2}$ the four-dimensional result predicts the terms of the six-dimensional numerator that $D_\zeta$ can see.

\subsection*{Genus and flux together}
For $g\ge2$ we glue $2g-2$ trinions of \cite{Kim:2017toz} (see also~\cite{Razamat:2020bix,Kim:2023qbx}), each with $F=\frac34$, and $N_t$ tubes, each with $F=-\frac12$, so $F=(3g-3-N_t)/2$. In the eigenbasis of the tube the trinion is diagonal, with eigenvalues $C_n$, and $\I_{g,F}=\sum_nC_n^{2g-2}\mathcal T_n^{N_t}$. A handle of Section~\ref{sec:genus}, the torus with two punctures, consists of two trinions and three tubes and carries no flux, so $\widehat H_n^{-1}=C_n^2 \mathcal T_n^3$. Eliminating $C_n$ gives
\begin{equation}
 \I_{g,F}=\sum_n(\widehat H_n^{-1})^{g-1}\mathcal T_n^{-2F}.
 \label{eq:joint-spectral}
\end{equation}
We identify the local contribution with the leading term, $\I^{\rm loc}_{g,F}=(\widehat H_0^{-1})^{g-1}\mathcal T_0^{-2F}$, which combines \eqref{eq:Ehandle} with $\mathcal T_0=\PE[\ell_{\rm flux}]$.

We tested \eqref{eq:fluxrule}  for a variety of surfaces with  $2\le g\le5$ and $-\tfrac52\le F\le6$. Through $p^3$ the coefficients of $p^kq^b$ with $\min(k,b)<g-1$ agree with the local prediction, including $p^2q^2$ at $g=4,5$ where both terms contribute. The remaining coefficients receive contributions from the terms $n>0$ of \eqref{eq:joint-spectral}.

For flux in a general direction, \eqref{eq:fluxrule} gives, closed in $q$,
\begin{align}
 \PL[\I^{\rm loc}_{g,\zeta}]\big|_{p}&=\frac{q}{1-q}\Big[(g-1)(\mathbf{248}+3+q)-D_\zeta\mathbf{248}\Big],\\
 \PL[\I^{\rm loc}_{g,\zeta}]\big|_{p^2}&=q\Big[(g-1)(\mathbf{248}+4)-D_\zeta\mathbf{248}\Big]\nonumber\\
 &\quad+q^2\Big[-(g-1)(3\cdot\mathbf{3875}+4\cdot\mathbf{248}+5)+D_\zeta\mathbf{3875}\Big]\nonumber\\
 &\quad+\frac{q^3}{1-q}\Big[-(g-1)(3\cdot\mathbf{3875}+7\cdot\mathbf{248}+10)+D_\zeta(\mathbf{3875}+\mathbf{248})\Big]\nonumber\\
 &\quad-\frac{3(g-1)\,q^4}{1-q}.
\end{align}
For $\zeta=n\omega$ with $\omega$ a primitive $\U(1)$ direction, the moment-map component of charge $c$ is a section of $K\otimes L^c$ and contributes $g-1-nc$ at order $pq$, the count of \cite{Kim:2017toz}. The terms from $p^2$ on are predictions. For flux along $\SU(8)\times\U(1)$, a torus was constructed in \cite{Kim:2017toz} by combining an $E_6\times\SU(2)\times\U(1)$ tube with an $E_7\times\U(1)$ tube, and higher genus can be reached by adjoining flux tubes \cite{Razamat:2019ukg}. Comparing with these theories at order $p^2$ requires undoing the mixing of the R-symmetry with the flux $\U(1)$, which we leave for the future. For the other Levi subgroups of $E_8$ the four-dimensional theories can be constructed by combining the domain walls of \cite{Kim:2017toz}. We have not computed their indices.

\section{Discussion}\label{sec:discussion}

In this paper we have proposed a concrete prescription for computing the superconformal indices of six-dimensional SCFTs. The idea is to count BPS strings on the tensor branch, which makes explicit the ideas of \cite{Iqbal:2012xm,Lockhart:2012vp}. The prescription can be thought of as a six-dimensional version of the relation, due to C\'ordova and Shao, between the four-dimensional Schur index and the counting of BPS particles on the Coulomb branch \cite{Cecotti:2010fi,Cordova:2015nma,Cordova:2016uwk} or as a computation of indices in lower dimensions using holomorphic blocks and/or Higgs branch localization~\cite{Pasquetti:2011fj,Beem:2012mb,Nieri:2015yia,Fujitsuka:2013fga,Benini:2013yva,Peelaers:2014ima}. 
We have checked the prescription in particular by studying flows within and across dimensions.

In general, the study of six-dimensional theories, and of their indices in particular, is intimately connected to many subjects in mathematical physics and physical mathematics. See {\it e.g.}~\cite{Bah:2022wot}.  
There are thus many avenues for generalizations and applications of our results. Let us mention some of them.

We have focused on the map from local operators in six dimensions to local operators in four dimensions. This map should be extended to include six-dimensional surface operators that wrap the compactification surface and give local operators in four dimensions~\cite{BeemNair,beembomans}.\footnote{This generalizes the statement that, when a four-dimensional theory is compactified on a circle, the local operators in three dimensions come both from local operators in four dimensions and from 't~Hooft lines wrapping the circle~\cite{Aharony:2013dha,Aharony:2013kma}.} This would allow one to test the prescription without taking the limits of large genus or large flux. In the four-dimensional index such contributions appear as the subleading terms of the handle expansion, as in \eqref{eq:vacua}.\footnote{For the $(2,0)$ theory and the E-string we found evidence that these terms can also be obtained from six-dimensional data, by applying the reduction \eqref{eq:RR} at shifted values of the fugacities; for the E-string these are the higher poles of the circle-reduced integrand, where the winding fugacity becomes $\sqrt{pq}\,q^n$. This deserves a separate study.} One could also try to extract from the index other observables that can be computed independently, for example the Higgs-branch Hilbert series, which is computable using magnetic quivers~\cite{Cremonesi:2013lqa,Hanany:2018vph,Cabrera:2019izd}. 
Conversely, one can use the six-dimensional index to test dynamical statements about quantum field theories in various dimensions, for example to infer new information about the protected states of theories obtained by compactification on various manifolds.

Similarly, the Higgs-branch flow arguments can be extended to six-dimensional indices in the presence of defects, generalizing the analysis of \cite{Gaiotto:2012xa,Bullimore:2014upa}. Combined with compactification, Higgs-branch flows can also be used to engineer compactifications with certain types of punctures \cite{Razamat:2019mdt,Kim:2023qbx}.

Although our results support the proposed dual description, it remains an open question why the $S$-transformation in $\SL(4,\mathbb Z)$ should relate the product of the three fixed-point contributions on $\mathbb S^5$ to a single tensor-branch partition function as in \eqref{eq:three-to-one}, with a winding expansion in terms of the elliptic genera of self-dual strings. It also remains to be understood how the same transformation determines the dual integration contour in \eqref{eq:dual-index-integral} from the original real contour of the localized $\mathbb S^5$ partition function~\cite{Kim:2012ava,Kim:2012qf,Kim:2013nva}.

We have mostly considered theories with a single tensor multiplet. The examples of Appendix~\ref{app:multi}, the $(2,0)$ theories of type $A_{N-1}$, the rank-two E-string and three M5-branes on $\mathbb C^2/\mathbb Z_2$, suggest that the prescription extends node by node, with the weight \eqref{eq:hvee-weight} for each tensor up to flavor factors, and with strings bound across adjacent nodes. It would be interesting to formulate this for general tensor branches, such as long conformal-matter quivers. Little string theories \cite{Aharony:1999ks,Bhardwaj:2015oru} are a natural next step. They have a tensor branch with BPS strings but no conformal point, and the analogue of our prescription would count the protected states of a non-local theory. Here the pairing of string charges has a null direction, for which one might keep an independent fugacity. Compactifications of little string theories are expected to be related to elliptic integrable systems, and elliptic difference operators of double-elliptic type \cite{Koroteev:2019gqi} acting on four-dimensional indices may require this more general setting.

Many of the theories we considered are relative theories~\cite{Witten:2009at,Freed:2012bs}. Whenever the pairing $\Omega$ of string charges is not unimodular, the theory has a defect group $\mathbb Z^r/\Omega\,\mathbb Z^r$~\cite{DelZotto:2015isa}. This group is $\mathbb Z_N$ for the $(2,0)$ theory of type $A_{N-1}$, $\mathbb Z_2$ for $T(2,k)$, and $\mathbb Z_n$ for a non-Higgsable cluster on a $-n$ tensor, while the E-string theories are absolute. The partition function of a relative theory on a six-manifold $M_6$ is a vector, and choosing a component requires a polarization of $H^3(M_6,\mathbb Z^r/\Omega\,\mathbb Z^r)$. For $M_6=\mathbb S^5\times\mathbb S^1$ this group vanishes, so the index is a single function, independent of the polarization. Correspondingly, our prescription sums only over the dynamical string charges $\boldsymbol k\in\mathbb Z^r$, and the surface defects with charges in the defect group do not enter. The polarization does matter after compactification on $C_g$, where it determines the global form of the four-dimensional theory~\cite{Witten:2009at,Tachikawa:2013hya}. The ordinary index on $\mathbb S^3\times\mathbb S^1$ is insensitive to changes of global form that affect only the spectrum of line operators~\cite{Razamat:2013opa}, as in the comparisons of Sections~\ref{sec:genus} and~\ref{sec:flux}. The dependence would appear in the index on lens spaces, for example on $\mathbb S^5/\mathbb Z_m\times\mathbb S^1$, for which $H^3$ is nonzero when $m$ and the order of the defect group are not coprime.\footnote{For defect group $\mathbb Z_n$ one finds $H^3(\mathbb S^5/\mathbb Z_m\times\mathbb S^1,\mathbb Z_n)\simeq\mathbb Z_{\gcd(m,n)}^2$.} Extending the prescription to such backgrounds would require sectors twisted by the defect group, and would be a sharp test of the global structure of the six-dimensional theory.

\ 

\

\paragraph{Acknowledgments.}
We are grateful to Seok Kim, Sung-Soo Kim, Kimyeong Lee, and Gabi Zafrir for insightful discussions and comments.
HK is supported by the National Research Foundation of Korea (NRF) grant funded by the Korean government (MSIT) (2023R1A2C1006542).
The research of SSR is supported in part by the Planning and Budgeting Committee, by the Israel Science Foundation under grant no.~2683/26, and by BSF-NSF grant no.~2023769.

\paragraph{AI statement.}
The authors used Claude Code (Anthropic) and Codex (OpenAI) to assist with calculations, simplification of expressions, figure preparation and proofreading. The authors take responsibility for the results and their interpretation.

\ 

\

\appendix
\section{The five-sphere as a Hopf fibration}\label{app:S5}
We collect the geometry behind the fixed-point blocks \eqref{eq:three-period-frames} and Figure~\ref{fig:blocks}. Take the unit sphere
\begin{equation}
 \mathbb S^5=\big\{(z_1,z_2,z_3)\in\mathbb C^3:\ |z_1|^2+|z_2|^2+|z_3|^2=1\big\},\qquad z_i=\rho_i\,e^{i\varphi_i},
\end{equation}
on which $J_i$ shifts the angle $\varphi_i$.

\paragraph{Toric picture.} The map $(z_1,z_2,z_3)\mapsto(\rho_1^2,\rho_2^2,\rho_3^2)$ sends $\mathbb S^5$ onto the triangle $\Delta=\{\rho_i^2\ge0,\ \sum_i\rho_i^2=1\}$. Over an interior point of $\Delta$ the fiber is the $\mathbb T^3$ of the three angles. On the edge $\rho_k=0$ the circle $\varphi_k$ shrinks, and the preimage of the edge is the three-sphere $z_k=0$. At the vertex $j$, where $\rho_j=1$, the two circles $\varphi_l,\varphi_r$ shrink and only $\varphi_j$ survives. A neighborhood of this circle is $\mathbb C^2\times \mathbb S^1$, with coordinates $(z_l,z_r)$ on $\mathbb C^2$ and $\varphi_j$ on $\mathbb S^1$.

\paragraph{Hopf fibration.} The diagonal $\U(1)$, $z_i\to e^{i\alpha}z_i$, acts freely, since no point of $\mathbb S^5$ has $z_1=z_2=z_3=0$. Its quotient is the space of complex lines in $\mathbb C^3$,
\begin{equation}
 \mathbb S^1\longrightarrow \mathbb S^5\xrightarrow{\ \pi\ }\mathbb{CP}^2,\qquad \pi(z_1,z_2,z_3)=[z_1:z_2:z_3].
\end{equation}
Every fiber is a great circle of length $2\pi$, and the round metric splits as
\begin{equation}
 ds^2_{\mathbb S^5}=ds^2_{\mathbb{CP}^2}+(d\psi+\mathcal A)^2,
\end{equation}
with $ds^2_{\mathbb{CP}^2}$ the Fubini--Study metric, $\psi$ a coordinate along the fiber, and $d\mathcal A$ proportional to the K\"ahler form of $\mathbb{CP}^2$. The torus $\mathbb T^3$ descends to $\mathbb T^2=\mathbb T^3/\U(1)_{\rm diag}$, which acts on $\mathbb{CP}^2$. The $\rho_i^2$ are invariant under the diagonal $\U(1)$, so $\Delta$ is also the moment polytope of $\mathbb T^2$ on $\mathbb{CP}^2$. Thus $\mathbb{CP}^2$ is a $\mathbb T^2$ fibration over $\Delta$, and $\mathbb S^5$ is a circle bundle over it whose fiber never degenerates. The vertices of $\Delta$ are the three fixed points $[1:0:0]$, $[0:1:0]$, $[0:0:1]$ of $\mathbb T^2$. Over the vertex $j$ the Hopf fiber is the circle $\varphi_j$, and near the fixed point $\mathbb{CP}^2$ is the $\mathbb C^2$ with coordinates $z_l/z_j$, $z_r/z_j$.

\paragraph{Local parameters.} The index weights states by $e^{-\beta\sum_i\omega_i(J_i+R)}$, so going around the index circle the sphere is rotated by $\xi=\sum_i\omega_i\partial_{\varphi_i}$. Near the vertex $j$, $\xi=\omega_j\partial_{\varphi_j}+\omega_l\partial_{\varphi_l}+\omega_r\partial_{\varphi_r}$. In units of the period of the surviving circle $\varphi_j$, the transverse planes $z_l$ and $z_r$ are rotated with parameters $\omega_l/\omega_j$ and $\omega_r/\omega_j$. The circle $\varphi_j$ and the index circle span a torus of modulus $\tau_j=\omega_j/\omega_4$, or equivalently $-1/\tau_j=-\omega_4/\omega_j$, which weights the instantons of the five-dimensional block. These are the parameters of \eqref{eq:three-period-frames}, and the local geometry is the $\mathbb C^2\times \mathbb T^2$ of Figure~\ref{fig:blocks}.

The ratios above use the transverse coordinates on the sphere. In the projective chart the weights of $z_l/z_j$ and $z_r/z_j$, in the same units, are $\omega_l/\omega_j-1$ and $\omega_r/\omega_j-1$. The two trivializations differ by one full rotation in each plane along the fiber. Their bosonic holonomies coincide. We use the spin lift inherited from the sphere, with the two simultaneous $2\pi$ rotations contributing a product of two minus signs on spinors, and keep the R-symmetry holonomy fixed by the index supercharge.

\paragraph{Reduction.} Reducing on the index circle gives a five-dimensional gauge theory on the squashed $\mathbb S^5$. Its localization locus sits over the three fixed points of $\mathbb{CP}^2$. Each contributes the perturbative and instanton partition function on $\mathbb C^2\times \mathbb S^1$, where $\mathbb S^1$ is the Hopf fiber over that point, and the instanton number is the momentum along the index circle \cite{Kim:2012qf,Kim:2012ava,Kim:2013nva}. At the third vertex the dual frame \eqref{eq:dual-period-frame} exchanges the two cycles of the local torus, the Hopf fiber $\varphi_3$ and the index circle. The self-dual strings of \eqref{eq:dual-index-integral} wrap this torus.

\section{Checks of the tensor contour prescription}\label{app:tensor-contour}

Although the string expansion is defined in the chamber where all string tensions are positive, our prescription is to integrate each term over the full real contour $\Gamma=\mathbb R^T$. For the $(2,0)$ theory of type $A_{N-1}$, this amounts to summing over all Weyl chambers. In the chiral-algebra limit, this sum reproduces the Cartan integral obtained by localization on $\mathbb S^5$~\cite{Kim:2012ava,Kim:2012qf}. At generic mass, we recover the winding moments in \eqref{eq:tensor-gaussian-evaluated} by integration by parts, provided there are no boundary contributions at zero string tension.

For quivers with a gauge algebra on every tensor curve, we show that large gauge invariance fixes the same tensor integral up to an overall normalization. Finally, we use spectral flow to derive the winding weight relating the worldsheet index to the elliptic genus in \eqref{eq:Ews-rule}.

Throughout this appendix we write $D=\beta\omega_1\omega_2/w$, $e=(\omega_1+\omega_2)/2$ and $\sigma=e+w/2$.

\addtocontents{toc}{\protect\setcounter{tocdepth}{1}}
\subsection{The \texorpdfstring{$A_{N-1}$}{A-type} theory}\label{app:an-contour}

\paragraph{The chiral-algebra limit.}
We now check the contour in \eqref{eq:tensor-gaussian-evaluated} by recovering the localized $\mathbb S^5$ integral of~\cite{Kim:2012ava,Kim:2012qf}. We specialize the mass to
\[
 m=\frac{\omega_1-\omega_2-w}{2},\qquad
 M=\frac{\omega_1-\omega_2}{2},\qquad
 X_{*,i}\equiv\sqrt{uvp}\,\mu=u .
\]
The specialization $A=\sqrt s\,\mu=u$ maps to $A=uv$ in Appendix~\ref{app:20} by sending $\mu\to\mu^{-1}$ and permuting the three planes.
At this mass the winding sum truncates, so we can sum the elliptic genera at fixed $\boldsymbol\phi$ before performing the tensor integral. For example, the genus of a single M-string between two M5-branes is~\cite{Haghighat:2013gba}
\[
 \mathcal E_1
 =\frac{\vartheta_1(M+e)\,\vartheta_1(M-e)}
        {\vartheta_1(\omega_1)\,\vartheta_1(\omega_2)}
 =-1 ,
\]
since $M+e=\omega_1$ and $M-e=-\omega_2$. 

For $A_1$ the higher winding genera vanish at this mass, leaving $1-e^{-\phi_1}$.
For $A_{N-1}$, the M-string sum at this mass contains one factor $1-e^{-(\phi_i+\cdots+\phi_{j-1})}$ for each pair of M5-branes $i<j$, as observed in~\cite[Eq.~(4.26)]{Duan:2020cta}. See also~\cite[Eq.~(4.76)]{Bastian:2017jje} for the unrefined case. For instance, for $A_2$ the three factors are $(1-e^{-\phi_1})(1-e^{-\phi_2})(1-e^{-\phi_1-\phi_2})$. Writing $\phi_i=\alpha_i(h)$ for the simple roots of $\SU(N)$ and $h$ in the real Cartan subalgebra, we see that each interval sum is precisely the evaluation of a positive root on $h$.

The full M-string contribution at fixed $h$ is therefore
\begin{equation}
 \sum_{\boldsymbol k\geq0}e^{-\boldsymbol k\cdot\boldsymbol\phi}
 C_{\boldsymbol k}^{D}\mathcal I^{\mathrm{ws}}_{\boldsymbol k}
 =\prod_{\alpha>0}(1-e^{-\alpha(h)})
 =e^{-(\rho,h)}\Delta(h),
 \label{eq:chiral-string-denominator}
\end{equation}
with $C_{\boldsymbol k}^{D}\mathcal I^{\mathrm{ws}}_{\boldsymbol k}=\mathcal E_{\boldsymbol k}$, where $\rho$ is the Weyl vector and $\Delta(h)=\prod_{\alpha>0}2\sinh(\alpha(h)/2)$. At this mass, the Casimir factor $\exp\big[-\frac{\beta}{w}I_4^{\rm ws}(\boldsymbol k)\big|_{\rm genus}\big]$ of the elliptic genus, which relates $C_{\boldsymbol k}^{D}\mathcal I^{\mathrm{ws}}_{\boldsymbol k}$ to $\mathcal E_{\boldsymbol k}$, is `1' in every winding sector contributing to the sum. Indeed, by the Weyl denominator formula the charges that appear are $\gamma=\sum_ik_i\alpha_i=\rho-w_W\rho$ with $w_W\in W$, and since $w_W$ preserves norms, $(\gamma,\gamma)/2=(\rho,\gamma)=\sum_ik_i$. Since $M^2-e^2=-\omega_1\omega_2$ at this mass, the two terms in $I_4^{\rm ws}(\boldsymbol k)\big|_{\rm genus} =\sum_i k_i(M^2-e^2)+\frac12(\gamma,\gamma)\,\omega_1\omega_2$ cancel.

To see the role of the full real contour for the tensor integral, consider first the $A_1$ theory with a single tensor scalar $\phi=\phi_1$. Let us denote by $F(\phi)$ the integrand of the tensor integral, obtained by multiplying the classical Gaussian, the Green--Schwarz factor and the M-string sum in \eqref{eq:chiral-string-denominator}. Using $\sigma^2-m^2=\omega_1(\omega_2+w)$, we find
\[
 F(\phi)=e^{-\phi^2/(4D)}\,e^{(1+w/\omega_2)\phi/2}(1-e^{-\phi})
 =e^{-\phi^2/(4D)+w\phi/(2\omega_2)}\,2\sinh\frac{\phi}{2}.
\]
The M-string sum gives the first $\sinh$ factor. The second arises from combining the two Weyl chambers of the tensor branch. Since $\phi$ measures the signed separation of the two M5-branes, exchanging them acts as the $A_1$ Weyl reflection $\phi\to-\phi$ and reverses the M-string charge. Our real-line contour covers both chambers. Mapping the negative half of the contour to $\phi>0$ by this reflection, we obtain
\begin{align*}
 \int_{-\infty}^{\infty}d\phi\,F(\phi)
 &=\int_0^\infty d\phi\,\bigl[F(\phi)+F(-\phi)\bigr]\\
 &=\int_0^\infty d\phi\,e^{-\phi^2/(4D)}
 \,4\sinh\frac{\phi}{2}\sinh\frac{w\phi}{2\omega_2}.
\end{align*}
The first $\sinh$ changes sign under reflection. The two exponentials left by the Green--Schwarz coupling therefore enter with opposite signs, giving the second $\sinh$. Remarkably, the resulting Weyl-invariant integrand is precisely the Cartan integrand obtained by localization on $\mathbb S^5$ in the chiral-algebra limit~\cite{Kim:2012ava,Kim:2012qf,Bobev:2015kza}.

For $A_{N-1}$, the Weyl group of $\SU(N)$ permutes the $N$ M5-branes. The Green--Schwarz factor is now $e^{(1+w/\omega_2)(\rho,h)}$, so the corresponding tensor integrand $F(h)$ takes the form
\begin{equation}
 F(h)=e^{-(h,h)/(2D)+(w/\omega_2)(\rho,h)}\Delta(h).
\end{equation}
We order the eigenvalues so that $\phi_i>0$ and sum over all their original orderings. Since $\Delta(h)$ changes sign under each exchange, the Weyl denominator formula gives
\begin{equation}
 \sum_{g\in W}F(gh)
 =e^{-(h,h)/(2D)}\Delta(h)\Delta\big((w/\omega_2)h\big),
 \label{eq:chiral-weyl-sum}
\end{equation}
where $W$ is the Weyl group of $\SU(N)$. With $h=2\pi a/w$, we recover the Cartan integrand of Eq.~(3.16) of~\cite{Bobev:2015kza} after permuting the rotation planes and reflecting the mass. Integrating over ordered eigenvalues accounts for the factor $1/N!$ in the full Cartan integral.

To evaluate the integral, it is convenient to return to the finite winding sum in \eqref{eq:chiral-string-denominator}.
Since $X_{*,i}=u$ and $C_{\boldsymbol k}^D\mathcal I_{\boldsymbol k}^{\rm ws} =\mathcal E_{\boldsymbol k}$ for every charge contributing to this sum, we have $C_{\boldsymbol k}^D=u^{-\sum_i k_i}$.
It then follows from \eqref{eq:tensor-moment} that
\[
 \frac{\mathcal G_{\boldsymbol k}}{\mathcal G_0}
 =u^{\sum_i k_i}=u^{(\rho,\gamma)}.
\] 
Applying this substitution to the Weyl denominator gives
\begin{equation}
 \frac{1}{\mathcal G_0}\int_\Gamma d\nu_T
 \prod_{\alpha>0}(1-e^{-\alpha(h)})
 =\prod_{\alpha>0}(1-u^{(\rho,\alpha)})
 =\prod_{j=1}^{N-1}(1-u^j)^{N-j},
\end{equation}
where the last equality follows since $\SU(N)$ has $N-j$ positive roots that are sums of $j$ consecutive simple roots. Including the perturbative contribution of the $N-1$ free tensor multiplets, we recover the vacuum character of the $\mathcal W_N$ algebra~\cite{Beem:2014kka,Bullimore:2014upa},
\begin{equation}
 \I_{A_{N-1}}\big|_{X_{*,i}=u}
 =\PE\!\left[\frac{(N-1)u}{1-u}\right]
 \prod_{j=1}^{N-1}(1-u^j)^{N-j}
 =\PE\!\left[\frac{\sum_{j=2}^N u^j}{1-u}\right].
\end{equation}

\paragraph{Generic masses for \texorpdfstring{$A_{N-1}$}{A-type}.}
We can extend the above result to the $A_{N-1}$ theory at generic mass by a simple integration by parts. Set $\boldsymbol b=-\beta\boldsymbol I^S/w$ and vary the source at fixed string charge $\boldsymbol k$ by introducing a parameter $0\leq\xi\leq1$,
\[
 \mathcal G(\xi)=\int_\Gamma d\boldsymbol\phi\,F_\xi(\boldsymbol\phi),
 \qquad
 F_\xi(\boldsymbol\phi)=
 \exp\!\left[-\frac{\boldsymbol\phi\cdot\boldsymbol\phi}{2D}
 +\frac{\boldsymbol\phi\cdot\boldsymbol b}{D}
 -\xi\,\boldsymbol k\cdot\boldsymbol\phi\right].
\]
Thus $\mathcal G(0)=\mathcal G_0$ and $\mathcal G(1)=\mathcal G_{\boldsymbol k}$. Taking the derivative of $\mathcal G(\xi)$ with respect to $\xi$ brings down a factor of $-\boldsymbol k\cdot\boldsymbol\phi$ in the integrand. Assuming that there are no boundary contributions at infinity or at zero string tension, integration by parts gives
\begin{align*}
 0&=\int_\Gamma d\boldsymbol\phi\,
 D\sum_{i,j}k_i\Omega_{ij}
 \frac{\partial F_\xi}{\partial\phi_j}=\int_\Gamma d\boldsymbol\phi\,
 \left(-\boldsymbol k\cdot\boldsymbol\phi
 +\boldsymbol k\cdot\boldsymbol b
 -\xi D\,\boldsymbol k\cdot\boldsymbol k\right)F_\xi .
\end{align*}
We then find
\[
 \frac{d\mathcal G}{d\xi}
 =\left(-\boldsymbol k\cdot\boldsymbol b
 +\xi D\,\boldsymbol k\cdot\boldsymbol k\right)\mathcal G,
 \qquad
 \frac{\mathcal G_{\boldsymbol k}}{\mathcal G_0}
 =\exp\!\left[-\boldsymbol k\cdot\boldsymbol b
 +\frac D2\,\boldsymbol k\cdot\boldsymbol k\right],
\]
in agreement with \eqref{eq:tensor-gaussian-evaluated}. Thus, once we require that there be no boundary contributions at zero string tension, the tensor integral at each winding is uniquely determined up to the vacuum normalization.
The integration-by-parts argument applies to any positive-definite tensor pairing, provided there are no boundary contributions. For the $A_{N-1}$ theory, the sum over all Weyl chambers makes the walls at zero string tension internal to the integration domain, so that the boundary terms from adjacent chambers cancel.

For comparison, in the $A_1$ theory let $\mathcal G_+(\xi)$ denote the same integral restricted to $\phi>0$. Since $\Omega_{11}=2$ and $F_\xi(0)=1$, the integral of the total derivative is now $-2Dn$ for $n$ strings. Thus
\[
 \frac{d\mathcal G_+}{d\xi}=(-nb+2\xi Dn^2)\mathcal G_+-2Dn .
\]
The two half-lines give opposite boundary terms at $\phi=0$. It is their cancellation on the full contour that allows us to recover the winding ratio by integration by parts.

\subsection{The tensor integral from large gauge invariance}\label{app:gauge-contour}

For tensor-branch quivers with a gauge algebra on each tensor multiplet, we can use large gauge invariance to determine the tensor integral up to an overall normalization. The key observation is that varying the gauge holonomy at a node shifts the Green--Schwarz source in the same direction as inserting a string with the corresponding tensor charge.

At the $j$-th node, choose a Cartan generator $H_j$ of the gauge algebra $G_j$ with $e^{2\pi iH_j}=1$ and denote the corresponding holonomy angle by $\theta_j$. Since $\theta_j$ is a holonomy around the 6d circle, the integrand must be $2\pi$-periodic in each of them. A large gauge transformation preserves the string charges, so this holds separately at each winding.

We take a common contour $\Gamma$ for all windings and holonomies, with no additional contributions at zero string tension. Writing $\boldsymbol b=-\beta\boldsymbol I^S/w$, we have
\[
 \mathcal G_{\boldsymbol k}(\boldsymbol b)
 =\int_\Gamma d\boldsymbol\phi\,
 e^{-\frac{1}{2D}\boldsymbol\phi\cdot\boldsymbol\phi
    +\frac{1}{D}\boldsymbol\phi\cdot\boldsymbol b
    -\boldsymbol k\cdot\boldsymbol\phi}
 =\mathcal G_0(\boldsymbol b-D\Omega\boldsymbol k).
\]
Completing the square in the vacuum sector gives
\[
 \mathcal G_0(\boldsymbol b)
 =e^{\boldsymbol b\cdot\boldsymbol b/(2D)}R(\boldsymbol b),\qquad
 R(\boldsymbol b)=\int_\Gamma d\boldsymbol\phi\,
 e^{-\frac{(\boldsymbol\phi-\boldsymbol b)\cdot
                 (\boldsymbol\phi-\boldsymbol b)}{2D}} .
\]
On the full real contour we can shift the integration variables by a real $\boldsymbol b$, so $R$ is constant. We now leave $\Gamma$ unspecified and ask whether large gauge invariance requires $R$ to be constant. In the following discussion, we assume that $R$ is continuous in the source.

As explained in Section~\ref{sec:prescription}, the exponential in $\mathcal G_0$ is the Green--Schwarz factor that cancels the gauge dependence of the regularized one-loop Casimir factor. At nonzero winding, shifting $\boldsymbol b$ in this exponential gives
\[
 e^{-\boldsymbol k\cdot\boldsymbol b+D\boldsymbol k\cdot\boldsymbol k/2}
 = (C_{\boldsymbol k}^{D})^{-1}
\]
by \eqref{eq:2d-Casimir}. Thus anomaly inflow cancels the worldsheet Casimir factor at each winding. After stripping off the common six-dimensional Casimir factor, the holonomy integrand is proportional to
\[
 \PE[f_{\rm pert}(a,x)]\,\mathcal I^{\mathrm{ws}}_{\boldsymbol k}(a,x;u,v,p)\,
 R\bigl(\boldsymbol b(\boldsymbol\theta)-D\Omega\boldsymbol k\bigr),
\]
where $\mathcal I^{\mathrm{ws}}_{\boldsymbol k}$ is the worldsheet index obtained by stripping off the 2d supersymmetric Casimir factor from the worldsheet partition function. It is related to the elliptic genus by \eqref{eq:shifted-winding-weight}.

Since both the perturbative and worldsheet indices are traces over gauge representations, they are $2\pi$-periodic in each holonomy angle $\theta_j$. Large gauge invariance therefore requires the remaining factor $R$ to satisfy
\[
 R\bigl(\boldsymbol b(\ldots,\theta_j+2\pi,\ldots)-D\Omega\boldsymbol k\bigr)
 =R\bigl(\boldsymbol b(\boldsymbol\theta)-D\Omega\boldsymbol k\bigr).
\]
It suffices to consider the vacuum and one-string sectors, for which both indices are nonzero at generic fugacities.

Let us fix all holonomies except $\theta_j$ and take $D>0$. The $j$-th gauge node contributes $\tfrac14\Omega_{ij}\Tr F_j^2$ to the Green--Schwarz four-form $I_i$~\cite{Kim:2016foj,Shimizu:2016lbw}. Keeping the Cartan components orthogonal to $H_j$ fixed, we can thus write
\[
 \boldsymbol b(\theta_j)=\boldsymbol b_0-c_j\theta_j^2\,\Omega\boldsymbol e_j,
 \qquad c_j>0,
\]
where $\boldsymbol b_0$ is independent of $\theta_j$ and $\boldsymbol e_j$ is the unit string charge on $C_j$. We can thus reproduce the shift of the Green--Schwarz source due to a single string on $C_j$ by varying the gauge holonomy,
\[
 \boldsymbol b(\theta_j)-D\Omega\boldsymbol e_j
 =\boldsymbol b\!\left(\sqrt{\theta_j^2+D/c_j}\right).
\]

Let $f$ and $g$ denote the factor $R$ in the vacuum and one-string sectors, respectively. We then have
\[
 f(\theta_j)=R(\boldsymbol b(\theta_j)),\qquad
 g(\theta_j)=f\!\left(\sqrt{\theta_j^2+D/c_j}\right).
\]
Both functions are $2\pi$-periodic. For $\theta_{j,L}=\theta_j+2\pi L$ with $L$ a positive integer, we have
\[
 \delta_L=\sqrt{\theta_{j,L}^2+D/c_j}-\theta_{j,L}
 \ \longrightarrow\ 0\qquad (L\to\infty).
\]
It follows that
\[
 g(\theta_j)=g(\theta_{j,L})=f(\theta_{j,L}+\delta_L)
 =f(\theta_j+\delta_L)\ \longrightarrow\ f(\theta_j).
\]
Thus $g=f$. Iterating this equality gives
\[
 f(\theta_j)=f\!\left(\sqrt{\theta_j^2+nD/c_j}\right),
 \qquad n=0,1,\ldots .
\]
The angles on the right grow without bound while their spacing tends to zero. They are therefore dense modulo $2\pi$, so continuity and periodicity imply that $f$ is constant.

Repeating the argument at every node fixes $R$ along every column of $\Omega$. Since these columns span the tensor charge space, $R$ is constant on the region of sources swept out by the holonomies. If the vacuum integral is analytic in the sources, this result extends throughout the connected domain of analyticity. We thus find
\[
 \mathcal G_0(\boldsymbol b)
 =\mathcal N_{\rm G}\exp\!\left[\frac{\boldsymbol b\cdot\boldsymbol b}{2D}\right],
\]
where $\mathcal N_{\rm G}$ is independent of the source. Shifting the source for arbitrary $\boldsymbol k$ gives
\begin{equation}
 \frac{\mathcal G_{\boldsymbol k}(\boldsymbol b)}
      {\mathcal G_0(\boldsymbol b)}
 =\exp\!\left[-\boldsymbol k\cdot\boldsymbol b
       +\frac D2\boldsymbol k\cdot\boldsymbol k\right],
 \label{eq:t22-periodic-moment}
\end{equation}
where the quadratic term includes the mixed terms between strings on different curves.

Large gauge invariance and continuity thus determine the tensor integral, including the vacuum contribution, up to an overall normalization, in precise agreement with our contour prescription $\Gamma=\mathbb R^T$ in \eqref{eq:tensor-gaussian-evaluated}. It remains to derive the contour itself from localization.

If only some tensors carry a gauge algebra, the argument constrains $R$ only along the corresponding columns of $\Omega$. For the $A_{N-1}$ theory, where none of the tensors carry a gauge algebra, we gave a separate argument in Appendix~\ref{app:an-contour}.

\subsection{Spectral flow and the worldsheet Casimir energy}\label{app:ws-flow}

In this subsection, we derive the winding weight in \eqref{eq:Ews-rule} from spectral flow in the worldsheet CFT.
As shown in \eqref{eq:tensor-moment}, the tensor integral cancels the worldsheet Casimir factor $C_{\boldsymbol k}^D$, leaving the worldsheet index $\mathcal I^{\mathrm{ws}}_{\boldsymbol k}$.
We thus need to relate this index to the elliptic genus. Writing the left-moving boundary condition first, we have
\[
 \underbrace{\mathrm{NS}\text{-}\mathrm{NS}}_{\mathcal I^{\mathrm{ws}}_{\boldsymbol k}}
 \xrightarrow{\text{right-moving spectral flow}}
 \underbrace{\mathrm{NS}\text{-}\mathrm{R}}_{\mathcal E_{\rm NS\text{-}R}}
 \xrightarrow{\text{flavor spectral flow}}
 \underbrace{\mathrm{R}\text{-}\mathrm{R}}_{\mathcal E_{\rm R\text{-}R}} .
\]
The second step applies when a flavor twist is available. We assume that spectral flow relates the regulated traces, including any sum over discrete holonomies.

We identify the six-dimensional $\SU(2)_R$ with the right-moving superconformal R-symmetry of level $\kappa=\sum_i k_i h_i^\vee=c_R/6$. Let $r=2R$, $J_v=J_1+J_2+r$. The index counts states with $\bar L_0=r/2$ weighted by $(-1)^F p^{L_0}(uv)^{J_v/2}$, suppressing the other fugacities. Right-moving spectral flow by $-1/2$ maps these states to Ramond ground states~\cite[Eq.~(5.2)]{Bobev:2015kza},
\[
 \bar L_0'=\bar L_0-\tfrac12 r+\tfrac14\kappa=\frac{c_R}{24},
 \qquad J_v'=J_v-\kappa .
\]
Since $L_0$ is unchanged and the NS-R elliptic genus counts states with $p^{L_0-c_L/24}$, we obtain
\[
 \mathcal I^{\mathrm{ws}}_{\boldsymbol k}
 =(uv)^{\kappa/2} p^{c_L/24}\mathcal E_{\rm NS\text{-}R}.
\]
The two factors agree with the terms in $wE_{\mathrm{ws}}$ due to the R-symmetry shift and the worldsheet gravitational anomaly,
\[
 -\kappa\big[(e+w/2)^2-e^2\big]-\frac{c_L-c_R}{24}w^2
 =-\kappa ew-\frac{c_L}{24}w^2 .
\]
For an elementary string, flavor spectral flow at level $k_F$ then gives
\[
 \mathcal I^{\mathrm{ws}}_{\boldsymbol e_i}
 =(uv)^{h_i^\vee/2}p^{c_L/24+k_F/8}x^{k_F/2}
 \mathcal E_{\rm R\text{-}R}(\sqrt p\,x),
\]
in agreement with \eqref{eq:flavor-winding-weight} when the NS vacuum contributes.

\paragraph{One-string checks.}
For an M-string the shift $M=m+w/2$ gives half-integer modes for the two Fermi multiplets. With $f(z)=z^2/2-w^2/24$, the regularization of~\cite[Eqs.~(5.21)--(5.23)]{Bobev:2015kza} gives
\[
 wE_{\mathrm{ws}}=f(m+e)+f(m-e)-\sum_{j=1}^2 f(w/2+\omega_j)
 =m^2-(e+w/2)^2+\omega_1\omega_2 .
\]
Using $\theta(y^{-1};p)=-y^{-1}\theta(y;p)$ in the genus, we recover $\mathcal I^{\mathrm{ws},\mathrm M}_1=\sqrt s\,\mu\,\mathcal E_1^{\mathrm M}(\sqrt p\,\mu)$.

For minimal $\SU(3)$, let $N_i$ and $D_i$ denote the lists of additive arguments of the theta functions in the numerator and denominator of the $i$-th residue in \eqref{eq:su3-Z1}, respectively. Writing each multiplicative argument as $y=e^{-\beta a}$, we find at each pole
\[
 \sum_{a\in N_i} f(w/2+a)-\sum_{a\in D_i} f(w/2+a)
 =I_1^S+\tfrac32\omega_1\omega_2,\qquad
 \frac12\left(\sum_{a\in D_i}a-\sum_{a\in N_i}a\right)=3e .
\]
The first identity gives the worldsheet Casimir energy whose contribution cancels against the tensor integral. Using the same theta function identity as for the M-string, we see from the second identity that the remaining fugacity factor is $e^{-3\beta e}=(uv)^{3/2}$. With the normalization in \eqref{eq:su3-Z1}, we thus recover $\mathcal I^{\mathrm{ws}}_1=(uv)^{3/2}\sqrt p\,\mathcal E_1$, as in Table~\ref{tab:dictionary}.

\section{A detailed computation: minimal \texorpdfstring{$\SU(3)$}{SU(3)}}\label{app:su3}

In this appendix, we illustrate our prescription \eqref{eq:master} in detail for the minimal $\SU(3)$ theory on a $-3$ curve. In particular, we show how contributions from different string sectors combine to reproduce the vacuum at order $p^0$ and restore the permutation symmetry among $u,v,p$ at higher orders. With $f_H=0$ and one tensor,
\begin{equation}
 \I_{\SU(3)}=\oint d\mu(a)\,\PE\big[f_T+f_V\,\chi_{[1,1]}(a)\big]\sum_{k\ge0}X_*^k\,\mathcal E_k ,\qquad
 d\mu(a)=\frac16\prod_{i\ne j}\Big(1-\frac{a_i}{a_j}\Big)\frac{da_1}{2\pi i a_1}\frac{da_2}{2\pi i a_2},
 \label{eq:su3-int}
\end{equation}
with $a_1a_2a_3=1$, $\mathcal E_0=1$ and the winding weight $X_*=p^{1/2}(uv)^{3/2}$ from \eqref{eq:hvee-weight}. We write $\chi_{[m,n]}(a)$ for the $\SU(3)$ gauge characters with Dynkin labels $[m,n]$, so that $\chi_{[1,1]}$ is the adjoint. We denote by $\I^{(k)}$ the contribution of the $k$-string term to $\I$, and by $O(q^d)$ terms of total degree $d$ or higher in $u,v,p$. We expand in $p$ at fixed $u,v$ and project onto gauge singlets order by order. All numbers below are exact.

\paragraph{Zero strings at $p^0$.}
At $p=0$ we have $f_V=1-\frac{1}{(1-u)(1-v)}$ and $f_T=-\frac{uv}{(1-u)(1-v)}$. Taking the plethystic exponential and including the
Haar measure, we obtain
\begin{equation}
 \frac{d\mu}{d\mu_0}\,\PE\big[f_T+f_V\chi_{[1,1]}\big]_{p^0}=
 \prod_{i,j\ge0}\prod_{\alpha}\big(1-a^\alpha u^iv^j\big)
 \prod_{(i,j)\ne(0,0)}\big(1-u^iv^j\big)^2\prod_{i,j\ge1}\big(1-u^iv^j\big),
\end{equation}
where $d\mu_0=\frac16\frac{da_1da_2}{(2\pi i)^2a_1a_2}$ and $\alpha$ runs over the six roots. The $(i,j)=(0,0)$ factor is the Haar measure. To perform the gauge integral, we extract the constant term of this product in $a_1$ and $a_2$ and divide by the order of the Weyl group, $|W|=6$. We find
\begin{equation}
 \begin{aligned}\I^{(0)}\big|_{p^0}&=1-(uv)^3\,\frac{1-uv}{(1-u)(1-v)}-(uv)^4+O(q^{13})\\
 &=1-(uv)^3\big[1+(u+v)+(u^2+uv+v^2)\big]+O(q^{9}).\end{aligned}
 \label{eq:su3-p0-vac}
\end{equation}

\paragraph{The one-string genus.}
For $k=1$ the colored Young diagrams of \cite{Kim:2016foj} are single boxes of color $i=1,2,3$, one for each pole. With $\theta_{\rm C}(y)=y^{-1/2}\theta(y;p)$, so that $\theta_1(\tau|z)/\eta(\tau)=i\,p^{1/12}\theta_{\rm C}(e^{2\pi iz})$, the normalized one-string term is
\begin{equation}
 \mathcal I_1^{\rm ws}=X_*\mathcal E_1=(uv)^{3/2}\sum_{i=1}^3
 \frac{\theta_{\rm C}\big(u^2v^2a_i^{-2}\big)\,\theta_{\rm C}(a_i)}
 {\theta_{\rm C}(u)\,\theta_{\rm C}(v)\prod_{j\ne i}\theta_{\rm C}(a_i/a_j)\,\theta_{\rm C}(uv\,a_j/a_i)\,\theta_{\rm C}(uv\,a_j)} .
 \label{eq:su3-Z1}
\end{equation}
Here the sum is $p^{1/2}=p^{h^\vee/6}$ times the genus $\mathcal E_1$ of \cite{Kim:2016foj}, with the sign of their explicit residue formula, so the factor $p^{1/2}$ of $X_*$ is absorbed into it. At $p^0$ each $\theta_{\rm C}(y)$ becomes $y^{-1/2}(1-y)$, and the sum over poles gives
\begin{align}
 X_*\mathcal E_1\big|_{p^0}&=\frac{(uv)^3}{(1-u)(1-v)}\sum_{i=1}^3
 \frac{(1-a_i)\big(1-u^2v^2a_i^{-2}\big)}{\prod_{j\ne i}(1-a_i/a_j)(1-uv\,a_j/a_i)(1-uv\,a_j)}\nonumber\\
 &=\frac{(uv)^3}{(1-u)(1-v)}\sum_{n\ge0}\chi_{[n,n]}(a)\,(uv)^n .
 \label{eq:su3-Z1-p0}
\end{align}
To prove the second equality, set $t=uv$ and let $F(t)$ be the sum over $i$ without the prefactor. For distinct $i,j,k$ its only possible poles are at $t=1/a_j$ and $t=a_i/a_j$. At $t=1/a_j$ the terms $i$ and $k$ have poles whose residues cancel. At $t=a_i/a_j$ only the term $i$ contributes, and
\[
 (1-ta_j/a_i)\,F(t)\big|_{t=a_i/a_j}=\frac{1}{(1-a_i/a_j)(1-a_i/a_k)(1-a_k/a_j)} .
\]
Since $F$ vanishes as $t\to\infty$, it is the sum of these six simple fractions, and
\[
 [t^n]\,F(t)=\sum_{i\ne j}\frac{(a_j/a_i)^n}{(1-a_i/a_j)(1-a_i/a_k)(1-a_k/a_j)}=\chi_{[n,n]}(a),
\]
where $k$ is the remaining color. The last equality is the Weyl character formula, with highest monomial $(a_j/a_i)^n$ in the corresponding chamber. The sum is the Hilbert series of the reduced moduli space of one $\SU(3)$ instanton \cite{Keller:2012da}. This is the statement of Section~\ref{sec:NHC} that at $p^0$ the genus reduces to the instanton partition function of five-dimensional pure $G$.

\paragraph{Projection at $p^0$.}
Let $m_n(u,v)$ denote the multiplicity of the $\SU(3)$
representation $[n,n]$ in the perturbative index at
order $p^0$. By the orthogonality of characters, we have
\[
 m_n(u,v)=\oint d\mu(a)\,
 \PE\!\left[(f_T+f_V\chi_{[1,1]}(a))\big|_{p^0}\right]
 \chi_{[n,n]}(a).
\]
Then $m_0=\I^{(0)}|_{p^0}$ and
\begin{equation}
 \I^{(1)}\big|_{p^0}=\frac{(uv)^3}{(1-u)(1-v)}\sum_{n\ge0}(uv)^n\,m_n(u,v),
\end{equation}
with
\begin{gather}
 m_0=1-(uv)^3+O(q^{7}),\qquad m_1=-(u+v)+uv-u^2v^2+O(q^{5}),\nonumber\\
 m_2=uv+O(q^{3}),\qquad m_3=O(q).
\end{gather}
The adjoint part of the vector letter at $p=0$ is $-\chi_{[1,1]}(u+v+uv+\dots)$, which gives the term $-(u+v)$ of $m_1$. At order $uv$ the letter contributes $-1$, and the product of its $-u$ and $-v$ terms contributes $+2$, since $\mathbf 8\otimes\mathbf 8$ contains the adjoint twice. Through degree $12$,
\begin{equation}
 \I^{(1)}\big|_{p^0}=(uv)^3\,\frac{1-uv}{(1-u)(1-v)}+(uv)^4-(uv)^6+O(q^{13}).
\end{equation}
The ground state $\chi_{[0,0]}=1$ of \eqref{eq:su3-Z1-p0}, multiplied by the $1$ in $m_0$, gives $+(uv)^3$ and cancels the first term of the deficit \eqref{eq:su3-p0-vac}. Its $u,v$ descendants cancel the deficit through degree $8$. The adjoint level $m_1$ first matters at degree $9$. The sum is
\begin{equation}
 \I^{(0)}\big|_{p^0}+\I^{(1)}\big|_{p^0}=1-(uv)^6+O(q^{13}).
\end{equation}
The two-string term enters $p^0$ at degree $12$, since $X_*^2\mathcal E_2|_{p^0}=(uv)^6\,{\rm HS}_2/((1-u)(1-v))$, where $\mathrm{HS}_2$ is the Hilbert series of the centered moduli space of two $\SU(3)$ instantons~\cite{Hanany:2012dm}. We find $\I^{(2)}|_{p^0}=(uv)^6+O(q^{13})$, the ground state of ${\rm HS}_2$ against the $1$ in $m_0$. Hence $\I|_{p^0}=1+O(q^{13})$, and no other strings contribute in this range.

\paragraph{Positive powers of $p$.}
The zero-string integrand is a power series in $u,v,p$ and is invariant under their permutations. So is its constant term. With $e_2=uv+up+vp$,
\begin{equation}
 \I^{(0)}=1-s+s\,e_2+s^2-\big(u^3v^3+u^3p^3+v^3p^3\big)+O(q^{7}).
\end{equation}
The string terms are not separately invariant. At $p^j$ the integrand $X_*^k\mathcal E_k$ starts at a total degree that decreases with $j$. Through degree $12$ and $p^3$, the strings with $k\le4$ contribute. The $k$-string contributions $\I^{(k)}$ to selected coefficients are
\begin{equation}
\begin{array}{c|rrrr|r}
 \text{monomial} & \I^{(0)} & \I^{(1)} & \I^{(2)} & \I^{(3)} & \I\\ \hline
 uvp & -1 & 1 & 0 & 0 & 0\\ \hline
 u^2vp & 0 & 1 & 0 & 0 & 1\\
 uvp^2 & 0 & 2 & -1 & 0 & 1\\ \hline
 u^2v^2p & 1 & 1 & 0 & 0 & 2\\
 u^2vp^2 & 1 & 2 & -1 & 0 & 2\\ \hline
 u^3vp & 0 & 1 & 0 & 0 & 1\\
 uvp^3 & 0 & 4 & -5 & 2 & 1\\ \hline
 u^3v^3 & -1 & 1 & 0 & 0 & 0\\
 u^3p^3 & -1 & 3 & -3 & 1 & 0
\end{array}
\label{eq:su3-table}
\end{equation}
The first row is the $p^1$ analogue of the cancellation at $p^0$: the one-string term removes $-s$. The pair $u^2vp\leftrightarrow uvp^2$ is the lowest pair of monomials related by a permutation, both with positive powers of $p$, in which both entries receive string contributions. These are two of the three monomials of the stress-tensor multiplet $q^4\chi_{1,0}=s(u+v+p)$. The zero-string sector does not contribute to them. At $p$ the coefficient $1$ comes from one string. At $p^2$ it comes from one string and two strings, $2-1=1$. In the pair $u^2v^2p\leftrightarrow u^2vp^2$ the zero-string sector contributes on both sides, together with one string at $p$ and with one and two strings at $p^2$, and the totals again agree. The pair $u^3vp\leftrightarrow uvp^3$ involves three strings. The last two rows relate the vacuum cancellation at $p^0$ to a cancellation among four winding sectors at $p^3$. Through degree $12$ and $p^3$ there are many (about $200$) pairs of permutation-related coefficients in different $p$-slices and all of them agree, and in many of them both entries receive string contributions. Since $\I^{(0)}$ is invariant, the test is equivalent to the invariance of $\sum_{k\ge1}\I^{(k)}$. The individual $\I^{(k)}$ are not invariant, as the table shows.

\addtocontents{toc}{\protect\setcounter{tocdepth}{2}}
\section{Theories with several tensors}\label{app:multi}
The examples in the main text have one tensor multiplet. Here we collect three theories with two or more tensors, in the order of Sections~\ref{sec:rank1} and~\ref{sec:CM}: the rank-two E-string, the $(2,0)$ theory of type $A_{N-1}$, and three M5-branes on $\mathbb C^2/\mathbb Z_2$. The tensors of the first two have $h^\vee=1$ and no gauge algebra. Their strings are E-strings and M-strings, with the winding weights $\sqrt{uvp}$ and $\sqrt{uvp}\,\mu$ of Section~\ref{sec:rank1}. The third has an $\mathfrak{su}(2)$ on each of two $-2$ tensors, and each node carries the winding weight of $T(2,2)$.

\subsection*{The rank-two E-string}\label{app:E2}
The rank-$Q$ E-string is the theory of $Q$ M5-branes near an M9-plane; on a circle it is five-dimensional $\Sp(Q)$ with eight fundamentals and an antisymmetric hypermultiplet. Its tensor branch is a chain of one $-1$ tensor and $Q-1$ tensors of self-intersection $-2$, giving $Q$ tensor multiplets and $Q-1$ hypermultiplets once the free center-of-mass hypermultiplet is removed. The strings carry charges $\vec n=(n_1,\dots,n_Q)$: $n_1$ E-strings, M2-branes between the M9-plane and the first M5-brane, and $n_i$ M-strings between the $(i-1)$-th and $i$-th M5-branes, $2\le i\le Q$. The flavor symmetry is $E_8\times\SU(2)_F$, where $\SU(2)_F$, with fugacity $\mu$, acts on the M-strings as in the $A_1$ theory. 

Our index formula~\eqref{eq:master} gives
\begin{equation}\label{eq:EQ}
 \I_{E,Q}=\PE\big[Qf_T+(Q-1)f_H\big]\sum_{\vec n}X_E^{\,n_1}\prod_{i\ge2}X_M^{\,n_i}\,\mathcal E_{\vec n}(\sqrt p\,\mu),
\end{equation}
with $\chi_H=\chi_2(\mu)$, $X_E=\sqrt{uvp}$ and $X_M=\sqrt{uvp}\,\mu$. Here $\mathcal E_{\vec n}$ are the quiver genera of~\cite{Kim:2015fxa}; the sectors $(1,1)$, $(1,2)$ and $(2,1)$ were computed earlier in~\cite{Gadde:2015tra}. They are evaluated at the $E_8$ fugacities $x_i$ of Section~\ref{sec:rank1}; the argument $\sqrt p\,\mu$ is the half-period shift of the $\SU(2)_F$ mass. For $Q=2$ we evaluate them by Jeffrey--Kirwan residues. Through $p^2$ the index needs only the sectors with $n_1\le2$ and $n_2\le4$. Adding the sectors with $n_1=3$, $n_2\le4$ and with $n_1\le2$, $n_2=5,6$ does not change it to this order, and we assume that higher windings do not contribute either.

Through $q^{13/2}$ the index is, with $\chi_n=\chi_n(\mu)$,
\begin{align}
 \I_{E,2}={}&1+q^3\big(\mathbf{248}+\chi_3\big)+q^4\chi_{1,0}\big(\mathbf{248}+\chi_3+1\big)+q^{9/2}\chi_2\,\mathbf{248}\nonumber\\
 &+q^5\big[\chi_{2,0}\big(\mathbf{248}+\chi_3+1\big)+\chi_{0,1}\big]+q^{11/2}\chi_2\,\chi_{1,0}\big(\mathbf{248}+1\big)\nonumber\\
 &+q^6\big[\chi_{3,0}\big(\mathbf{248}+\chi_3+1\big)+\chi_{1,1}+\mathbf{27000}+\mathbf{3875}+1+\chi_3\,\mathbf{248}+\chi_5\big]\nonumber\\
 &+q^{13/2}\chi_2\big[\chi_{2,0}\big(\mathbf{248}+1\big)+\chi_{0,1}\big]+O(q^7).
\end{align}
For the reduced index we find
\begin{equation}\label{eq:E2N}
\begin{split}
 N={}&s\big(\mathbf{248}+\chi_3(\mu)+u+v+p\big)+s^{3/2}\chi_2(\mu)\big(\mathbf{248}+u+v+p\big)\\
 &-s^2+\dots,
\end{split}
\end{equation}
where the dots have every exponent at least $\frac52$. The moment maps of $E_8\times\SU(2)_F$ appear at $q^3$, and an operator in $(\mathbf{248},\mathbf 2)$ at $q^{9/2}$. At $q^6$ only a singlet is removed from the symmetric square of the moment maps, whereas at rank one the Joseph relations remove $\mathbf 1+\mathbf{3875}$. All permutation-related coefficients through $p^2$ agree. 

\paragraph{Torus with flux.} The rank-$Q$ E-string on a torus with flux was constructed in \cite{Pasquetti:2019hxf} (see \cite{Hwang:2021xyw} for spheres with flux) from a tube built from $E[\USp(2Q)]$ with two octets. Its anomalies fix the flux $\zeta=\frac12$ per tube along a $\U(1)\subset E_8$, with no $\SU(2)_F$ flux. As at rank one, the torus requires alternating octet colors. For the torus made of two tubes, with total flux $\zeta=1$, the leading term $\mathcal T_0^{[2]}$ satisfies
\begin{align}
 \PL[\mathcal T_0^{[2]}]=-D_{\zeta}\Phi
\end{align}
through $p^2$, with $\Phi$ the residue defined in \eqref{eq:fluxrule}, computed from \eqref{eq:E2N}. At $(pq)^{3/2}$ this includes the generator in $(\mathbf{248},\mathbf 2)$, with the multiplicity predicted by \eqref{eq:fluxrule}. At $p^2$ the residue is $\Phi|_{p^2}=q(\mathbf{248}+\chi_3+2)/(1-q)$. The $E_8$ dependence of the four-dimensional plethystic logarithm at $p^2$ comes only from $\mathbf{248}$ in the lower slice, since $N|_{p^2}$ is independent of the $E_8$ fugacities. In particular, there is no $\mathbf{3875}$. The genus-$g$ prediction of \eqref{eq:RR} is
\begin{align}
 \ell^{(2)}={}&\frac{q\big(\mathbf{248}+\chi_3(\mu)+3+q\big)}{1-q}\,p+\chi_2(\mu)\Big[(2\cdot\mathbf{248}+4)q^{3/2}+\frac{(2\cdot\mathbf{248}+6)\,q^{5/2}}{1-q}\Big]p^{3/2}\nonumber\\
 &+\frac{q\big(\mathbf{248}+\chi_3(\mu)+4-2q\big)}{1-q}\,p^2+O(p^{5/2}).
\end{align}
No rank-two trinion is known at the moment, so it remains untested. At order $pq$ the moment maps contribute $(g-1)(248+3)$ to the difference between marginal operators and conserved currents, and the stress tensor contributes $3g-3$ complex-structure moduli. $\ell^{(2)}$ is symmetric under $p\leftrightarrow q$ through the computed order: $\ell_{2,1}=\ell_{1,2}=\mathbf{248}+\chi_3+4$.

\subsection*{The \texorpdfstring{$(2,0)$}{(2,0)} theory of type \texorpdfstring{$A_{N-1}$}{AN-1}}\label{app:20}
On the tensor branch, $N-1$ tensors of self-intersection $-2$ form a chain, and the $N-1$ elementary M-strings stretch between adjacent M5-branes. As for $A_1$, our index formula~\eqref{eq:master} gives
\[
 \I_{A_{N-1}}=\PE\big[(N-1)(f_T+f_H)\big]\sum_{\vec n}X_*^{|\vec n|}\,\mathcal E^{\rm M}_{\vec n}(\sqrt p\,\mu;u,v,p),
\]
with $\chi_H=\chi_2(\mu)$ and $X_*=\sqrt{uvp}\,\mu$. Here $|\vec n|=\sum_in_i$ and $\mathcal E^{\rm M}_{\vec n}$ are the M-string genera of~\cite{Haghighat:2013gba} at the shifted fugacity $\sqrt p\,\mu$. Each elementary M-string carries the same winding weight $A=X_*=\sqrt{s}\,\mu$.

We compare this expansion with a five-dimensional calculation of the same index. Applying the $\SL(4,\mathbb Z)$ map~\eqref{eq:three-to-one} to the $\mathbb S^5$ partition function of five-dimensional maximally supersymmetric $\U(N)$ Yang--Mills theory gives an expansion in which $p$ is the instanton fugacity, whereas in \eqref{eq:master} it is the elliptic parameter of the M-string genera.
Writing the theory in terms of a vector multiplet and an adjoint hypermultiplet of fugacity $A$, we specialize the Coulomb parameters to the principal point
\begin{equation}
 z_{a,a+1}=A^{-1}\qquad(a=1,\dots,N-1),
\end{equation}
where one component of the adjoint hypermultiplet becomes massless \cite{Bullimore:2026itn}. At this point the summand of the instanton sum, labeled by $N$-tuples of Young diagrams, vanishes unless $Y_1\subseteq Y_2\subseteq\dots\subseteq Y_N$. Indeed, if $Y_a\not\subseteq Y_{a+1}$, the last box $s$ of the first row in which $Y_a$ is longer has arm length $0$ in $Y_a$ and leg length $-1$ in $Y_{a+1}$, and the factor $1-T_{a,a+1}(s)A/uv$ vanishes. The truncation to nested diagrams is exact. The perturbative factor at the principal point becomes a product of Casimir towers, and dividing by the decoupled $\U(1)$ gives
\begin{align}\label{eq:20AN}
 \I_{A_{N-1}}={}&\PE\Big[\frac{A-uv}{(1-u)(1-v)}\sum_{i=1}^{N-1}A^i\Big]\nonumber\\
 &\times\frac{1}{Z^{\U(1)}}\sum_{Y_1\subseteq\dots\subseteq Y_N}p^{|\vec Y|}\prod_{a,b=1}^N\prod_{s\in Y_a}\frac{(1-T_{ab}A/uv)(1-T_{ab}/A)}{(1-T_{ab})(1-T_{ab}/uv)}\bigg|_{z_{ab}=A^{a-b}},
\end{align}
with $T_{ab}(s)=z_{ab}\,u^{-l_{Y_b}(s)}v^{a_{Y_a}(s)+1}$ and $Z^{\U(1)}=\PE\big[\frac{p}{1-p}\frac{(A-u)(A-v)}{A(1-u)(1-v)}\big]$. The prefactor is the free-tensor letter dressed by $A^i$: the Casimirs $\Tr\Phi^{i+1}$, $i=1,\dots,N-1$, generate the chiral ring. The same formula was proposed independently in \cite{Okazaki:2026gwj} and \cite{Bullimore:2026itn,BMInst}, motivated by the giant graviton expansion of the M2-brane index and by a circle reduction with a Nahm pole boundary condition, respectively. The instanton number $|\vec Y|$ does not determine the individual M-string windings, so the two expansions can be compared only after summing over windings at fixed $\mu$. For $N=2$ this is the agreement stated in Section~\ref{sec:A1}. For $N=3$ we compared them numerically through $p^2$ and found agreement. The same M-string sum arises from the Higgsing of $T(3,2)$ below. We have no general derivation of the equality of the two sums at generic mass.

Formula \eqref{eq:20AN} passes the following tests.
\begin{itemize}
\item It is symmetric under permutations of $(u,v,p)$ and under $\mu\to\mu^{-1}$, neither of which is manifest. We checked this through order $q^{10}$ for $N=2$ and $q^9$ for $N=3$. Replacing the prefactor by $\PE[N\frac{A-uv}{(1-u)(1-v)}]$ breaks it already at order $q^2$, and keeping one Casimir too many, $\sum_{i=1}^{N}A^i$, breaks it at order $q^5$ for $N=2$.
\item Its large-$N$ limit is the multi-graviton index $\I^{\rm sugra}$ of eleven-dimensional supergravity on $AdS_7\times\mathbb S^4$~\cite{Bhattacharya:2008zy,Bullimore:2026itn}. For $N=2,3,4$ we find $\I_N/\I^{\rm sugra}=1-h_{N+1}(A,s/A)+\dots$, with $h_{N+1}$ the complete homogeneous polynomial, which reflects the absence of an independent $\Tr\Phi^{N+1}$. Through $q^{15/2}$ it also agrees with the finite-$N$ index obtained from giant gravitons~\cite{Arai:2020uwd}.
\item After restricting to the nested diagrams at generic $A$, we set $A=uv$. Every surviving box factor then equals one, and the sum counts plane partitions of height at most $N$. By MacMahon's formula the index becomes $\PE\big[\frac{p^2+\dots+p^N}{1-p}\big]$, the vacuum character of the $\mathcal W_N$ chiral algebra \cite{Beem:2014kka}.
\end{itemize}

\subsection*{Three M5-branes on \texorpdfstring{$\mathbb C^2/\mathbb Z_2$}{C2/Z2}}\label{app:T32}
Denote by $T(3,2)$ the SCFT of three M5-branes probing $\mathbb C^2/\mathbb Z_2$. Its tensor branch is $[\SU(2)_l]-\mathfrak{su}(2)_a-\mathfrak{su}(2)_b-[\SU(2)_r]$ on two $-2$ tensors, with a full bifundamental hypermultiplet on every link. The flavor symmetry is $\mathfrak{su}(2)_l\times\mathfrak{su}(2)_r\times\mathfrak{su}(2)_\mu$, where $\mu$ is the common fugacity of the three links. The genera $\mathcal E_{(n_1,n_2)}$ of the strings with charges $(n_1,n_2)$ are the two-node A-type chains of~\cite{Gadde:2015tra}. As for $T(2,k)$ we set $c=\sqrt p\,\mu$ on every link, and each node carries the winding weight of $T(2,2)$:
\begin{equation}
 \I_{T(3,2)}=\PE[2f_T]\oint d\mu(a)\,d\mu(b)\,\PE\big[f_V(\chi_3(a)+\chi_3(b))+f_H\big]\sum_{n_1,n_2}X_*^{\,n_1+n_2}\,\mathcal E_{(n_1,n_2)},
\end{equation}
with $\chi_H=\chi_2(\mu)\big[\chi_2(a)\chi_2(l)+\chi_2(a)\chi_2(b)+\chi_2(b)\chi_2(r)\big]$, $X_*=uvp\,\mu^2$, and the genera $\mathcal E_{(n_1,n_2)}$ evaluated at $c=\sqrt p\,\mu$. At $p^0$ the mixed theta functions of the two nodes cancel, and $\I|_{p^0}=1$ reduces to the corresponding statement for $T(2,2)$ on each node. Replacing both gauge ranks by one gives the M-string sum of the $(2,0)$ theory of type $A_2$.

Through $q^{13/2}$ the index is, with $[d_l,d_r,d_\mu]=\chi_{d_l}(l)\chi_{d_r}(r)\chi_{d_\mu}(\mu)$ and denoting $\chi_{\mathbf 9}\coloneqq\chi_3(l)+\chi_3(r)+\chi_3(\mu)$,
\begin{align}
 \I_{T(3,2)}={}&1+q^3\chi_{\mathbf 9}+q^4\chi_{1,0}(1+\chi_{\mathbf 9})+q^{9/2}[2,2,4]\nonumber\\
 &+q^5\big[\chi_{2,0}(1+\chi_{\mathbf 9})+\chi_{0,1}(1-\chi_3(\mu))\big]+q^{11/2}\chi_{1,0}[2,2,4]\nonumber\\
 &+q^6\big[\chi_{3,0}(1+\chi_{\mathbf 9})+\chi_{1,1}(1-\chi_3(\mu))+2-\chi_3(\mu)+2\chi_5(\mu)+[5,1,1]+[1,5,1]\nonumber\\
 &\quad+[3,3,1]+[3,1,3]+[1,3,3]\big]+q^{13/2}\big[\chi_{2,0}[2,2,4]-\chi_{0,1}[2,2,2]\big]+O(q^7).
\end{align}
For the reduced index we find
\begin{align}
 P\,\PL[\I_{T(3,2)}]={}&s\big[\chi_{\mathbf 9}+(u+v+p)-(uv+up+vp)\chi_3(\mu)\big]\nonumber\\
 &+s^{3/2}\chi_2(l)\chi_2(r)\big[\chi_4(\mu)-(uv+up+vp)\chi_2(\mu)\big]\nonumber\\
 &+s^2\big[\chi_5(\mu)-1+(u+v+p)\chi_3(\mu)\big]+O(q^{15/2}).
\end{align}
The term $q^3\chi_{\mathbf 9}$ consists of the moment maps of $\mathfrak{su}(2)^3$, with no enhancement, as expected for $N>2$~\cite{Bah:2017gph}. At $q^{9/2}$ the generators $[2,2,4]$ are the gauge-invariant chains through both nodes, of $\SU(2)_R$ spin $3/2$. They replace the $(\mathbf2,\mathbf2,\mathbf3)$ that enhances $\mathfrak{su}(2)^3$ to $\mathfrak{so}(7)$ for $T(2,2)$. The term $-s(uv+up+vp)\chi_3(\mu)$ is the analogue of the term $-q^5\chi_{0,1}\chi_7$ of $T(2,2)$. The slice $p^{1/2}$ of $\PL[\I]$ vanishes, and all permutation-related slices through $p^3$ agree.

\paragraph{Torus with flux.} The tube of \cite{Bah:2017gph} for $N=3$, $k=2$ is the $N=3$ version of the $T(2,2)$ tube: with $Y=\sqrt{pq}$, we take a ring of $\SU(3)$ nodes. Each tube contributes two bifundamentals $Yt\beta\gamma^{\mp1}$, $Y\beta\gamma^{\mp1}/t$ of $R'=1$ between neighbors, one bifundamental $\beta^{-2}$ of $R'=0$
between next-to-nearest neighbors, and the flip $Y^2\beta^6$ of its determinant. All 't Hooft anomalies of two tubes match
those predicted from 6d for the torus with flux, for $l=\beta^3$, $r=\gamma^3$, $\mu=t$ and $\zeta_{\rm tube}=-\tfrac12$ along the $\mathfrak{su}(2)_l$ Cartan, corresponding to degree $e_l/2$ per tube for $l^{e_l}$. The six-dimensional prediction
for the leading term in the TQFT expansion of the index is $\mathcal T_0^{[2]}=\PE[D\Phi]$, with $D=l\partial_l$ and
\begin{equation}
 D\Phi=\frac{q\,p}{1-q}\,D\chi_3(l)+\frac{(pq)^{3/2}}{1-q}\,D\chi_2(l)\,\chi_2(r)\big(\chi_4(\mu)-q\,\chi_2(\mu)\big)+\frac{q\,p^2}{1-q}\,D\chi_3(l)+O(p^{5/2}).
\end{equation}
The $p^2$ slice of the numerator does not depend on $l$, so it is invisible to this flux. The plethystic logarithm of the leading eigenvalue agrees with $D\Phi$ through $p^2$.

\paragraph{Higgs flow to the $(2,0)$ theory of type $A_2$.} Giving an expectation value to the moment maps of $\mathfrak{su}(2)_l$ and $\mathfrak{su}(2)_r$ takes $T(3,2)$ to the $(2,0)$ theory of type $A_2$, as in Section~\ref{sec:flows}. This needs two poles, one for each gauge node, and their order does not matter. At $s\,l^2=1$ the contour of $\mathfrak{su}(2)_a$ is pinched at $a=\mu$, exactly as for $T(2,2)$. The residue is the index of an intermediate theory, an empty $-2$ tensor next to $\mathfrak{su}(2)_b$ on a $-2$ tensor, with no free hypermultiplets. In it the hypermultiplet of the $(2,0)$ theory on the empty tensor is a doublet of $\mathfrak{su}(2)_b$, and with the seven remaining half-hypermultiplets, $\chi_3(\mu)+\chi_2(\mu)\chi_2(r)$, it gives $\mathfrak{su}(2)_b$ its four flavors. For the strings, the diagram of the second color of node $1$ is forced empty. For each box of the first diagram one theta function of the mass $l$ cancels a vector-multiplet theta function of the empty color, and the strings of node $1$ alone become the $A_1$ M-strings with $\mu\to b^{-1}$. A second pole, $s\,r^2=1$, pinches $b=\mu$. String by string,
\begin{equation}
 X_*^{\,n_1+n_2}\,\mathcal E^{T(3,2)}_{(n_1,n_2)}\Big|_{\rm pole}=X_M^{n_1+n_2}\,\mathcal E^{\rm M}_{(n_1,n_2)},\qquad X_*=uvp\,\mu^2,\quad X_M=\sqrt{uvp}\,\mu ,
\end{equation}
where $\mathcal E^{\rm M}$ are the M-string genera in the winding expansion preceding \eqref{eq:20AN}. This holds for all sectors with $n_1+n_2\le3$, and through the intermediate theory for $n_1+n_2\le4$. On each node the winding weight goes from the $h^\vee=2$ form to the $h^\vee=1$ form with the same $\mu$. The letters leave a half-hypermultiplet in the $\mathbf 4$ of $\mathfrak{su}(2)_\mu$, so
\begin{equation}
 \operatorname*{Res}_{s r^2=1}\operatorname*{Res}_{s l^2=1}\I_{T(3,2)}
 =\I_{A_2}\,\PE\Big[\frac{\sqrt s}{P}\,\chi_4(\mu)-2f_V\Big].
\end{equation}
The count agrees with the tensor branch. Of the $12$ hypermultiplets, $6$ are eaten, $2$ are vev directions, $2$ are free and $2$ belong to the $(2,0)$ tensors.

\bibliographystyle{JHEP}
\bibliography{references,main2-extra}
\end{document}